\documentclass[11pt,a4paper]{article}

\usepackage[margin=0.9in]{geometry}
\usepackage{amsmath,amssymb,amsthm,mathtools}
\usepackage{booktabs,tabularx,authblk}
\usepackage{xcolor}
\usepackage{siunitx}
\usepackage{braket}
\usepackage[numbers,sort&compress]{natbib}
\usepackage{tikz,pgfplots}
\usetikzlibrary{arrows.meta,positioning,fit,calc}
\pgfplotsset{compat=1.18}
\usepackage{xr}
\usepackage[hidelinks]{hyperref}
\usepackage[nameinlink,noabbrev]{cleveref}
\DeclareSIUnit{\photon}{photon}
\DeclareSIUnit{\facet}{facet}
\crefname{equation}{Eq.}{Eqs.}
\crefname{figure}{Fig.}{Figs.}
\crefname{section}{Sec.}{Secs.}
\crefname{table}{Table}{Tables}

\newtheorem{theorem}{Theorem}

\newtheorem{lemma}{Lemma}

\newtheorem{corollary}{Corollary}

\newcommand{\FQ}{F_{\!Q}}

\newcommand{\Tr}{\operatorname{Tr}}

\newcommand{\Id}{\mathbb I}

\newcommand{\cF}{\mathcal F}

\newcommand{\cC}{\mathcal C}

\newcommand{\cA}{\mathcal A}

\newenvironment{acknowledgments}{\section*{Acknowledgments}}{}

\newcommand{\email}[1]{\thanks{Email: \texttt{#1}}}

\newcommand{\affiliation}[2][]{\affil[#1]{#2}}

\title{Reciprocity bounds quantum sensing of local frequency shifts in passive networks}
\author[1]{Juste Deuyekbe\email{justedeuyekbe@gmail.com}}
\author[2]{Carolle Tchodimou\email{carolle.tchodimou@facsciences-uy1.cm}}
\author[1]{Philippe Djorw\'{e}\email{djorwepp@gmail.com}}
\author[2]{Serge Guy Nana Engo\email{serge.nana-engo@facsciences-uy1.cm}\thanks{Corresponding author.}}
\affiliation[1]{Department of Physics, Faculty of Science, University of Ngaoundere, P.O. Box 454, Ngaoundere, Cameroon}
\affiliation[2]{Department of Physics, Faculty of Science, University of Yaounde I, P.O. Box 812, Yaounde, Cameroon}
\date{}

\begin{document}
\maketitle

\begin{abstract}
Reciprocity constrains how efficiently a passive sensor excites a perturbed mode and collects its response. We establish sharp local-frequency information bounds for passive networks with disjoint source and detector ports and an inaccessible target bath. At mean photon number $E$, target-bath coupling rate $g$, and access product $p$, the information supremum is $4Ep/g^2$ for general passive networks and $4Ep/[g^2(1+\sqrt{1-p})^2]$ for reciprocal networks, for arbitrary probes and inert references. A strictly lower reciprocal frontier is shared by two distinct constraints: one occupied source mode at arbitrary mean energy, or at most one incident photon with arbitrary finite port dimensions. Both are attained by reference-free photon counting in a reciprocal three-port. A target-dark second source mode enables quantum noise reduction toward the unrestricted reciprocal frontier without source-mode entanglement. Finite-sample discrimination and phase-reference costs further separate local information bounds from measurement performance.
\end{abstract}

\section{Introduction}

Quantum sensing is commonly optimized by engineering probe states, interactions, and measurements. In open networks, however, the geometry of accessible channels can itself constrain the information carried by any quantum probe. A local perturbation must first be reached by the incident field, and its response must then be collected. When excitation and collection occur through distinct ports, unitarity and reciprocity couple these processes through a shared row-norm constraint. Whether this geometric constraint imposes a sharp quantum limit independently of network size and probe complexity is the question addressed here. In a number-conserving scattering dilation, this port constraint follows from the full scattering matrix \cite{fan2003,suh2004,potton2004,jalas2013,ranzani2015,clements2016}.

The quantum Fisher information (QFI) and Bures geometry quantify the ultimate local sensitivity of parameter-dependent quantum states \cite{helstrom1976,holevo1982,uhlmann1976,braunsteinCaves1994,safranek2017discontinuities,paris2009,giovannetti2004,giovannetti2006,giovannetti2011,toth2014,pirandola2018}. Wave-scattering analyses link Fisher information to local invariants and information flow in lossy media \cite{zatelli2020,horodynski2021,bouchet2021,bouchetbossy2023,hupfl2024,weimar2026}. Finite-sample studies further separate Cram\'er--Rao precision from decision success probabilities \cite{meyer2025finiteSample}. Existing frequency-sensing studies address complementary regimes: long-time measurement rates with overlapping reflection waveguides \cite{lauClerk2018}, continuous two-port coherent driving \cite{bao2021}, coherent-state QFI in open scattering \cite{wiersig2026}, and visible-port Raman sensing \cite{tchodimou2026}. Their operating assumptions are compared in Supplementary Sec.~\ref{SI-sec:scope-literature} and Table~\ref{SI-tab:lit-position}. The single-use channel-QFI frontier for an inaccessible target bath, strictly disjoint source and detector access, and a mean incident photon budget $E$ has remained uncharacterized.

The optimality of Fock-state counting for estimating the transmissivity of a pure-loss channel is established in quantum loss metrology \cite{monrasParis2007,nair2018}. Here the unknown parameter is instead a local Hamiltonian frequency shift, and the transmissivity and its derivative cannot be chosen independently. Reciprocity and unitarity constrain both through the same target--bath scattering amplitudes. The resulting optimization over physically admissible network geometries produces the coefficient $\mathcal C_{\mathrm{sym}}(p)$ and, in the one-photon sector, excludes improvements from arbitrary multimode source--reference entanglement.

Here we establish sharp information frontiers for local frequency sensing in passive networks with an inaccessible target bath and disjoint source and detector access. A rank-one factorization of the scattering derivative reduces the problem to a geometric competition between target excitation and signal collection. Combining this structure with quantum-channel purification bounds yields explicit reciprocal and general passive frontiers under a mean incident photon budget. We construct finite-dimensional networks that attain or approach these limits and identify the role of target-dark source modes in quantum noise reduction. We then characterize the effect of strict photon-number constraints, including an exact one-photon frontier, and distinguish local information limits from finite-sample and phase-reference-limited performance.

\section{Results}
\label{sec:results}

\subsection{Passive scattering model and resource constraints}
\label{sec:model}

We model a finite-dimensional, stationary Markovian network interrogated at a fixed carrier frequency $\omega_c$. One channel use is one interrogation of this scattering map, equivalently the narrowband limit of a normalized temporal mode. The photon budget is per use; interrogation time, bandwidth, and repetition rate do not enter these frontiers. They would matter for an information-rate analysis. A target mode $\ket{t}$ experiences an unknown local shift $\theta$ and couples at a fixed rate $g$ to its inaccessible bath. Both $\theta$ and $g$ carry units of angular frequency ($\si{\radian\per\second}$), and $H_0$ is Hermitian:
\begin{align}\label{eq:Htheta}
  &H(\theta)=H_0+\theta\ket{t}\bra{t},
  &&H_0=H_0^\dagger, &&g>0.
\end{align}
All external and intrinsic loss channels enter a number-conserving unitary scattering dilation with coupling matrix $W$ and total decay operator $\Gamma=WW^\dagger$. The resolvent and full-port scattering matrix are
\begin{align}\label{eq:scattering}
  &R_\theta=(\omega_c\Id-H(\theta)+i\Gamma/2)^{-1},
  &&S_\theta=\Id-iW^\dagger R_\theta W.
\end{align}
We use the coupled-mode input--output representation with identity background scattering \cite{fan2003,suh2004,ranzani2015}. We assume that the resolvent exists in a neighborhood of the operating point on the scattering-relevant internal subspace; any exactly decoupled, port-dark invariant subspace is removed before inversion.

The designated target-bath column is $W_b=\sqrt{g}\ket{t}$; any extra columns overlapping $\ket{t}$ contribute separately to $\Gamma$ without changing $g$. When several independent inaccessible vacuum ports couple collinearly to $\ket{t}$ through real reciprocal columns $W_{b_j}=\sqrt{g_j}\ket{t}$, an orthogonal rotation of those ports combines them into a single effective bath of rate $g_{\mathrm{col}}=\sum_j g_j$, tightening the bounds while preserving the accessible transfer and full reciprocity (Supplementary Sec.~\ref{SI-sec:access-proof}). Port $b$ represents an unmeasured intrinsic loss channel that sets the $1/g$ sensitivity scale. Every uncontrolled input port enters in vacuum.

Experimental access acts on disjoint source ($I$) and retained detector ($D$) subspaces via fixed passive contractions $D_I$ and $D_D$. Each contraction admits a unitary dilation with vacuum in unused inputs and obeys squared-amplitude ceilings:
\begin{align}\label{eq:caps}
  &0\leq\eta_I,\eta_D\leq1,
  &&D_I^\dagger D_I\preceq\eta_I\Id,\\
  &D_DD_D^\dagger\preceq\eta_D\Id,
  &&p:=\eta_I\eta_D\in[0,1].
\end{align}
The probe therefore experiences the reduced transfer matrix
\begin{equation}\label{eq:Tdef}
  T_\theta=D_D S_{DI,\theta}D_I.
\end{equation}

Parameter-independent insertion losses before $I$ and after $D$ compose into $D_I$ and $D_D$. Internal passive decay enters as extra columns of $W$ and in $\Gamma$, keeping the enlarged scattering matrix unitary.

\begin{samepage}
The optimized class frontiers depend on the access caps only through $p$. At fixed probe and network, devices with the same $p$ need not be equivalent: anisotropy and rank in $D_I$ and $D_D$ select which modes excite the target and reach the detector.
\end{samepage}

We quantify the resource by the mean photon number $E>0$ prepared immediately before $D_I$, including displacement and squeezing. An ideal external phase reference is assumed initially, and an inert reference entangled with the source may bypass the network.

\subsection{Target-bath path and reciprocity}
\label{sec:geometry}

Let $b$ denote the inaccessible target-bath port. Define the target-coupling weights and effective access vectors
\begin{align}\label{eq:xyzw}
  &x=\|S_{bI}\|^2, &&y=\|S_{Db}\|^2,  &&z=S_{bI}D_I, &w=D_DS_{Db}.
\end{align}
\begin{lemma}[Target-bath factorization]\label{lem:bath-factorization}
At the nominal operating point, the transfer tangent factors through the designated bath,
\begin{equation}\label{eq:tangent}
  \dot T:=\left.\partial_\theta T_\theta\right|_{\theta=0}=\frac{i}{g}wz.
\end{equation}
\end{lemma}
The factorization follows by differentiating the resolvent (Supplementary Sec.~\ref{SI-sec:identities}). We use the dimensionless shift $h:=\theta/g$. Local sensitivity requires both nonzero excitation ($z
\neq0$) and nonzero collection ($w
\neq0$). The physical ports $I$, $D$, and $\{b\}$ are disjoint blocks in a reciprocal port basis, where incoming channels are paired with their time-reversed outgoing channels. Reciprocity is imposed on the full physical scattering matrix, $S=S^{\mathsf T}$, including the inaccessible bath port $b$; symmetry of the measured block $S_{DI}$ alone does not constrain the bath row. Independent changes of modal coordinates need not preserve this matrix representation. Normalization of that row therefore gives
\begin{equation}\label{eq:reciprocity_budget}
  x+y\leq1.
\end{equation}
General passive routing decouples excitation and collection, requiring only $x\leq1$ and $y\leq1$.

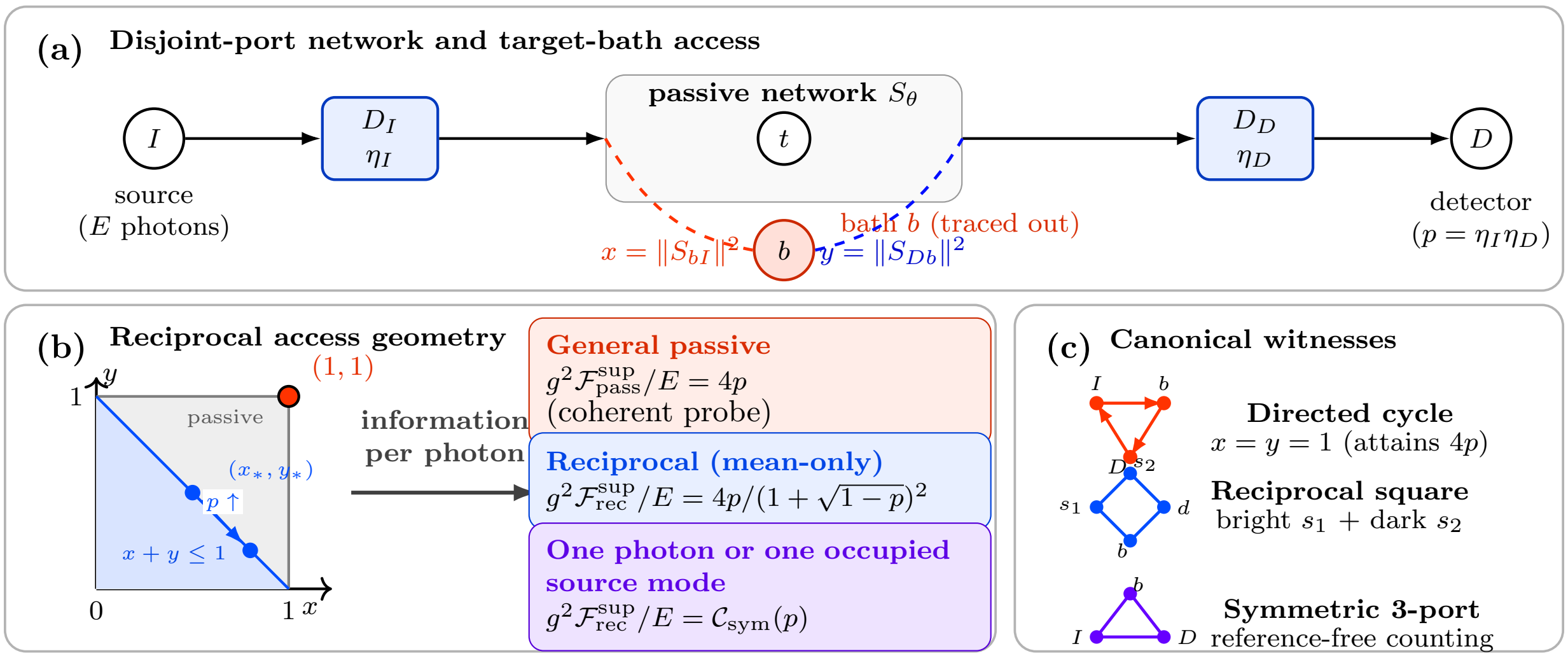
\begin{figure}[t]
\centering
\begin{tikzpicture}[
  x=1cm, y=1cm, font=\scriptsize,
  arr/.style={-{Latex[length=2.0mm,width=1.4mm]},thick},
  bigarr/.style={-{Latex[length=2.6mm,width=1.8mm]},line width=1.15pt},
  plain/.style={thick,black!65},
  frame/.style={draw=black!30,rounded corners=2.2mm,line width=0.7pt},
  port/.style={draw,circle,minimum size=6.2mm,inner sep=0pt,fill=white,thick},
  mode/.style={draw,circle,minimum size=5.4mm,inner sep=0pt,fill=white,thick},
  atten/.style={draw=blue!70!cyan!75!black,rounded corners=1.3mm,fill=blue!70!cyan!9,
                minimum width=1.20cm,minimum height=0.78cm,align=center,thick},
  lab/.style={font=\scriptsize,align=center},
  panlab/.style={font=\small\bfseries,anchor=north west},
  boxlab/.style={font=\scriptsize\bfseries}
]

\draw[frame] (0.00,3.80) rectangle (16.20,6.75);

\node[panlab] at (0.18,6.60) {(a)};

\node[lab,font=\scriptsize\bfseries,anchor=west] at (0.95,6.38)
  {Disjoint-port network and target-bath access};


\node[port] (src) at (1.55,5.38) {$I$};

\node[lab,below=2.5pt] at (src.south) {source\\($E$ photons)};

\node[atten] (di) at (3.90,5.38) {$D_I$\\[0.5pt]$\eta_I$};


\node[draw=black!40,rounded corners=2.0mm,fill=gray!5,
      minimum width=3.70cm,minimum height=1.32cm] (net) at (8.10,5.38) {};

\node[mode] (targ) at (8.10,5.38) {$t$};

\node[lab,font=\scriptsize\bfseries] at (8.10,5.84)
  {passive network $S_\theta$};


\node[port,fill=red!80!yellow!15,draw=red!80!yellow!80!black] (bath) at (8.10,4.22) {$b$};

\node[lab,anchor=west,red!80!yellow!85!black] at (8.55,4.48)
  {bath $b$ (traced out)};


\node[atten] (dd) at (13.00,5.38) {$D_D$\\[0.5pt]$\eta_D$};

\node[port] (det) at (15.35,5.38) {$D$};

\node[lab,below=2.5pt] at (det.south) {detector\\($p=\eta_I\eta_D$)};

\draw[arr] (src) -- (di);
\draw[arr] (di.east) -- (net.west);
\draw[arr] (net.east) -- (dd.west);
\draw[arr] (dd.east) -- (det);

\draw[dashed,red!80!yellow,line width=0.9pt]
  (net.west) .. controls (6.7,4.60) and (7.1,4.35) .. (bath.west)
  node[midway,lab,red!80!yellow!90!black,below=1.5pt] {$x=\|S_{bI}\|^2$};
\draw[dashed,blue!95!cyan,line width=0.9pt]
  (bath.east) .. controls (9.0,4.35) and (9.5,4.60) .. (net.east)
  node[midway,lab,blue!95!cyan!80!black,below=1.5pt] {$y=\|S_{Db}\|^2$};

\draw[frame] (0.00,0.05) rectangle (10.30,3.65);

\node[panlab] at (0.18,3.50) {(b)};

\node[lab,font=\scriptsize\bfseries,anchor=west] at (0.95,3.30)
  {Reciprocal access geometry};

\draw[->,thick] (0.95,0.70) -- (3.40,0.70) node[below left] {$x$};
\draw[->,thick] (0.95,0.70) -- (0.95,2.90) node[right,font=\scriptsize,inner sep=1.5pt] {$y$};

\fill[gray!13] (0.95,0.70) rectangle (2.95,2.70);
\draw[black!50,thick] (0.95,2.70) -- (2.95,2.70) -- (2.95,0.70);

\fill[blue!70!cyan!15] (0.95,0.70) -- (2.95,0.70) -- (0.95,2.70) -- cycle;
\draw[thick,blue!70!cyan] (0.95,2.70) -- (2.95,0.70);

\node[lab,font=\tiny,black!65] at (2.29,2.47) {passive};

\node[lab,blue!70!cyan!90!black,font=\tiny,anchor=south west] at (1.08,0.83) {$x+y\le1$};


\node[below] at (0.95,0.70) {$0$};

\node[below] at (2.95,0.70) {$1$};

\node[left]  at (0.95,2.70) {$1$};

\fill[blue!70!cyan] (1.95,1.70) circle (2.3pt);
\fill[blue!70!cyan] (2.55,1.10) circle (2.3pt);
\draw[arr,blue!70!cyan] (2.05,1.62) -- (2.48,1.16)
  node[midway,above=2pt,lab,font=\tiny,fill=white,inner sep=1pt] {$p\uparrow$};

\node[lab,blue!70!cyan,font=\tiny,anchor=west] at (2.18,1.93) {$(x_*,y_*)$};

\fill[red!80!yellow] (2.95,2.70) circle (3.0pt);
\draw[black,thick] (2.95,2.70) circle (3.0pt);

\node[lab,red!80!yellow!90!black,anchor=south west] at (3.05,2.72) {$(1,1)$};

\draw[bigarr,black!75] (3.60,1.70) -- (5.55,1.70)
  node[midway,above=3.5pt,lab,font=\scriptsize\bfseries] {information\\per photon};


\node[draw=red!80!yellow!80!black,fill=red!80!yellow!9,rounded corners=1.5mm,
      text width=4.45cm,align=left,inner sep=5pt] at (7.85,2.85)
  {\textcolor{red!80!yellow!85!black}{\textbf{General passive}}\\[1pt]
   $g^2\mathcal F_{\mathrm{pass}}^{\sup}/E = 4p$\\
   \footnotesize (coherent probe)};

\node[draw=blue!70!cyan!85!black,fill=blue!70!cyan!9,rounded corners=1.5mm,
      text width=4.45cm,align=left,inner sep=5pt] at (7.85,1.82)
  {\textcolor{blue!70!cyan!90!black}{\textbf{Reciprocal (mean-only)}}\\[1pt]
   $g^2\mathcal F_{\mathrm{rec}}^{\sup}/E = 4p/(1+\sqrt{1-p})^2$};

\node[draw=blue!60!magenta!85!black,fill=blue!60!magenta!11,rounded corners=1.5mm,
      text width=4.45cm,align=left,inner sep=5pt] at (7.85,0.72)
  {\textcolor{blue!60!magenta!90!black}{\textbf{One photon or one occupied source mode}}\\[1pt]
   $g^2\mathcal F_{\mathrm{rec}}^{\sup}/E = \mathcal C_{\mathrm{sym}}(p)$};

\draw[frame] (10.50,0.05) rectangle (16.20,3.65);

\node[panlab] at (10.68,3.50) {(c)};

\node[lab,font=\scriptsize\bfseries,anchor=west] at (11.35,3.30)
  {Canonical witnesses};

\begin{scope}[shift={(11.35,2.35)}]
  \coordinate (c1) at (0.00,0.28);
  \coordinate (c2) at (0.70,0.28);
  \coordinate (c3) at (0.35,-0.28);
  \foreach \p in {c1,c2,c3} {\fill[red!80!yellow] (\p) circle (2.1pt);}
  \draw[arr,red!80!yellow,line width=0.9pt] (c1) -- (c2);
  \draw[arr,red!80!yellow,line width=0.9pt] (c2) -- (c3);
  \draw[arr,red!80!yellow,line width=0.9pt] (c3) -- (c1);

\node[font=\tiny,above] at (c1) {$I$};

\node[font=\tiny,above] at (c2) {$b$};

\node[font=\tiny,below left,inner sep=0.5pt] at (c3) {$D$};
\end{scope}

\node[lab,anchor=west] at (12.40,2.35)
  {\textbf{Directed cycle}\\[-1pt]$x=y=1$ (attains $4p$)};

\begin{scope}[shift={(11.35,1.55)}]
  \coordinate (s1) at (0.00,0.00);
  \coordinate (s2) at (0.35,0.35);
  \coordinate (s3) at (0.70,0.00);
  \coordinate (s4) at (0.35,-0.35);
  \draw[plain,blue!70!cyan,line width=0.9pt] (s1)--(s2)--(s3)--(s4)--cycle;
  \foreach \p in {s1,s2,s3,s4} {\fill[blue!70!cyan] (\p) circle (2.0pt);}

\node[font=\tiny,left] at (s1) {$s_1$};

\node[font=\tiny,above right,inner sep=0.5pt] at (s2) {$s_2$};

\node[font=\tiny,right] at (s3) {$d$};

\node[font=\tiny,below left,inner sep=0.5pt] at (s4) {$b$};
\end{scope}

\node[lab,anchor=west] at (12.40,1.55)
  {\textbf{Reciprocal square}\\[-1pt]bright $s_1$ + dark $s_2$};

\begin{scope}[shift={(11.35,0.30)}]
  \coordinate (t1) at (0.00,-0.10);
  \coordinate (t2) at (0.35,0.35);
  \coordinate (t3) at (0.70,-0.10);
  \draw[plain,blue!60!magenta,line width=0.9pt] (t1)--(t2)--(t3)--cycle;
  \foreach \p in {t1,t2,t3} {\fill[blue!60!magenta] (\p) circle (2.0pt);}

\node[font=\tiny,left] at (t1) {$I$};

\node[font=\tiny,above right,inner sep=0.5pt] at (t2) {$b$};

\node[font=\tiny,right] at (t3) {$D$};
\end{scope}

\node[lab,anchor=west] at (12.40,0.32)
  {\textbf{Symmetric 3-port}\\[-1pt]reference-free counting};

\end{tikzpicture}

\caption{Conceptual structure of the local frequency-sensing problem.
\textbf{(a)}~Disjoint source ($I$) and detector ($D$) ports probe a passive network $S_\theta$ through attenuators $D_I$ ($\eta_I$) and $D_D$ ($\eta_D$). The target mode $t$ couples at rate $g$ to an unobserved bath $b$, which is traced out; dashed, non-directed connectors denote squared scattering amplitudes $x=\|S_{bI}\|^2$ and $y=\|S_{Db}\|^2$.
\textbf{(b)}~Reciprocity confines $(x,y)$ to the blue triangle $x+y\le1$ inside the passive unit square. The small arrow along the boundary shows how the optimal allocation moves as $p$ increases. The boxes give the associated information frontiers per photon. The optimum is $(x_*,y_*)=(1/(1+\sqrt{1-p}),1-x_*)$.
\textbf{(c)}~Finite-dimensional witnesses realizing the passive ceiling, the squeezed-spectator envelope, and the reciprocal three-port frontier common to the one-photon and single-source-mode regimes.}
\label{fig:geometry}
\end{figure}

Unitarity on the detector rows simultaneously links signal generation to channel loss. Because $I$ and $D$ are disjoint and $b
\notin I$, one obtains
\begin{align}\label{eq:access_inequalities}
  &TT^\dagger\preceq p\Id-\eta_Iww^\dagger, &\|z\|^2\leq\eta_Ix, &&\|w\|^2\leq\eta_Dy.
\end{align}
The operator bound in \cref{eq:access_inequalities} shows that raising target-to-detector collection $w$ necessarily reduces the transmissivity ceiling available to the retained output channel. Together with the reciprocal budget in \cref{eq:reciprocity_budget}, this trade-off sets the information ceiling once the target bath is traced out (\cref{fig:geometry}).

\subsection{Universal mean-energy frontiers}
\label{sec:frontier}

Let $\cF_{\mathrm{rec}}^{\sup}(E,p)$ and $\cF_{\mathrm{pass}}^{\sup}(E,p)$ denote the information suprema over reciprocal and general passive networks, respectively, maximized across all input states of mean incident energy at most $E$ (allowing joint measurement with an inert reference). To accommodate dark or rank-changing operating points---even at partial access $p<1$---we evaluate sensitivity via the upper Bures information
\begin{equation}\label{eq:bures_info}
  \overline F_{\mathrm B}(\theta)
  :=4\limsup_{\delta\to0}
  \frac{\cA(\rho_\theta,\rho_{\theta+\delta})^2}{\delta^2},
\end{equation}
where $\cA(\rho,\sigma)=\arccos\Tr\sqrt{\sqrt\rho\,\sigma\,\sqrt\rho}$ is the Bures angle \cite{uhlmann1976,braunsteinCaves1994,safranek2017discontinuities}. At regular operating points, $\overline F_{\mathrm B}(\theta)$ coincides with the standard SLD-QFI.

\begin{theorem}[Reciprocal and passive access frontiers]
For the scattering model and resource constraints of \cref{sec:model},
\begin{align}
  &\cF_{\mathrm{rec}}^{\sup}(E,p)  =\frac{4E}{g^2}\frac{p}{(1+\sqrt{1-p})^2}, &0\leq p<1,\label{eq:rec_frontier}\\
  &\cF_{\mathrm{pass}}^{\sup}(E,p)=\frac{4Ep}{g^2},  &0\leq p<1.\label{eq:pass_frontier}
\end{align}
Both frontiers vanish at $p=0$ and equal $4E/g^2$ in the upper-Bures limit at $p=1$. For $E>0$, the ideal-access reciprocal value is approached across informative networks without being attained by any fixed informative reciprocal network, whereas the general passive ceiling is attained directly by a coherent probe in a directional network with $x=y=1$.
\end{theorem}

\begin{proof}[Proof sketch]
The $E=0$ vacuum limit is immediate; assume $E>0$. For $p<1$, a square minimal Stinespring loss factor in a horizontal gauge yields the channel-extension bound \cite{fujiwaraImai2008,escher2011,dldg2012,kolodynski2013}:
\begin{equation}\label{eq:CE_bound}
  \overline F_{\mathrm B}(\theta)
  \leq4E\left\|\dot T^\dagger(\Id-TT^\dagger)^{-1}\dot T\right\|.
\end{equation}
Combining the rank-one tangent~\eqref{eq:tangent} with the access inequalities~\eqref{eq:access_inequalities} gives the scalar envelope
\begin{equation}\label{eq:scalar_bound}
  \frac{\overline F_{\mathrm B}(\theta)}{E}
  \leq\frac{4p}{g^2}\frac{xy}{1-p+py}.
\end{equation}
Over the reciprocal triangle $x+y\leq1$, this objective peaks at
\begin{align}\label{eq:optxy}
  &x_* = \frac{1}{1+\sqrt{1-p}},\qquad y_* = 1-x_*,
  \qquad \frac{y_*}{x_*}=\sqrt{1-p},
\end{align}
yielding \cref{eq:rec_frontier}. Over the passive unit box, it peaks at $x=y=1$, yielding \cref{eq:pass_frontier}. Full derivations of the purification, finite-mean extension, sharpness witnesses, and regularized $p=1$ limit appear in Supplementary Secs.~\ref{SI-sec:proof}, \ref{SI-sec:sharpness}, and \ref{SI-sec:endpoints}.
\end{proof}

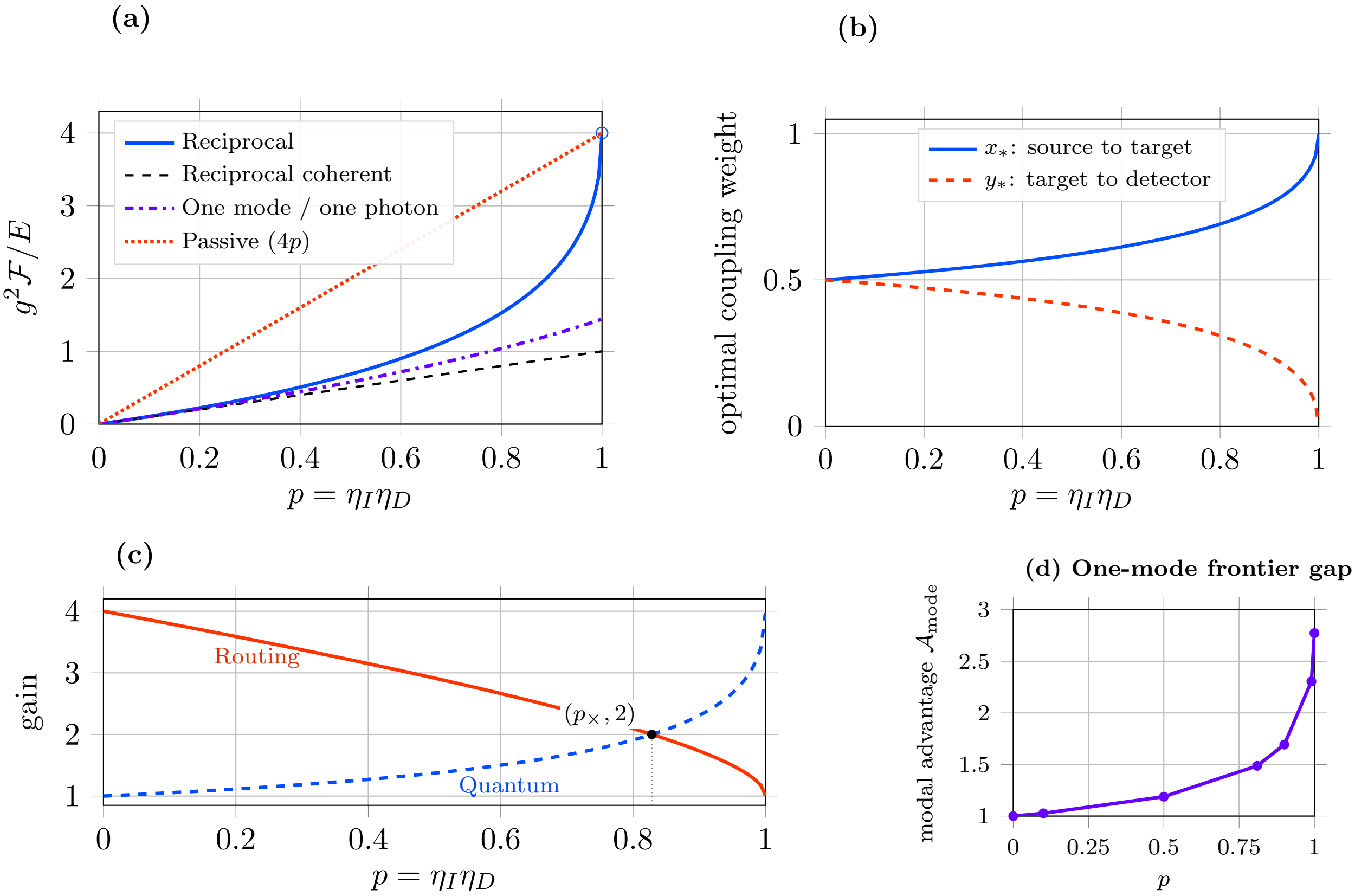
\begin{figure}[tbh]
\centering
\begin{minipage}[t]{0.47\linewidth}
\centering
\begin{tikzpicture}
\begin{axis}[
  width=\linewidth,
  height=5.4cm,
  xlabel={$p=\eta_I\eta_D$},
  ylabel={$g^2\cF/E$},
  xmin=0,xmax=1,ymin=0,ymax=4.3,
  grid=major,
  legend style={at={(0.03,0.97)},anchor=north west,font=\scriptsize,draw=black!15,fill=white,fill opacity=0.92,text opacity=1,cells={anchor=west}},
  tick align=outside,
  domain=0:1,
  samples=151
]
\addplot[very thick,blue!70!cyan] {4*x/(1+sqrt(1-x))^2};
\addlegendentry{Reciprocal}
\addplot[thick,black,dashed] {x};
\addlegendentry{Reciprocal coherent}
\addplot[very thick,blue!60!magenta,dashdotted,domain=0:0.2360679775,samples=151] ({8*x/(1+x)^3},{8*x*(1-x)});
\addlegendentry{One mode / one photon}
\addplot[very thick,red!80!yellow,densely dotted] {4*x};
\addlegendentry{Passive ($4p$)}
\addplot[only marks,mark=o,mark size=2pt,blue!70!cyan,mark options={solid,fill=white},forget plot] coordinates {(1,4)};
\end{axis}

\node[font=\small\bfseries,anchor=north west] at (0.0,5.25) {(a)};
\end{tikzpicture}
\end{minipage}\hfill
\begin{minipage}[t]{0.47\linewidth}
\centering
\resizebox{\linewidth}{!}{%
\begin{tikzpicture}
\begin{axis}[
  width=\linewidth,
  height=5.4cm,
  xlabel={$p=\eta_I\eta_D$},
  ylabel={optimal coupling weight},
  xmin=0,xmax=1,ymin=0,ymax=1.05,
  grid=major,
  legend style={at={(0.50,0.97)},anchor=north,font=\scriptsize,draw=black!15,fill=white,fill opacity=0.92,text opacity=1,cells={anchor=west}},
  tick align=outside,
  domain=0:1,
  samples=151
]
\addplot[very thick,blue!70!cyan] {1/(1+sqrt(1-x))};
\addlegendentry{$x_*$: source to target}
\addplot[very thick,red!80!yellow,dashed] {sqrt(1-x)/(1+sqrt(1-x))};
\addlegendentry{$y_*$: target to detector}
\end{axis}

\node[font=\small\bfseries,anchor=north west] at (0.0,5.25) {(b)};
\end{tikzpicture}}
\end{minipage}
\par\smallskip
\begin{minipage}[t]{0.60\linewidth}
\centering
\begin{tikzpicture}
\begin{axis}[
  width=0.98\linewidth,height=4.1cm,
  xlabel={$p=\eta_I\eta_D$},ylabel={gain},
  xmin=0,xmax=1,ymin=0.85,ymax=4.2,ytick={1,2,3,4},
  grid=major,tick align=outside,domain=0:1,samples=151,
  title={(c)},title style={at={(0,1)},anchor=south west,font=\small\bfseries}
]
\addplot[very thick,red!80!yellow] {(1+sqrt(1-x))^2};
\addplot[very thick,blue!70!cyan,dashed] {4/(1+sqrt(1-x))^2};

\node[font=\scriptsize,red!80!yellow!85!black,anchor=west] at (axis cs:0.15,3.24) {Routing};

\node[font=\scriptsize,blue!70!cyan!90!black,anchor=west] at (axis cs:0.52,1.15) {Quantum};
\addplot[black!50,densely dotted,forget plot] coordinates {(0.82842712,0.85) (0.82842712,2)};
\addplot[black,only marks,mark=*,mark size=1.45pt,forget plot] coordinates {(0.82842712,2)};

\node[font=\scriptsize,anchor=south east,fill=white,inner sep=1pt] at (axis cs:0.81,2.08) {$(p_\times,2)$};
\end{axis}
\end{tikzpicture}
\end{minipage}\hfill
\begin{minipage}[t]{0.32\linewidth}
\centering
\begin{tikzpicture}
\begin{axis}[
  width=\linewidth,height=4.1cm,
  xlabel={$p$},ylabel={modal advantage $\mathcal A_{\mathrm{mode}}$},
  xmin=0,xmax=1,ymin=1,ymax=3.0,
  xtick={0,0.25,0.5,0.75,1},ytick={1,1.5,2,2.5,3},
  tick label style={font=\scriptsize},label style={font=\scriptsize},
  title={(d) One-mode frontier gap},title style={at={(0,1)},anchor=south west,font=\scriptsize\bfseries},
  grid=major,tick align=outside
]
\addplot[very thick,blue!60!magenta,mark=*,mark size=1.1pt] coordinates {(0,1) (0.10,1.027) (0.50,1.188) (0.81,1.487) (0.90,1.693) (0.99,2.305) (1.00,2.773)};

\end{axis}
\end{tikzpicture}
\end{minipage}
\caption{Information frontiers, optimal access allocation and relative gains. \textbf{(a)} Normalized frontiers $g^2\cF/E$. The three-port curve gives the exact reciprocal one-photon frontier and a lower bound for larger cutoffs. The open marker at $p=1$ denotes the reciprocal supremum, approached across networks. \textbf{(b)} The optimal collection-to-excitation ratio is $y_*/x_*=\sqrt{1-p}$. \textbf{(c)} At fixed mean energy, the routing and quantum gains cross at $p_\times=2(\sqrt2-1)$. \textbf{(d)} Modal advantage $\mathcal A_{\mathrm{mode}}=\mathcal C_{\mathrm{rec}}/\mathcal C_{\mathrm{sym}}$, which quantifies the gain available from source-mode resources beyond one occupied mode.}
\label{fig:frontier}
\end{figure}

Near ideal access, the optimum shifts toward excitation ($x_*\to1$, \cref{fig:frontier}b). The optimal collection-to-excitation ratio $y_*/x_*=\sqrt{1-p}$ is the square root of the complement of the end-to-end access efficiency: $1-p$ is the combined access inefficiency, not the intrinsic loss of the network. At $p=1$ the class frontiers coincide; however, each fixed informative reciprocal device retains $y>0$ and therefore satisfies $\overline F_{\mathrm B}\le4Ex/g^2<4E/g^2$ for $E>0$. Ideal access thus closes the optimized class gap without producing any fixed reciprocal device that exactly realizes the directional optimum.

\begin{corollary}[Access-dependent routing and quantum gains]\label{cor:complementarity}
For the same mean incident budget $E>0$, target-bath rate $g$, and access product $0<p\le1$, define the nonreciprocal routing advantage $\cA_{\mathrm{NR}}:=\cF_{\mathrm{pass}}^{\sup}/\cF_{\mathrm{rec}}^{\sup}$ and the reciprocal quantum enhancement $\cA_{\mathrm Q}:=\cF_{\mathrm{rec}}^{\sup}/\cF_{\mathrm{rec,coh}}^{\sup}$ above the coherent reciprocal limit $Ep/g^2$. Then
\begin{align}\label{eq:coherent_ratio}
  &\cA_{\mathrm{NR}}=(1+\sqrt{1-p})^2,
  &&\cA_{\mathrm Q}=\frac{4}{(1+\sqrt{1-p})^2},
  &&\cA_{\mathrm{NR}}\,\cA_{\mathrm Q}=4.
\end{align}
The two gains cross at $p_\times=2(\sqrt2-1)\simeq
\num{0.828}$, where $\cA_{\mathrm{NR}}=\cA_{\mathrm Q}=
\num{2}$ (\cref{fig:frontier}c).
\end{corollary}

As access improves from $p\to0^+$ ($\cA_{\mathrm{NR}}\to
\num{4}$, $\cA_{\mathrm Q}\to
\num{1}$) toward $p\to1$ ($\cA_{\mathrm{NR}}\to
\num{1}$, $\cA_{\mathrm Q}\to
\num{4}$), the dominant relative advantage shifts continuously from directional routing to quantum noise shaping. This comparison concerns optimized network classes under identical resource constraints; in a fixed device, routing and squeezing remain distinct design choices.

\begin{corollary}[Finite-sample limitation of rare-branch saturation]\label{cor:rare-branch}
Consider a flagged probe that prepares an informative branch with probability $q$ and an uninformative vacuum state otherwise. Over $K$ independent uses, the probability of observing no informative branch is $(1-q)^K$, so the equal-prior binary discrimination error satisfies
\begin{equation}\label{eq:rare-branch-risk}
  P_{\mathrm e}^{(K)}\ge\frac{(1-q)^K}{2}.
\end{equation}
\end{corollary}

At fixed $E>0$, flagged sequences approach the mean-energy reciprocal supremum by sending $q\to0$ with increasingly bright branches; at fixed $K$, their discrimination error therefore approaches random guessing. For instance, at $p=
\num{0.81}$ and $E=
\num{1}$, a charged-flag bright branch ($M=
\num{100}$, $q=
\num{1}/
\num{101}$) attains local information $g^2F\simeq
\num{1.398}$---well above the one-photon frontier $\cC_{\mathrm{sym}}(
\num{0.81})\simeq
\num{1.057}$---yet its equal-prior error cannot fall below $
\num{0.426}$ at $K=
\num{16}$ or $
\num{0.264}$ at $K=
\num{64}$ (Supplementary Sec.~\ref{SI-sec:rare-branch}). This gap motivates separate hard-cutoff and finite-sample benchmarks.

\subsection{Source modes under photon-number constraints}
\label{sec:cutoffs}

Imposing a hard per-shot cap $N_{\max}$ on the incident photon number separates the two classes further. Let $\cF_{\mathrm{pass}}^{\sup}(E,N_{\max};\eta_I,\eta_D)$ denote the supremum over passive networks and source states with at most $N_{\max}$ photons and mean $0\le E\le N_{\max}$. Every integer $N_{\max}\ge1$ still saturates the mean-only ceiling:
\begin{align}\label{eq:pass_cutoff_frontier}
  &\cF_{\mathrm{pass}}^{\sup}(E,N_{\max};\eta_I,\eta_D)
    =\frac{4Ep}{g^2},
  &&p=\eta_I\eta_D.
\end{align}
A vacuum--$N_{\max}$-photon mixture entering the cyclic nonreciprocal triangle attains this upper-Bures coefficient via dark-port on/off detection without an inert reference. The passive hard-cutoff coefficient is also the supremum over regular operating points. At a known nonzero target detuning $h_0$, the directed cycle gives the single-photon counting information
\[
  g^2F^{\mathrm{count}}_{1,\theta\theta}(h_0)
  =\frac{4p}{(1+h_0^2)^2[1+(1-p)h_0^2]}.
\]
This tends to $4p$ as $h_0\to0$. Number-resolved Fock-state counting and a parameter-independent preparation flag extend the result to every admissible mean energy and hard cutoff. The passive frontier is therefore not an artifact of the singular Bures metric, although exact dark-port saturation and regular signed estimation remain operationally distinct (Supplementary Sec.~\ref{SI-sec:passive-cutoff}).

The balanced reciprocal square attains the coherent ceiling $Ep/g^2$ (Supplementary Sec.~\ref{SI-sec:coherent-ceiling}). An exchange-symmetric three-port gives a stronger lower bound at finite cutoff. For $0<p\le1$, define $c_p\in(0,\sqrt5-2]$ and $\cC_{\mathrm{sym}}(p)$ by
\begin{align}\label{eq:symmetric_threeport_coefficient}
  &p(1+c_p)^3=8c_p,
  &&\cC_{\mathrm{sym}}(p)=8c_p(1-c_p).
\end{align}
Set $c_0=0$ and $\cC_{\mathrm{sym}}(0)=0$. The resulting bracket holds for every $N_{\max}\ge1$ and $0\le E\le N_{\max}$:
\begin{align}\label{eq:rec_cutoff_bracket}
  &\frac{E}{g^2}\cC_{\mathrm{sym}}(p)
  \leq\cF_{\mathrm{rec}}^{\sup}(E,N_{\max};\eta_I,\eta_D)
  \leq\frac{4Ep}{g^2(1+\sqrt{1-p})^2}.
\end{align}
The three-port witness has a nonzero carrier amplitude and frequency slope, so photon counting is regular and resolves the shift sign locally (Supplementary Eqs.~\eqref{SI-eq:symport-transfer}, \eqref{SI-eq:symport-FI}). At a one-photon cutoff, the exact frontier is closed.

\begin{theorem}[One-photon reciprocal frontier]\label{thm:onephoton-main}
Consider any reciprocal passive network with disjoint source and detector subspaces ($I\perp D$) of arbitrary finite dimensions and arbitrary passive access contractions ($p=\eta_I\eta_D\in[
\num{0},
\num{1}]$). Over all source--reference states supported on the vacuum and one-photon sectors with mean energy $
\num{0}\leq E\leq
\num{1}$, allowing arbitrary vacuum--one-photon coherence and inert references,
\begin{equation}\label{eq:exact-N1}
  \mathcal F_{\mathrm{rec}}^{\sup}(E,
\num{1};\eta_I,\eta_D)
  =\frac{E}{g^2}\,\cC_{\mathrm{sym}}(p),
  \qquad
\num{0}\leq p\leq
\num{1}.
\end{equation}
The flagged exchange-symmetric three-port witness attains \cref{eq:exact-N1}.
\end{theorem}

\begin{proof}[Proof outline]
The rank-one transfer tangent gives a loss Gram derivative supported on a source plane of dimension at most two. The Schur complement of the scattering block containing the target bath bounds the loss Gram matrix on that plane. An environment gauge then reduces the information bound to a cubic inequality. Rational estimates and a directed-rounding interval certificate establish the inequality for $0<p<1$ (Supplementary Sec.~\ref{SI-sec:multimode-n1-proof}). A pure-loss limit extends the bound to $p=1$.
\end{proof}

The three-port value also defines an exact frontier when the incident photons are restricted to one source mode.

\begin{corollary}[One occupied source mode]\label{cor:single-source-frontier}
For a probe supported on the Fock space of one fixed source mode, with arbitrary finite detector dimension and an arbitrary inert reference, the reciprocal frontier at finite mean photon budget $E$ is
\begin{equation}\label{eq:single-source-frontier}
  \left.\cF_{\mathrm{rec}}^{\sup}(E,p)\right|_{\text{one occupied source mode}}
  =\frac{E}{g^2}\,\cC_{\mathrm{sym}}(p).
\end{equation}
The same frontier holds under every hard cutoff $N_{\max}\geq1$ with $0\leq E\leq N_{\max}$, and three-port counting with a flagged vacuum--Fock preparation attains it.
\end{corollary}

The channel-extension bound on the occupied transfer column is a generalized Rayleigh quotient that reduces to a scalar reciprocal port pair (Supplementary Prop.~\ref{SI-prop:single-source-frontier}). The scalar proof exposes the modal mechanism: the occupied mode must both excite the target and maintain carrier transmission $|a|=(1+c_p)/2$, reserving $|S_{bb}|^2=c_p^2$ of the target-bath row and forcing $x+y=1-c_p^2<1$. A second, target-dark source mode decouples noise shaping from excitation and lets the reciprocal-square construction approach the mean-energy frontier as $E$ grows. At a finite multiphoton cutoff with multiple occupied source modes, the exact reciprocal frontier remains within the bracket in \cref{eq:rec_cutoff_bracket}.

\begin{corollary}[Classical mixtures of single-mode probes]\label{cor:classical-single-mode-mixtures}
Consider a finite, parameter-independent classical mixture of probes with branch probabilities $q_j$ satisfying $\sum_jq_j=1$. In branch $j$, the probe occupies one fixed source mode, which may differ between branches, and has mean incident energy $E_j$. Each branch may include an inert reference; the reciprocal network and access contractions are fixed across branches. If the classical branch record is retained, then
\begin{equation}
  \overline F_{\mathrm B}^{\mathrm{flag}}\leq\frac{\cC_{\mathrm{sym}}(p)}{g^2}\sum_jq_jE_j.
\end{equation}
Consequently, under a mean budget $\sum_jq_jE_j\leq E$, discarding the branch record cannot increase the bound $E\cC_{\mathrm{sym}}(p)/g^2$.
\end{corollary}

\begin{proof}
By the one-mode frontier, branch $j$ has upper-Bures information at most $E_j\cC_{\mathrm{sym}}(p)/g^2$. The direct-sum fidelity formula and the local Bures-angle expansion give $\overline F_{\mathrm B}^{\mathrm{flag}}\leq\sum_jq_j\overline F_{\mathrm B,j}$. Tracing out the flag is a parameter-independent channel and cannot increase the upper-Bures information.
\end{proof}

A classical switch between occupied source modes therefore does not close the modal gap. The reciprocal square approaches the unrestricted mean-energy frontier with a separable product of a coherent bright mode and a squeezed-vacuum target-dark spectator; source-mode entanglement is not required.

\begin{corollary}[Modal resource gap]\label{cor:modal-resource-gap}
For every $p>0$, the reciprocal frontier with one occupied source mode is strictly below the unrestricted mean-energy reciprocal frontier:
\begin{equation}
  \cC_{\mathrm{sym}}(p)
  < \frac{4p}{(1+\sqrt{1-p})^2}.
\end{equation}
Thus no single occupied source mode attains the unrestricted reciprocal mean-energy coefficient, regardless of its photon-number budget. A reciprocal square with one additional target-dark source mode approaches that coefficient as $E\to\infty$; at ideal access the ratio of the unrestricted coefficient to the one-mode coefficient is $4/(40\sqrt5-88)\simeq
\num{2.773}$.
\end{corollary}

\begin{proof}
Let $\Phi_p(x,y)=4pxy/(1-p+py)$. In the exchange-symmetric three-port, $x=y=(1-c_p^2)/2$, so $x+y=1-c_p^2<1$ and $y>0$ for every $p>0$. Its coefficient obeys $\cC_{\mathrm{sym}}(p)\leq\Phi_p(x,y)$. At fixed $y$, $\partial_x\Phi_p=4py/(1-p+py)>0$, and $x<1-y$. Hence
\[
  \cC_{\mathrm{sym}}(p)\leq\Phi_p(x,y)<\Phi_p(1-y,y)\leq\max_{x',y'\geq0,\ x'+y'\leq1}\Phi_p(x',y')=\frac{4p}{(1+\sqrt{1-p})^2}.
\]
The exact algebraic certificate is retained in Supplementary Eq.~\eqref{SI-eq:modal-gap}. The target-dark spectator construction and its asymptotic convergence are given by \cref{thm:spectator,eq:finite_energy_scalings}.
\end{proof}

\begin{table}[thb]
\centering
\footnotesize
\caption{Normalized local-information frontiers and their status for $E>0$. At regular points, the upper-Bures information equals the SLD-QFI; dark-port saturation is an upper-Bures statement and need not identify the shift sign.}
\label{tab:frontiers}
\begin{tabularx}{\linewidth}{@{}>{\raggedright\arraybackslash}p{0.21\linewidth}>{\raggedright\arraybackslash}p{0.18\linewidth}>{\centering\arraybackslash}p{0.23\linewidth}>{\raggedright\arraybackslash}X@{}}
\toprule
Resource constraint & Network class & $g^2\mathcal F/E$ & Attainment or status \\
\midrule
Mean energy & General passive & $4p$ & Attained by a coherent probe on the directed cycle. \\
Mean energy & Reciprocal & $\dfrac{4p}{(1+\sqrt{1-p})^2}$ & Supremum approached by flagged bright branches with a squeezed spectator. \\
Coherent probes & Reciprocal & $p$ & Attained by the balanced reciprocal square. \\
One occupied source mode & Reciprocal & $\mathcal C_{\mathrm{sym}}(p)$ & Exact; attained by flagged three-port photon counting, with or without a hard cutoff. \\
$N_{\max}=1$ & Reciprocal multimode & $\mathcal C_{\mathrm{sym}}(p)$ & Exact for arbitrary finite port dimensions; attained by flagged three-port counting. \\
$N_{\max}\geq1$ & General passive & $4p$ (upper Bures) & Attained by a vacuum--$N_{\max}$-photon mixture and dark-port on/off detection. \\
$N_{\max}\geq2$ & Reciprocal multimode & $\mathcal C_{\mathrm{sym}}(p)\leq g^2\mathcal F/E\leq\dfrac{4p}{(1+\sqrt{1-p})^2}$ & Exact frontier remains open; the entries are the established lower and upper bounds. \\
\bottomrule
\end{tabularx}
\end{table}

\subsection{Finite-energy sharpness and the target-dark spectator}
\label{sec:sharpness}

To understand how quantum probes approach the reciprocal frontier, decompose any nonzero rank-one tangent as $\dot T_0=\sigma uv^\dagger$ with unit vectors $u$ and $v$. For a selected detector mode $u$, define the target-dark projection weight and associated source mode
\begin{align}\label{eq:beta}
  &\beta=\|P_{v^\perp}T_0^\dagger u\|^2,
  &&s=\frac{P_{v^\perp}T_0^\dagger u}{\sqrt{\beta}},
  &&\text{for }\beta>0,
  &P_{v^\perp}=\Id-vv^\dagger.
\end{align}
As shown in Supplementary Sec.~\ref{SI-sec:target-dark}, $\beta$ equals the maximum selected-output transmissivity achievable by any normalized source mode orthogonal to $v$; hence a target-dark mode couples to $u$ if and only if $\beta>0$. Although $s$ produces zero nominal target excitation and carries no local parameter dependence, its attenuated field directly shapes the noise floor at $u$ in a way that is invariant under passive source and detector basis transformations. The reciprocal four-port square realizes $\beta=px$. If the source admits only one mode, the orthogonal subspace is empty and $\beta=0$.

For $0<p<1$, the reciprocal geometric optimum admits an explicit four-port Markovian realization with two source modes, one detector port, and one target-bath port, giving $\beta=px_*$ and $\sigma^2=px_*y_*/g^2$. Injecting squeezed vacuum with $N_2$ photons into $s$ alongside a coherent displacement of $E-N_2$ photons in $v$ yields the reduced selected-mode QFI
\begin{equation}\label{eq:square_witness}
  {\FQ}_{\theta,u}  =\frac{4\sigma^2(E-N_2)}{1-\beta+\beta(\sqrt{N_2+1}-\sqrt{N_2})^2}.
\end{equation}
Equation~\eqref{eq:square_witness} reflects the standard lossy-displacement mechanism: the local signal grows as $\sigma\sqrt{E-N_2}$ while the output quadrature variance shrinks to $1-\beta+\beta e^{-2r}$ \cite{caves1981,pinel2013,safranek2015,banchi2015,fadel2025,latune2013,gardner2025}, with scattering geometry and reciprocity jointly fixing $\beta$ and $\sigma$. Since discarding other detector modes cannot increase QFI, \cref{eq:square_witness} provides a valid lower witness that approaches the reciprocal coefficient~\eqref{eq:rec_frontier} along the asymptotic sequence $E\to\infty$, $N_2\to\infty$, and $N_2/E\to0$.

\begin{theorem}[Finite-energy spectator frontier]\label{thm:spectator}
Fix a coherent state of energy $E-N_2$ in the sensitive input mode. Allow arbitrary states of mean energy at most $N_2$ in its orthogonal complement, including states entangled with an inert reference. Optimizing over reciprocal networks and measurements on the retained outputs and reference gives
\begin{align}\label{eq:finite_energy_spectator}
  &k(N_2)=1-(\sqrt{N_2+1}-\sqrt{N_2})^2,\\
  &\mathcal F_{\mathrm{rec}}^{\mathrm{spec}}(E,N_2,p)
    =\frac{4p(E-N_2)}{g^2[1+\sqrt{1-pk(N_2)}]^2},
  &&0\leq N_2\leq E,\quad 0<p\leq1,
\end{align}
A reciprocal square attains the frontier with one squeezed-vacuum spectator and aligned homodyne detection with an ideal phase reference.
\end{theorem}
The noise bound first fixes the optimal spectator at a selected output (Supplementary Sec.~\ref{SI-sec:restricted-displacement}). Optimizing the signal and noise geometry gives the envelope (Supplementary Sec.~\ref{SI-sec:finite-energy-spectator}). Joint detection changes the optimal combiner and gives the same network-optimized envelope, as shown below.

The envelope also determines how quickly this probe family approaches the mean-only reciprocal supremum:
\begin{align}\label{eq:finite_energy_scalings}
  &\mathcal F_{\mathrm{spec}}^\star(E,p):=
  \max_{0\leq N_2\leq E}\mathcal F_{\mathrm{rec}}^{\mathrm{spec}}(E,N_2,p),
  &&0<p\leq1,\\
  &a(p)=\frac{p}{4\sqrt{1-p}(1+\sqrt{1-p})}, &&0<p<1,\\
  &N_2^\star(E,p)\sim\sqrt{a(p)E},
  &&1-\frac{\mathcal F_{\mathrm{spec}}^\star(E,p)}
  {\mathcal F_{\mathrm{rec}}^{\sup}(E,p)}
  =2\sqrt{\frac{a(p)}{E}}+o(E^{-1/2}),\\
  &N_2^\star(E,1)\sim(E/2)^{2/3},
  &&1-\frac{\mathcal F_{\mathrm{spec}}^\star(E,1)}
  {4E/g^2}
  =3(4E)^{-1/3}+o(E^{-1/3}).
\end{align}
The crossover between these two asymptotic regimes occurs when $1-p=O(E^{-2/3})$ and is reflected in the allocation and relative-deficit panels (Fig.~\ref{fig:finite_energy_spectator}(b,c); see Supplementary Fig.~\ref{SI-fig:spectator-scaling} for the charged-LO scaling). For example, the optimized spectator family reaches \qty{90}{\percent} of its reciprocal supremum at $E\simeq
\num{103}$ for $p=
\num{0.81}$ and at $E\simeq
\num{5653}$ for ideal access.

\begin{figure}[thb]
\centering
\begin{minipage}[t]{0.48\linewidth}
\vspace{0pt}
\centering
\begin{tikzpicture}
\begin{axis}[
  width=0.95\linewidth,
  height=6.7cm,
  xlabel={$
u=N_2/E$},
  ylabel={$\mathcal F_{\mathrm{rec}}^{\mathrm{spec}}/\mathcal F_{\mathrm{rec}}^{\sup}$},
  xmin=0,xmax=1,ymin=0,ymax=1.06,
  grid=major,
  legend style={at={(0.5,-0.28)},anchor=north,legend columns=2,font=\scriptsize,draw=black!15,fill=white,fill opacity=0.96,text opacity=1,cells={anchor=west}},
  tick align=outside,
  domain=0:1,
  samples=151,
  title={(a) Finite-energy envelope},title style={at={(0,1)},anchor=south west,font=\small\bfseries}
]
\addplot[very thick,blue!70!cyan] {(1-x)*(1+sqrt(1-0.81))^2/(1+sqrt(1-0.81*(1-(sqrt(1*x+1)-sqrt(1*x))^2)))^2};
\addlegendentry{$E=1$}
\addplot[very thick,red!55!yellow,dashed] {(1-x)*(1+sqrt(1-0.81))^2/(1+sqrt(1-0.81*(1-(sqrt(10*x+1)-sqrt(10*x))^2)))^2};
\addlegendentry{$E=10$}
\addplot[very thick,green!55!cyan,dashdotted] {(1-x)*(1+sqrt(1-0.81))^2/(1+sqrt(1-0.81*(1-(sqrt(100*x+1)-sqrt(100*x))^2)))^2};
\addlegendentry{$E=100$}
\addplot[black,dotted,thick] {((1+sqrt(1-0.81))/2)^2};
\addlegendentry{Coherent}
\addplot[blue!60!magenta,loosely dashed,thick] {1.0571216235*(1+sqrt(1-0.81))^2/(4*0.81)};
\addlegendentry{3-port counting}
\end{axis}
\end{tikzpicture}
\end{minipage}\hfill
\begin{minipage}[t]{0.48\linewidth}
\vspace{0pt}
\centering
\begin{tikzpicture}
\begin{loglogaxis}[
  width=0.94\linewidth,height=3.6cm,
  xlabel={mean photon budget $E$},ylabel={$N_2^\star$},
  xmin=1e4,xmax=1e12,ymin=30,ymax=1e8,
  xtick={1e4,1e8,1e12},
  grid=major,tick align=outside,
  legend style={at={(0.03,0.97)},anchor=north west,font=\tiny,draw=black!15,fill=white,fill opacity=0.94,text opacity=1},
  title={(b) Optimal allocation},title style={at={(0,1)},anchor=south west,font=\scriptsize\bfseries}
]
\addplot[blue!70!cyan,very thick,mark=*,mark size=1.2pt] coordinates {(1e4,55.87764) (1e6,567.7967) (1e8,5687.041) (1e10,56879.54) (1e12,568804.0)};
\addlegendentry{$p=0.81$}
\addplot[red!80!yellow,very thick,dashed,mark=square*,mark size=1.1pt] coordinates {(1e4,280.8380) (1e6,6246.529) (1e8,135475.8) (1e10,2922852) (1e12,6.299517e7)};
\addlegendentry{$p=1$}
\end{loglogaxis}
\end{tikzpicture}

\vspace{2mm}
\begin{tikzpicture}
\begin{loglogaxis}[
  width=0.94\linewidth,height=3.6cm,
  xlabel={mean photon budget $E$},
  ylabel={$1-\mathcal F_{\mathrm{spec}}^\star/\mathcal F_{\mathrm{rec}}^{\sup}$},
  xmin=1e4,xmax=1e12,ymin=5e-7,ymax=0.15,
  xtick={1e4,1e8,1e12},
  grid=major,tick align=outside,
  legend style={at={(0.50,-0.72)},anchor=north,legend columns=2,font=\tiny,draw=black!15,fill=white,fill opacity=0.94,text opacity=1},
  title={(c) Relative deficit},title style={at={(0,1)},anchor=south west,font=\scriptsize\bfseries}
]
\addplot[very thick,blue!70!cyan,mark=*,mark size=1.2pt] coordinates {(1e4,0.01124364) (1e6,0.001136279) (1e8,0.0001137477) (1e10,0.00001137597) (1e12,0.000001137609)};
\addlegendentry{$p=0.81$}
\addplot[very thick,red!80!yellow,dashed,mark=square*,mark size=1.1pt] coordinates {(1e4,0.08353695) (1e6,0.01870131) (1e8,0.004062426) (1e10,0.0008767779) (1e12,0.0001889683)};
\addlegendentry{$p=1$}
\addplot[black!65,densely dotted,forget plot] coordinates {(1e4,0.01124364) (1e12,0.000001124364)};
\addplot[black!65,densely dotted,forget plot] coordinates {(1e4,0.08353695) (1e12,0.0001800)};
\node[font=\tiny,black!75,anchor=south east,fill=white,inner sep=1pt] at (axis cs:8e10,2.1e-6) {$E^{-1/2}$};
\node[font=\tiny,black!75,anchor=south east,fill=white,inner sep=1pt] at (axis cs:8e10,3.0e-4) {$E^{-1/3}$};
\end{loglogaxis}
\end{tikzpicture}
\end{minipage}
\caption{Finite-energy performance of the optimized squeezed-spectator family. \textbf{(a)}~Normalized envelope versus spectator fraction $
u=N_2/E$ at $p=
\num{0.81}$, with coherent and three-port counting benchmarks. \textbf{(b)}~Numerically optimized spectator allocation $N_2^\star(E,p)$ for $p=
\num{0.81}$ and ideal access; the respective asymptotic scalings are $E^{1/2}$ and $E^{2/3}$. \textbf{(c)}~Relative deficit below the reciprocal mean-energy supremum, showing the asymptotic slopes $-1/2$ and $-1/3$.}
\label{fig:finite_energy_spectator}
\end{figure}
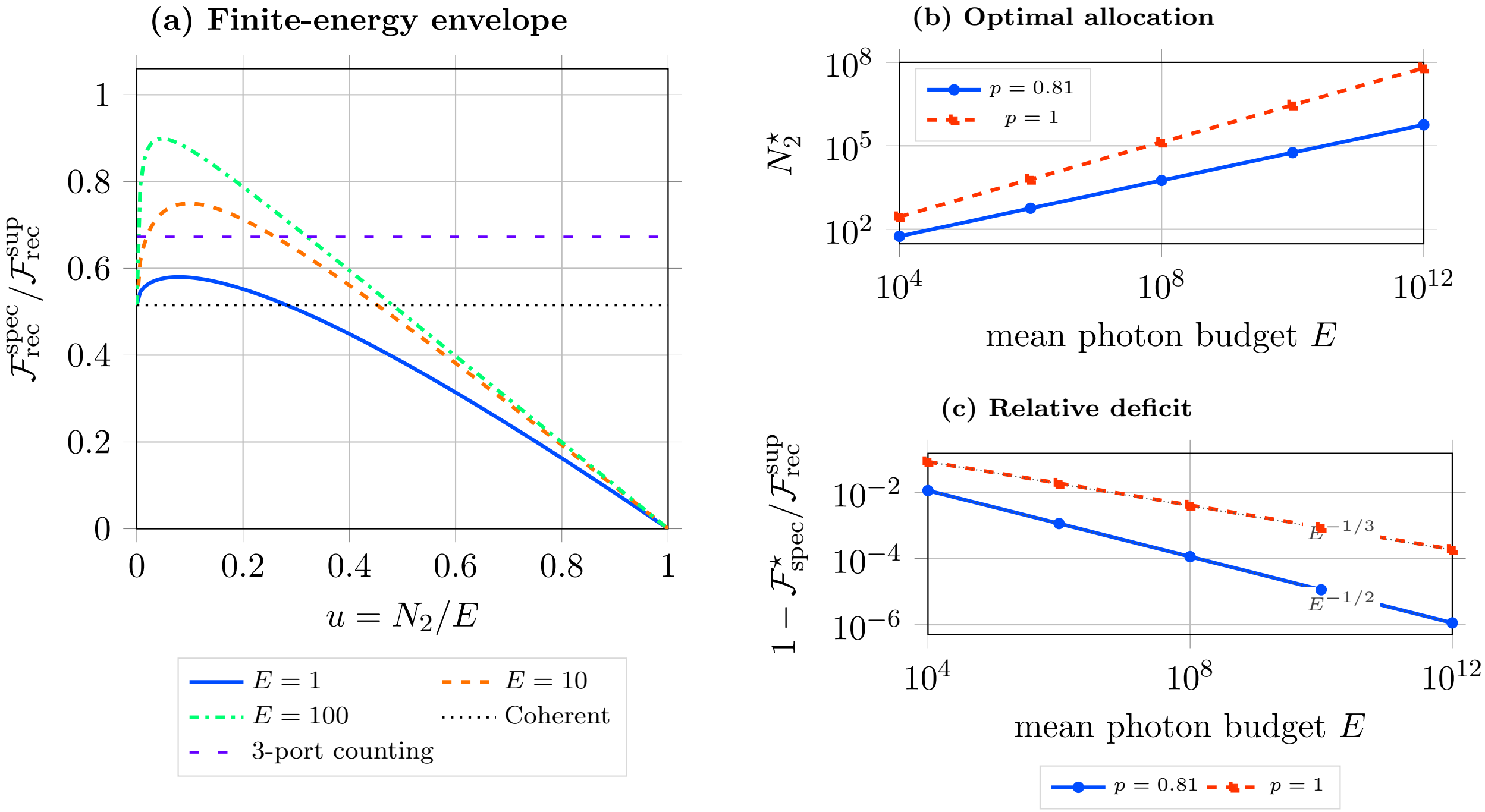

\subsubsection{Joint detection across retained ports}
\label{sec:multimode-detection}

The selected output mode used in the preceding finite-energy witness need not be the optimal receiver when several detector ports are retained. Write the local tangent as $\dot T_0=\sigma u_0v^\dagger$, let $P_\perp=\Id-vv^\dagger$, and define the spectator transfer $A=T_0P_\perp$. For a fixed coherent amplitude $\alpha$ in the sensitive input mode $v$, the output displacement derivative is $j=\alpha\dot T_0v$. Allow arbitrary spectator states with mean photon number at most $N_2$, including states entangled with an inert reference, and define
\begin{align}\label{eq:multimode-readout}
  &
\nu_2=(\sqrt{N_2+1}-\sqrt{N_2})^2,
  &&k=1-
\nu_2,
  &&G=\Id-kAA^\dagger,\\
  &\mathcal F_{\mathrm{all}}^\star=4j^\dagger G^{-1}j,\label{eq:multimode-information}
  &&G\succeq
\nu_2\Id>0.
\end{align}
The upper bound applies to arbitrary spectator states and inert references. A squeezed vacuum attains it, giving the Gaussian displacement QFI \cite{pinel2013,matsubara2019,he2026}. For $j
e0$, the receiver homodynes the matched output mode $u_\star$ and the probe squeezes the mode $s_\star$ when $A^\dagger u_\star
e0$, with
\begin{align}\label{eq:matched-combiner}
  &u_\star=\frac{G^{-1}j}{\|G^{-1}j\|},
  &&s_\star=\frac{A^\dagger u_\star}{\|A^\dagger u_\star\|}.
\end{align}
A passive output combiner followed by one phase-aligned homodyne implements this readout. The response-aligned mode $u_0$ is optimal only when $j$ is an eigenvector of $AA^\dagger$ (for $k>0$); otherwise the optimal combiner weights all detector ports according to the output-noise matrix $G$.

Applying the access inequalities to \cref{eq:multimode-readout,eq:multimode-information} gives, at fixed $N_2$,
\begin{align}
  &\mathcal F_{\mathrm{all}}^\star
  \leq\frac{4p(E-N_2)xy}{g^2(1-kp+kpy)}.
\end{align}
The reciprocal constraint $x+y\leq1$ reproduces the finite-energy envelope in \cref{eq:finite_energy_spectator}; general passive routing is maximized at $x=y=1$ and $N_2=0$. Thus retaining all detector modes changes the optimal receiver but not the class frontiers or the spectator-envelope scaling laws.

In a six-mode reciprocal square-plus-bypass model with detector efficiencies $
\num{0.95}$ and $
\num{0.20}$, one coherent photon and one squeezed spectator photon give $g^2\FQ=
\num{1.191}$ for the matched output mode. By comparison, the response-aligned readout achieves $g^2\FQ=
\num{1.028}$ under the same ideal phase reference and source energy. The noise-matched homodyne therefore raises this model's Fisher information by \qty{15.8}{\percent}.

\subsection{Operational receiver comparisons}
\label{sec:operational}

\subsubsection{Finite-sample discrimination and detection}
\label{sec:main-finite-sample}

\begin{figure}[thpb]
\centering
\begin{minipage}[t]{0.48\linewidth}
\centering
\begin{tikzpicture}
\begin{axis}[
  width=0.95\linewidth,
  height=5.2cm,
  xlabel={independent uses $M$},
  ylabel={equal-prior error $P_{\mathrm e}^{(M)}$},
  xmin=0,xmax=65,ymin=0,ymax=0.53,
  grid=major,
  legend style={at={(0.5,-0.39)},anchor=north,legend columns=2,font=\scriptsize,draw=black!15,fill=white,fill opacity=0.96,text opacity=1,cells={anchor=west}},
  tick align=outside,
  title={(a) Signed ($+h_*$ vs $-h_*$)},title style={at={(0,1)},anchor=south west,font=\scriptsize\bfseries}
]
\addplot[very thick,blue!60!magenta,mark=*,mark size=1.4pt] coordinates {(1,0.39320) (2,0.34591) (4,0.31986) (8,0.24563) (12,0.19704) (16,0.16167) (24,0.11330) (32,0.08221) (48,0.04626) (64,0.02530)};
\addlegendentry{3-port counting}
\addplot[very thick,blue!70!cyan,mark=square*,mark size=1.3pt] coordinates {(1,0.41113) (2,0.37536) (4,0.32661) (8,0.26259) (12,0.21823) (16,0.18444) (24,0.13555) (32,0.10190) (48,0.05981) (64,0.03615)};
\addlegendentry{Squeezed hom.}
\addplot[thick,black,dashed] coordinates {(1,0.41615) (2,0.38229) (4,0.33595) (8,0.27460) (12,0.23160) (16,0.19848) (24,0.14977) (32,0.11547) (48,0.07117) (64,0.04512)};
\addlegendentry{Coherent hom.}
\addplot[very thick,red!80!yellow] coordinates {(1,0.5) (64,0.5)};
\addlegendentry{Dark-port on/off}
\addplot[thick,brown!80!black,densely dotted,mark=triangle*,mark size=1.3pt] coordinates {(1,0.49505) (2,0.49015) (4,0.48049) (8,0.46174) (12,0.44372) (16,0.42641) (24,0.39378) (32,0.36365) (48,0.31013) (64,0.26449)};
\addlegendentry{Rare-branch floor}
\end{axis}
\end{tikzpicture}
\end{minipage}\hfill
\begin{minipage}[t]{0.48\linewidth}
\centering
\begin{tikzpicture}
\begin{axis}[
  width=0.95\linewidth,
  height=5.2cm,
  xlabel={independent uses $M$},
  ylabel={equal-prior error $P_{\mathrm e}^{(M)}$},
  xmin=0,xmax=65,ymin=0,ymax=0.53,
  grid=major,
  legend style={at={(0.5,-0.39)},anchor=north,legend columns=2,font=\scriptsize,draw=black!15,fill=white,fill opacity=0.96,text opacity=1,cells={anchor=west}},
  tick align=outside,
  title={(b) Unsigned ($0$ vs $|h_*|$)},title style={at={(0,1)},anchor=south west,font=\scriptsize\bfseries}
]
\addplot[very thick,red!80!yellow,mark=diamond*,mark size=1.5pt] coordinates {(1,0.47618) (2,0.45349) (4,0.41130) (8,0.33834) (12,0.27832) (16,0.22895) (24,0.15492) (32,0.10483) (48,0.04800) (64,0.02198)};
\addlegendentry{Dark-port on/off}
\addplot[very thick,blue!60!magenta,mark=*,mark size=1.4pt] coordinates {(1,0.49617) (2,0.49204) (4,0.47455) (8,0.45032) (12,0.42620) (16,0.40070) (24,0.36455) (32,0.32922) (48,0.27222) (64,0.22723)};
\addlegendentry{3-port counting}
\addplot[very thick,blue!70!cyan,mark=square*,mark size=1.3pt] coordinates {(1,0.49395) (2,0.48799) (4,0.47638) (8,0.45426) (12,0.43354) (16,0.41409) (24,0.37862) (32,0.34715) (48,0.29398) (64,0.25101)};
\addlegendentry{Squeezed hom.}
\addplot[thick,black,dashed] coordinates {(1,0.49461) (2,0.48931) (4,0.47893) (8,0.45906) (12,0.44031) (16,0.42260) (24,0.38999) (32,0.36072) (48,0.31047) (64,0.26908)};
\addlegendentry{Coherent hom.}
\end{axis}
\end{tikzpicture}
\end{minipage}
\caption{Exact equal-prior decision errors for the specified receivers and a finite-sample lower bound for the rare-branch strategy at $p=
\num{0.81}$, $E=
\num{1}$, and $h_*=
\num{0.25}$ over $M$ independent uses. The rare-branch strategy uses a nonreciprocal directed cycle; the three-port and dark-port strategies use reciprocal networks. Homodyne uses an ideal phase reference outside $E$. \textbf{(a)}~Signed discrimination between $h=+h_*$ and $h=-h_*$, including the rare-branch error lower bound $\frac12(100/101)^M$ of Corollary~\ref{cor:rare-branch} ($q=
\num{1}/
\num{101}$, $g^2F\simeq
\num{1.398}$). \textbf{(b)}~Symmetric unsigned detection between $H_0\colon h=
\num{0}$ and $H_1\colon |h|=h_*$ (equiprobable unknown fixed sign; Supplementary Sec.~\ref{SI-sec:finite-sample-comparison}).}
\label{fig:finite_sample}
\end{figure}
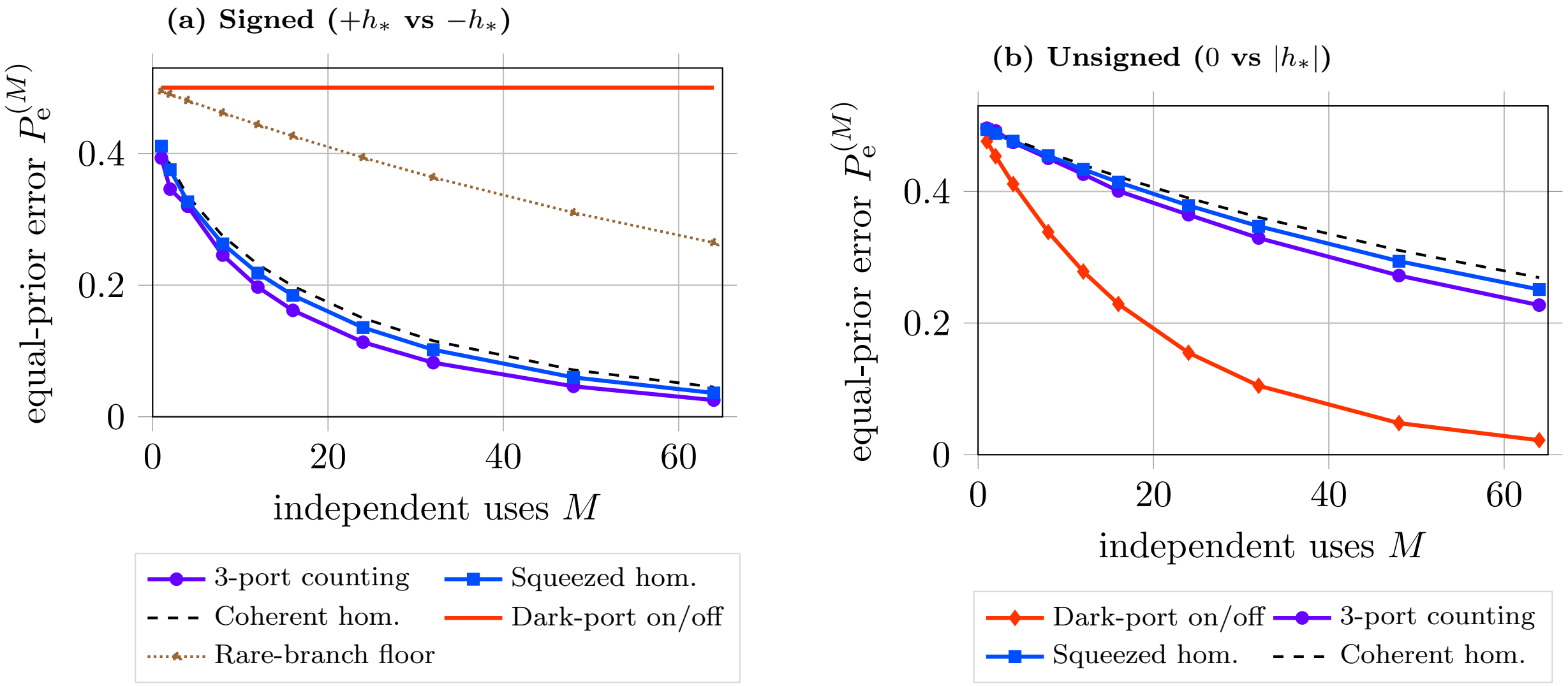

Non-asymptotic performance depends on both the decision task and the photon-number tail (\cref{fig:finite_sample}). For signed discrimination between $h=+h_*$ and $h=-h_*$ at $p=
\num{0.81}$, $E=
\num{1}$, and $h_*=
\num{0.25}$, exact binomial evaluation (Supplementary Eq.~\eqref{SI-eq:symport-finite-risk}) gives error $
\num{0.162}$ at $M=
\num{16}$ for three-port counting, versus $
\num{0.184}$ for squeezed homodyne and $
\num{0.198}$ for coherent homodyne (\cref{fig:finite_sample}a). At $E=
\num{10}$ and $h_*=
\num{0.15}$, squeezed homodyne achieves $
\num{0.022}$ versus $
\num{0.028}$ for counting at the same $M$. The charged-flag rare-branch lower bound $\frac12(100/101)^M$ stays at $
\num{0.426}$ ($M=
\num{16}$) and $
\num{0.264}$ ($M=
\num{64}$), illustrating the decoupling between local QFI and finite-sample error. Because dark-port click statistics are even in $h$, dark-port on/off yields error $1/2$ on the signed task. In the separate symmetric unsigned-detection task ($H_0\colon h=
\num{0}$ versus $H_1\colon |h|=h_*$, equiprobable unknown fixed sign; \cref{fig:finite_sample}b), dark-port on/off reaches the lowest error ($
\num{0.022}$ at $M=
\num{64}$ versus $
\num{0.227}$ for counting and $
\num{0.251}$ for squeezed homodyne; Supplementary Sec.~\ref{SI-sec:finite-sample-comparison}).

\subsubsection{Finite-energy local oscillator and phase jitter}
\label{sec:main-finite-lo}

A coherent local oscillator contributes $N_{\mathrm{LO}}$ photons to the total budget $E_{\mathrm{tot}}=E_c+N_2+N_{\mathrm{LO}}$. For the reciprocal square, the measured photocount difference $\Delta n$ has a moment sensitivity $\mathcal I_{\Delta n}^{(2)}=(\partial_\theta\mathbb E[\Delta n])^2/\operatorname{Var}(\Delta n)$ at the operating point. Its denominator includes the exact excess noise $pxN_2$ from the finite oscillator. Averaging over independent Gaussian phase jitter gives a lower bound on the Fisher information of the full difference distribution (Supplementary Eq.~\eqref{SI-eq:finite-lo-fisher}) \cite{civesEsclop2000weakLO,jarzyna2012}.

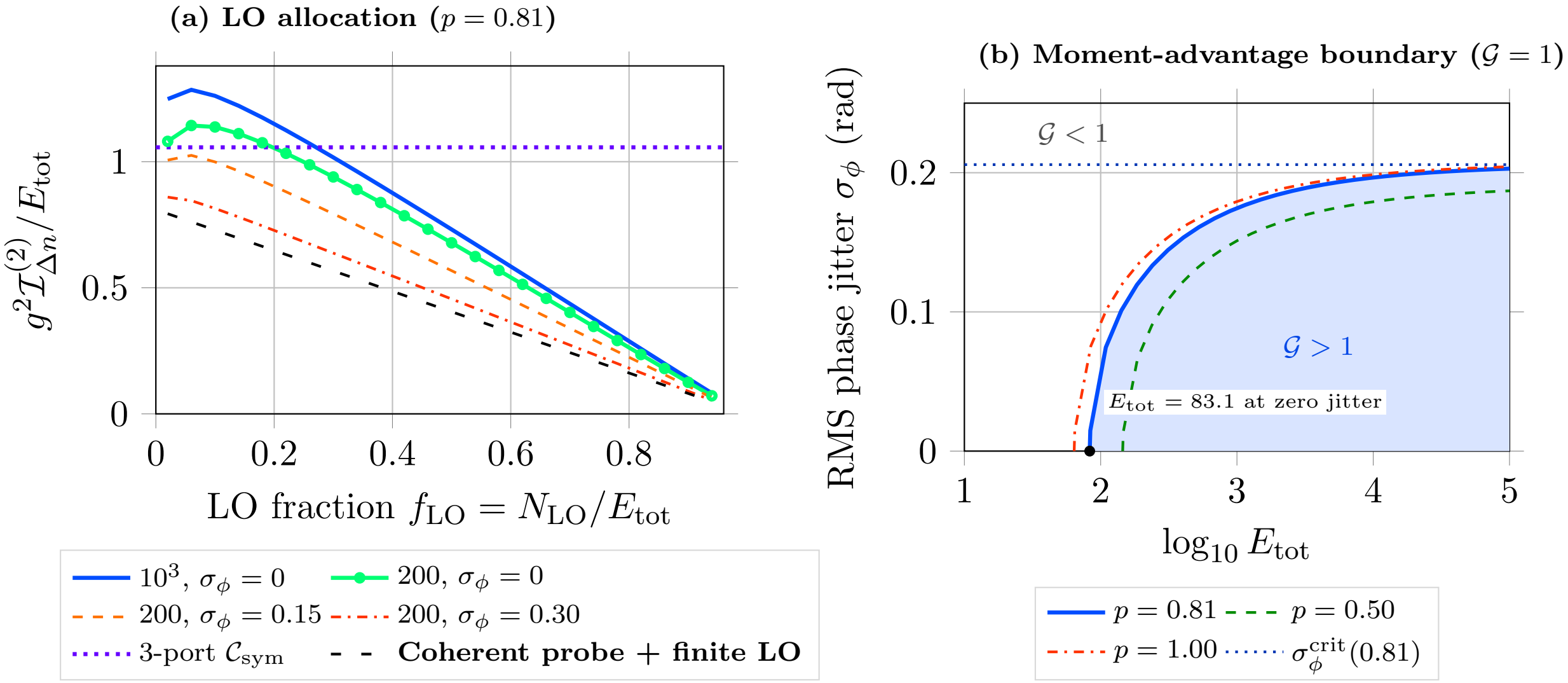
\begin{figure}[thpb]
\centering
\begin{minipage}[t]{0.48\linewidth}
\centering
\begin{tikzpicture}
\begin{axis}[
  width=0.95\linewidth,
  height=5.2cm,
  xlabel={LO fraction $f_{\mathrm{LO}}=N_{\mathrm{LO}}/E_{\mathrm{tot}}$},
  ylabel={$g^2\mathcal I_{\Delta n}^{(2)}/E_{\mathrm{tot}}$},
  xmin=0,xmax=0.96,ymin=0,ymax=1.38,
  grid=major,
  legend style={at={(0.5,-0.39)},anchor=north,legend columns=2,font=\scriptsize,draw=black!15,fill=white,fill opacity=0.96,text opacity=1,cells={anchor=west}},
  tick align=outside,
  title={(a) LO allocation ($p=0.81$)},title style={at={(0,1)},anchor=south west,font=\scriptsize\bfseries}
]
\addplot[very thick,blue!70!cyan] coordinates {(0.02,1.2485) (0.06,1.2852) (0.10,1.2613) (0.14,1.2218) (0.18,1.1752) (0.22,1.1247) (0.26,1.0718) (0.30,1.0172) (0.34,0.9615) (0.38,0.9048) (0.42,0.8475) (0.46,0.7897) (0.50,0.7315) (0.54,0.6730) (0.58,0.6141) (0.62,0.5551) (0.66,0.4959) (0.70,0.4367) (0.74,0.3773) (0.78,0.3179) (0.82,0.2586) (0.86,0.1994) (0.90,0.1404) (0.94,0.0820)};
\addlegendentry{$10^3$, $\sigma_\phi=0$}
\addplot[very thick,green!55!cyan,mark=o,mark size=1.1pt] coordinates {(0.02,1.0808) (0.06,1.1436) (0.10,1.1378) (0.14,1.1114) (0.18,1.0752) (0.22,1.0333) (0.26,0.9877) (0.30,0.9396) (0.34,0.8896) (0.38,0.8382) (0.42,0.7857) (0.46,0.7324) (0.50,0.6784) (0.54,0.6239) (0.58,0.5689) (0.62,0.5136) (0.66,0.4580) (0.70,0.4023) (0.74,0.3466) (0.78,0.2908) (0.82,0.2352) (0.86,0.1799) (0.90,0.1252) (0.94,0.0717)};
\addlegendentry{$200$, $\sigma_\phi=0$}
\addplot[thick,red!55!yellow,dashed] coordinates {(0.02,1.0064) (0.06,1.0252) (0.10,0.9993) (0.14,0.9633) (0.18,0.9231) (0.22,0.8809) (0.26,0.8375) (0.30,0.7934) (0.34,0.7489) (0.38,0.7039) (0.42,0.6588) (0.46,0.6134) (0.50,0.5679) (0.54,0.5223) (0.58,0.4766) (0.62,0.4308) (0.66,0.3850) (0.70,0.3392) (0.74,0.2933) (0.78,0.2474) (0.82,0.2015) (0.86,0.1556) (0.90,0.1098) (0.94,0.0643)};
\addlegendentry{$200$, $\sigma_\phi=0.15$}
\addplot[thick,red!80!yellow,dashdotted] coordinates {(0.02,0.8596) (0.06,0.8456) (0.10,0.8147) (0.14,0.7807) (0.18,0.7455) (0.22,0.7098) (0.26,0.6738) (0.30,0.6376) (0.34,0.6014) (0.38,0.5650) (0.42,0.5286) (0.46,0.4921) (0.50,0.4556) (0.54,0.4191) (0.58,0.3825) (0.62,0.3460) (0.66,0.3094) (0.70,0.2728) (0.74,0.2363) (0.78,0.1997) (0.82,0.1631) (0.86,0.1265) (0.90,0.0899) (0.94,0.0534)};
\addlegendentry{$200$, $\sigma_\phi=0.30$}
\addplot[very thick,blue!60!magenta,dotted] coordinates {(0,1.0571) (0.96,1.0571)};
\addlegendentry{3-port $\cC_{\mathrm{sym}}$}
\addplot[thick,black,loosely dashed] coordinates {(0.02,0.7938) (0.06,0.7614) (0.10,0.7290) (0.14,0.6966) (0.18,0.6642) (0.22,0.6318) (0.26,0.5994) (0.30,0.5670) (0.34,0.5346) (0.38,0.5022) (0.42,0.4698) (0.46,0.4374) (0.50,0.4050) (0.54,0.3726) (0.58,0.3402) (0.62,0.3078) (0.66,0.2754) (0.70,0.2430) (0.74,0.2106) (0.78,0.1782) (0.82,0.1458) (0.86,0.1134) (0.90,0.0810) (0.94,0.0486)};
\addlegendentry{\textbf{Coherent probe + finite LO}}
\end{axis}
\end{tikzpicture}
\end{minipage}\hfill
\begin{minipage}[t]{0.48\linewidth}
\centering
\begin{tikzpicture}
\begin{axis}[
  width=0.92\linewidth,
  height=5.2cm,
  xlabel={$\log_{10}E_{\mathrm{tot}}$},
  ylabel={RMS phase jitter $\sigma_\phi$ (\si{\radian})},
  xmin=1.0,xmax=5.0,ymin=0,ymax=0.25,
  grid=major,
  legend style={at={(0.5,-0.39)},anchor=north,legend columns=2,font=\scriptsize,draw=black!15,fill=white,fill opacity=0.96,text opacity=1,cells={anchor=west}},
  tick align=outside,
  title={(b) Moment-advantage boundary ($\mathcal G=1$)},title style={at={(0,1)},anchor=south west,font=\scriptsize\bfseries}
]
\addplot[fill=blue!70!cyan!15,draw=none,forget plot] coordinates {(1.9197,0.00000) (1.9240,0.01475) (2.0379,0.07455) (2.1519,0.10103) (2.2658,0.11940) (2.3797,0.13337) (2.4936,0.14445) (2.6076,0.15348) (2.7215,0.16094) (2.8354,0.16719) (2.9493,0.17247) (3.0633,0.17695) (3.1772,0.18079) (3.2911,0.18407) (3.4050,0.18690) (3.5190,0.18935) (3.6329,0.19146) (3.7468,0.19329) (3.8607,0.19488) (3.9747,0.19627) (4.0886,0.19747) (4.2025,0.19852) (4.3164,0.19943) (4.4304,0.20023) (4.5443,0.20093) (4.6582,0.20154) (4.7721,0.20207) (4.8861,0.20254) (5.0000,0.20294) (5.0000,0.00000)} -- cycle;
\addplot[very thick,blue!70!cyan] coordinates {(1.9197,0.00000) (1.9240,0.01475) (2.0379,0.07455) (2.1519,0.10103) (2.2658,0.11940) (2.3797,0.13337) (2.4936,0.14445) (2.6076,0.15348) (2.7215,0.16094) (2.8354,0.16719) (2.9493,0.17247) (3.0633,0.17695) (3.1772,0.18079) (3.2911,0.18407) (3.4050,0.18690) (3.5190,0.18935) (3.6329,0.19146) (3.7468,0.19329) (3.8607,0.19488) (3.9747,0.19627) (4.0886,0.19747) (4.2025,0.19852) (4.3164,0.19943) (4.4304,0.20023) (4.5443,0.20093) (4.6582,0.20154) (4.7721,0.20207) (4.8861,0.20254) (5.0000,0.20294)};
\addlegendentry{$p=0.81$}
\addplot[thick,green!55!black,dashed] coordinates {(2.1615,0.00000) (2.1658,0.01366) (2.2708,0.06658) (2.3758,0.09040) (2.4807,0.10708) (2.5857,0.11987) (2.6907,0.13010) (2.7956,0.13849) (2.9006,0.14548) (3.0056,0.15139) (3.1105,0.15641) (3.2155,0.16072) (3.3205,0.16443) (3.4255,0.16764) (3.5304,0.17042) (3.6354,0.17285) (3.7404,0.17496) (3.8453,0.17681) (3.9503,0.17843) (4.0553,0.17985) (4.1602,0.18110) (4.2652,0.18220) (4.3702,0.18317) (4.4752,0.18402) (4.5801,0.18477) (4.6851,0.18543) (4.7901,0.18602) (4.8950,0.18653) (5.0000,0.18699)};
\addlegendentry{$p=0.50$}
\addplot[thick,red!80!yellow,dashdotted] coordinates {(1.8057,0.00000) (1.8100,0.01468) (1.9282,0.07553) (2.0463,0.10240) (2.1645,0.12103) (2.2826,0.13517) (2.4007,0.14637) (2.5189,0.15547) (2.6370,0.16298) (2.7552,0.16925) (2.8733,0.17452) (2.9915,0.17899) (3.1096,0.18280) (3.2278,0.18605) (3.3459,0.18884) (3.4641,0.19124) (3.5822,0.19331) (3.7004,0.19509) (3.8185,0.19664) (3.9367,0.19798) (4.0548,0.19913) (4.1730,0.20014) (4.2911,0.20101) (4.4093,0.20177) (4.5274,0.20243) (4.6456,0.20300) (4.7637,0.20350) (4.8819,0.20394) (5.0000,0.20432)};
\addlegendentry{$p=1.00$}
\addplot[blue!70!cyan!70!black,dotted,thick] coordinates {(1.0,0.20582) (5.0,0.20582)};
\addlegendentry{$\sigma_\phi^{\mathrm{crit}}(0.81)$}
\addplot[black,only marks,mark=*,mark size=1.4pt,forget plot] coordinates {(1.9197,0)};
\node[font=\tiny,anchor=west,fill=white,inner sep=1pt] at (axis cs:2.02,0.035) {$E_{\mathrm{tot}}=83.1$ at zero jitter};

\node[font=\scriptsize,blue!70!cyan!90!black] at (axis cs:3.6,0.075) {$\mathcal G>1$};

\node[font=\scriptsize,black!70] at (axis cs:1.8,0.228) {$\mathcal G<1$};
\end{axis}
\end{tikzpicture}
\end{minipage}
\caption{Charged-LO balanced homodyne moment sensitivity versus reference-free three-port counting. \textbf{(a)}~Moment sensitivity per total photon $g^2\mathcal I_{\Delta n}^{(2)}/E_{\mathrm{tot}}$ versus local-oscillator fraction $f_{\mathrm{LO}}$ at $p=
\num{0.81}$, optimized over $(x,N_2)$ at fixed $f_{\mathrm{LO}}$ (legend lists $E_{\mathrm{tot}}$ and RMS jitter $\sigma_\phi$ in radians). \textbf{(b)}~Numerically optimized contours of the analytical moment-sensitivity expression, $\mathcal G:=g^2\mathcal I_{\Delta n}^{(2),\star}/[E_{\mathrm{tot}}\cC_{\mathrm{sym}}(p)]=
\num{1}$ in the $(E_{\mathrm{tot}},\sigma_\phi)$ plane; the shaded region marks where the optimized moment statistic exceeds counting at $p=
\num{0.81}$, the RMS phase jitter is an independent Gaussian shift between uses, and the boundary meets zero jitter at $E_{\mathrm{tot}}=\num{83.1}$. It is bounded above by the asymptote $\sigma_\phi^{\mathrm{crit}}(
\num{0.81})\simeq\qty{0.206}{\radian}$ (Supplementary Sec.~\ref{SI-sec:finite-lo}).}
\label{fig:finite_lo}
\end{figure}

Optimizing this statistic balances the photons spent on the oscillator against those available for signal and squeezing (\cref{fig:finite_lo}a). At $p=
\num{0.81}$, its crossover with three-port counting occurs at $
\num{83.1}$ total photons at zero jitter and at $
\num{363.9}$ photons for RMS jitter $\qty{0.15}{\radian}$ (\cref{fig:finite_lo}b). For RMS jitter above $\sigma_\phi^{\mathrm{crit}}\simeq\qty{0.206}{\radian}$, this optimized moment sensitivity remains below the counting benchmark at every energy. The conclusion is specific to the mean-and-variance statistic; the full photocount law may contain additional information (Supplementary Table~\ref{SI-tab:finite-lo-crossovers}). At zero jitter, the full-law crossing is numerically bracketed between $E_{\mathrm{tot}}=70$ and $83.1$ photons, below the moment threshold (Supplementary Table~\ref{SI-tab:finite-lo-near-crossover}). Numerically converged two-mode Fock-space evaluation at $E_{\mathrm{tot}}=
\num{20}$ and $p=
\num{0.81}$ confirms that the moment statistic captures more than \qty{99.1}{\percent} of the full joint two-port photocount Fisher information $F_{\mathrm{joint}}$ across the moment-optimal allocations ($\sigma_\phi\in[
\num{0},\qty{0.30}{\radian}]$), and more than \qty{98.2}{\percent} even at stronger squeezing ($N_2=
\num{0.50}$, $\sigma_\phi=\qty{0.30}{\radian}$), leaving all tested cases strictly below $\cC_{\mathrm{sym}}(
\num{0.81})$ (Supplementary Table~\ref{SI-tab:finite-lo-exact-cfi}).

\subsection{Robustness to uncertainty in the target-bath rate}
\label{sec:main-nuisance}

When the bath rate $g$ is unknown, its effect acts as a nuisance parameter in frequency-shift estimation \cite{suzuki2020nuisance}. The shift $\theta$ and the designated bath rate $g$ change the transfer along perpendicular complex directions, $\partial_gT=-(i/2)\partial_\theta T$. In the squeezed-spectator Gaussian output these changes displace conjugate quadratures. Aligned homodyne and regular three-port counting preserve the local frequency sensitivity in the presence of uncertainty in $g$, with rank-one classical Fisher matrices. To estimate both parameters within the reduced single-mode Gaussian model, a weighted dual-homodyne receiver attains the diagonal-weight Holevo bound (Supplementary Prop.~\ref{SI-prop:holevo-tg}); this characterizes the reduced Gaussian output rather than an optimization over arbitrary multiparameter networks and probes. At fixed bright-mode coherent photon number---rather than fixed total source energy---increasing the spectator squeezing improves frequency sensitivity while amplifying noise in the conjugate quadrature. At fixed total energy $E=1$ and fixed square weight $x_*$, the continuous maximum is $g^2F_{\theta\theta}=\num{0.8353}$ at $N_2=\num{0.1133}$; the nearby value $\num{0.831}$ at $N_2=\num{0.08}$ is the largest sampled table entry. The natural-scale Holevo cost rises from $\num{5.840}$ to $\num{14.973}$ between $N_2=0$ and $N_2=\num{0.50}$ (Supplementary Table~\ref{SI-tab:holevo-joint}). Here the natural-scale weight is $\mathcal W_{\mathrm{nat}}=\operatorname{diag}(1,1/4)$, corresponding to equal weighting of the dimensionless shifts $\theta$ and $g/2$.

\section{Discussion}
\label{sec:discussion}

The main result is a network-class information frontier set by reciprocal target-bath geometry. The access caps fix the optimal collection-to-excitation ratio, $y_*/x_* = \sqrt{1-p}$, shifting the balance from comparable paths at low access toward excitation near ideal access. Under a strict one-photon cutoff, reference-free counting in a reciprocal three-port attains the exact frontier for arbitrary finite port dimensions. With one occupied source mode, additional photons and classical switching among source modes do not recover the unrestricted reciprocal mean-energy frontier, even when the preparation record is retained. A target-dark source mode provides an independent noise-shaping resource; a product of a coherent bright mode and a squeezed-vacuum spectator approaches the larger frontier without source-mode entanglement.

These bounds complement frequency-sensing analyses of long-time measurement rates, continuous two-port driving, visible-port Raman sensing, and coherent non-Hermitian scattering, each of which addresses a different operational regime \cite{lauClerk2018,bao2021,tchodimou2026,wiersig2026}. Fixing the target-bath rate $g$ and imposing separate access caps in a single-use channel isolates the structural contribution of reciprocity (Supplementary Table~\ref{SI-tab:lit-position}). The reciprocal coefficient has the familiar algebraic form of the lossy-phase channel-extension factor, but the sensing channels are not equivalent under parameter-independent passive input and output transformations. For the reciprocal square, $T_0^\dagger\partial_h T_0$ is nonzero and nilpotent for $0<p<1$, whereas the corresponding invariant for a transmitting single-arm phase channel has a nonzero eigenvalue (Supplementary Sec.~\ref{SI-sec:coefficient}). The analysis uses channel-extension bounds for noisy metrology and connects joint frequency--loss compatibility to phase--loss estimation through the Holevo bound \cite{fujiwaraImai2008,escher2011,dldg2012,kolodynski2013,birchall2020,albarelli2019holevo}.

The receiver comparisons use distinct operational criteria. Regular three-port counting attains the one-photon local-information frontier without a phase reference, while finite-sample decision errors depend on the hypotheses and photon budget. Charging the local oscillator changes the moment sensitivity through both its photon cost and the finite-LO noise; the reported jitter crossover applies to this moment estimator, and does not determine the Fisher information in the full photocount distribution. For joint estimation, aligned homodyne estimates the frequency shift, while weighted dual homodyne accesses both displacement quadratures within the reduced Gaussian model.

Integrated silicon nitride photonics provides an illustrative component scale for the access and bath parameters \cite{frankis2019sinQ,liang2022sinCoupler}. At $\lambda=\qty{1550}{
ano\meter}$ and model partial quality factor $Q_b=
\num{7.3e5}$, chosen on the scale of a reported intrinsic microring quality factor \cite{frankis2019sinQ}, the bath rate is $g/(2\pi)=c/(\lambda Q_b)\simeq\qty{264.95}{\mega\hertz}$. We assign the reported TE-mode coupling loss of $\qty{0.85}{\decibel\per\facet}$ at this wavelength to each illustrative access stage, giving $p\simeq
\num{0.6761}$ and $\mathcal C_{\mathrm{sym}}(p)\simeq
\num{0.8335}$ \cite{liang2022sinCoupler}. For $E=
\num{1}$ photon per use and $M$ independent uses, the local Cram\'er--Rao scale is
\begin{equation}\label{eq:platform-crb}
  \Delta
u_{\mathrm{CRB}}\geq\frac{g}{2\pi\sqrt{M E\mathcal C_{\mathrm{sym}}(p)}}\simeq\frac{\qty{290.2}{\mega\hertz}}{\sqrt{M}},
\end{equation}
corresponding to a lower-bound scale of $\qty{1}{\mega\hertz}$ at $M\simeq
\num{8.42e4}$ uses under ideal detection. With illustrative detection efficiency $\eta_{\mathrm{det}}=
\num{0.85}$, the effective access product falls to $p\simeq
\num{0.5747}$, giving $\mathcal C_{\mathrm{sym}}(p)\simeq
\num{0.6818}$, a local bound of $\qty{320.9}{\mega\hertz}/\sqrt{M}$, and about $
\num{1.03e5}$ uses for the same $\qty{1}{\mega\hertz}$ scale. These are component-based estimates, not predictions for a demonstrated sensor; they assume the optimized reciprocal geometry. A restricted fabrication-tolerance calculation for the reciprocal three-port gives worst-sign retained fractions $\mathcal C_{\mathrm{fab}}/\mathcal C_{\mathrm{sym}}=
\num{0.999754}$ for a $\qty{10}{\percent}$ relative error in its return parameter and $
\num{0.962073}$ for a $\qty{5}{\degree}$ source--detector mixing imbalance at this $p$ (Supplementary Table~\ref{SI-tab:symport-fabrication}). These are perturbations within one reciprocal witness family, not a general disorder model; calibration errors and source imperfections remain unmodeled. For an independent detector dark-count probability $d$, the click probability becomes $q_d=d+(1-d)q$, and regular Bernoulli counting gives $F_d/F_0=(1-d)q/[d+(1-d)q]$. At $p=
\num{0.6761}$, this retains $\qty{99.95}{\percent}$ of regular three-port information for $d=
\num{e-4}$ and $\qty{95.4}{\percent}$ for $d=
\num{e-2}$, whereas any nonzero $d$ removes the nominal local Fisher information of an exactly dark port (Supplementary Sec.~\ref{SI-sec:symport-witness}). Directional routing offers a route to the passive ceiling in microwave circuits, while optical and optomechanical platforms can use the access product and local-oscillator cost to compare collection and readout strategies \cite{ranzani2015,lauClerk2018,bao2021}.

The conclusions apply to local sensing around a fixed carrier with vacuum in uncontrolled inputs. For a Gaussian temporal mode of width $\Delta\omega/g=
\num{0.10}$ at $p=
\num{0.81}$, a squeezed spectator supermode with its covariance-matched collective homodyne retains \qty{98.0}{\percent} of its monochromatic information; spectrally resolved and unresolved three-port counting retain \qty{94.4}{\percent} and \qty{93.7}{\percent}, respectively (Supplementary Sec.~\ref{SI-sec:finite-bandwidth}). The squeezed input is treated as one correlated temporal mode, and the resolved-counting Fisher information includes the no-click outcome. Broader bandwidth, thermal occupancy, preparation errors, and operating-point drift require separate analyses. The exact reciprocal frontier with multimode occupation and a finite multiphoton cutoff also remains open.

\section{Methods}

\subsection*{Scattering model and access constraints}

We model the network as a finite-dimensional, number-conserving Markovian scattering dilation with a single perturbed target mode $\ket t$ coupled to its designated inaccessible bath at rate $g$. Differentiating the resolvent yields the rank-one tangent $\dot T=iwz/g$ (\cref{eq:tangent}). Unitarity and the disjoint access caps enforce the coupling inequalities (\cref{eq:access_inequalities}) and, for reciprocal networks ($S=S^{\mathsf T}$), the budget $x+y\leq1$ (\cref{eq:reciprocity_budget}). Full matrix identities are given in Supplementary Secs.~\ref{SI-sec:identities} and~\ref{SI-sec:access-proof}.

\subsection*{Purification bounds and boundary limits}

We purify the retained scattering channel by adjoining an auxiliary loss output and allow a local parameter-dependent unitary on that output. Choosing the horizontal gauge $V^\dagger\dot V=0$ gives the Stinespring channel-extension bound \cite{fujiwaraImai2008,escher2011,dldg2012,kolodynski2013}, which reduces to the geometric objective in \cref{eq:scalar_bound}. At regular operating points this bounds the SLD-QFI; at dark or rank-changing points we use the upper-Bures information. Maximization gives the mean-energy frontiers, with pure-loss regularization at ideal access. Restricting the source to one occupied mode reduces the coefficient to a generalized Rayleigh quotient, bounded by the exact scalar-port optimum (Supplementary Prop.~\ref{SI-prop:single-source-frontier}). For the arbitrary-port one-photon theorem, a Schur complement and a two-dimensional environment gauge reduce the bound to polynomial inequalities; analytic estimates control endpoint regions, and interval arithmetic certifies the remaining domain (Supplementary Sec.~\ref{SI-sec:multimode-n1-proof}).

\subsection*{Circuit realizations and spectator optimization}

Three finite-dimensional Markovian circuits realize the bounds: the directed passive triangle (saturating the passive ceiling), the reciprocal four-port square (supporting a target-dark spectator $s$), and the exchange-symmetric reciprocal three-port (attaining $\cC_{\mathrm{sym}}(p)$ via regular photon counting). For fixed coherent amplitude in the sensitive input mode, maximizing the displacement information over spectator states, inert references, and joint detector readouts yields the finite-energy envelope (\cref{eq:finite_energy_spectator}) and matched combiner (\cref{eq:matched-combiner}). Explicit Hamiltonians, scattering matrices, and asymptotic expansions are detailed in Supplementary Secs.~\ref{SI-sec:sharpness} and~\ref{SI-sec:symport-witness}.

\subsection*{Finite-sample risks and receiver evaluation}

Equal-prior Bayes errors over $M$ independent uses follow from the exact binomial three-port count law, the finite-shift Gaussian homodyne error, and the even-symmetry dark-port click probability (Supplementary Sec.~\ref{SI-sec:finite-sample-comparison}). For joint $(\theta,g)$ estimation, the symmetric logarithmic derivatives, Uhlmann incompatibility, and Holevo Cram\'er--Rao bound follow from the fixed-covariance Gaussian model (Supplementary Sec.~\ref{SI-sec:holevo-joint}). For charged-LO comparisons, the coherent local oscillator enters $E_{\mathrm{tot}}=E_c+N_2+N_{\mathrm{LO}}$ with analytically averaged Gaussian phase jitter; allocations and crossovers for the moment sensitivity are obtained numerically and benchmarked against numerically converged two-mode Fock-space photocount Fisher information (Supplementary Sec.~\ref{SI-sec:finite-lo}). Narrowband robustness is evaluated by integrating the exact Markovian resolvents over a normalized Gaussian pulse spectrum (Supplementary Sec.~\ref{SI-sec:finite-bandwidth}).

\subsection*{Computer-assisted certificate and numerical conventions}
The multimode one-photon proof combines analytic bounds at the domain endpoints with a C11 interval certificate on the residual interior. The certificate uses outward-rounded IEEE-754 binary64 intervals, upward-directed rounding, and disabled floating-point contraction. Its production record reports \num{979193846} box evaluations; the archived independent-replay record covers \num{345} contiguous slices in eight bands and \num{680779885} evaluations, with no undecided boxes or stack overflows. The archive validator checks exact binary64 endpoints, slice coverage, source hashes, and recorded totals; it also provides a self-test and a full replay command. The thresholds, interval expressions, compiler settings, and verification logs are documented in Supplementary Sec.~\ref{SI-sec:multimode-n1-proof} and the verification archive. The separate purification-gauge optimization in the Supplementary Information is diagnostic and does not enter the proof. We use the dimensionless shift $h=\theta/g$ for local calculations; Fisher information for $\theta$ is related by $F_\theta=F_h/g^2$, and all frequency rates are angular frequencies.

\subsection*{Use of AI}
A large language model assisted with analytical proof structuring and numerical verification code. The authors reviewed and verified all derivations, numerical results, and text, and take full responsibility for the scientific content of the manuscript.

\section*{Data availability} The interval certificate and its verification scripts accompany this submission in \url{one_photon_frontier_verification_v1.0.zip}. The archive includes the recorded interval data and a standalone SymPy check of the analytic identities used in the proof. The numerical datasets and figure source files will be deposited in a versioned Zenodo archive with a permanent DOI upon acceptance.

\section*{Code availability} The submission archive contains the code for verifying and reproducing the one-photon interval certificate. The full source code and environment specifications will be archived alongside the numerical data upon acceptance.

\begin{acknowledgments}
This work received no funding.
Computational resources were provided by the Penavoraserver cluster (ThinkStation P720, \qty{128}{\giga\byte} RAM,
\num{48} cores) through Penabei Samafou.
\end{acknowledgments}

\section*{Author contributions}
J.D.: Methodology, Software, Investigation, Validation, Formal analysis. C.T.: Methodology, Validation, Formal analysis, Writing---review and editing. P.D.: Conceptualization, Methodology, Formal analysis, Writing---review and editing. S.G.N.E.: Conceptualization, Supervision, Validation, Writing---original draft, Writing---review and editing.

\section*{Competing interests}
The authors declare no competing interests.

\bibliographystyle{unsrt}
\bibliography{04_track_E_local_frequency_references}
\end{document}


\maketitle

\noindent This Supplementary Information presents the derivations and supporting analyses for the reciprocal frequency-sensing limits and probe strategies introduced in the main text.

\section{Scope and relation to previous frequency-sensing bounds}
\label{sec:scope-literature}

The comparison below separates the operating regimes and optimized quantities of closely related frequency-sensing studies from the single-use channel-QFI frontier established in the main text.

\begin{table}[htb]
\centering
\small
\caption{Position of the present work relative to closely related frequency-sensing studies.}
\label{tab:lit-position}
\begin{tabularx}{\linewidth}{@{}>{\raggedright\arraybackslash}p{0.20\linewidth}>{\raggedright\arraybackslash}p{0.35\linewidth}>{\raggedright\arraybackslash}X@{}}
\toprule
Study & Regime and quantity optimized & Distinction from the present scope \\
\midrule
Lau and Clerk~\cite{lauClerk2018} & Long-time measurement rates with overlapping reflection waveguides & Here the resource is incident photons per single use, with disjoint source and detector access and an inaccessible target bath. \\
Bao et al.~\cite{bao2021} & Continuous two-port coherent driving and reciprocal versus nonreciprocal sensing rates & Here the optimization gives mean-energy frontiers for arbitrary probes and an exact one-photon cutoff frontier. \\
Wiersig and Rotter~\cite{wiersig2026} & Coherent-state QFI in open non-Hermitian scattering & Here the bounds optimize over probe states and access-limited passive network classes. \\
Tchodimou et al.~\cite{tchodimou2026} & Visible-port Raman sensing and photon-counting limits & Here the target bath is inaccessible and the result is a network-class channel-QFI frontier, with an exact multimode one-photon case. \\
\bottomrule
\end{tabularx}
\end{table}

\section{Full-port scattering identities}
\label{sec:identities}

The main text defines the full unitary scattering matrix in the standard coupled-mode input--output form for open resonators \cite{fan2003,suh2004}:
\begin{align}\label{eq:S_full}
  S_\theta&=\Id-iW^\dagger R_\theta W,
  &&R_\theta=(\omega_c\Id-H_0-\theta P_t+i\Gamma/2)^{-1},
  &&P_t=\ket t\bra t.
\end{align}
Here, $\Gamma=WW^\dagger$, and the designated target-bath column is $W_b=\sqrt g\ket t$. Differentiating the resolvent yields $\partial_\theta R_\theta=R_\theta P_tR_\theta$. Because $\partial_\theta\Id=0$ and the source and detector ports are disjoint, the off-diagonal derivative reduces to
\begin{equation}\label{eq:SDI_derivative}
  \partial_\theta S_{DI} =-iW_D^\dagger R_\theta P_tR_\theta W_I.
\end{equation}
Furthermore, since the inaccessible target-bath port $b$ is disjoint from both $I$ and $D$, the identity term in $S_\theta$ vanishes on the cross-blocks, giving
\begin{align}
  &S_{Db}=-i\sqrt g\,W_D^\dagger R_\theta\ket t, &&S_{bI}=-i\sqrt g\,\bra t R_\theta W_I.
\end{align}
Consequently,
\begin{align}\label{eq:factorization}
  &\partial_\theta S_{DI}=\frac{i}{g}S_{Db}S_{bI}, &&\dot T=\frac{i}{g}wz.
\end{align}
This rank-one factorization reflects the rank-one perturbation $P_t$ and separates target excitation ($S_{bI}$) from response collection ($S_{Db}$). Here the coupled-mode representation uses identity background scattering; non-identity direct scattering matrices require verifying that both the target-bath factorization and port-basis reciprocity are preserved.

\section{Access inequalities and reciprocity budget}
\label{sec:access-proof}

Write $S_{KI}$ for a block of the full unitary scattering matrix. Unitarity on detector rows gives
\begin{equation}\label{eq:unitarity-row}
  S_{DI}S_{DI}^\dagger+S_{Db}S_{Db}^\dagger\preceq\Id_D,
\end{equation}
where the omitted terms are positive contributions from other source or bath ports. Using $D_I^\dagger D_I\preceq\eta_I\Id$,
\begin{subequations}
\begin{align}
  TT^\dagger&=D_DS_{DI}D_ID_I^\dagger S_{DI}^\dagger D_D^\dagger\\
  &\preceq\eta_I D_DS_{DI}S_{DI}^\dagger D_D^\dagger\\
  &\preceq\eta_I D_D(\Id_D-S_{Db}S_{Db}^\dagger)D_D^\dagger\\
  &\preceq p\Id_D-\eta_Iww^\dagger.\label{eq:TT_access_proof}
\end{align}
\end{subequations}
The individual vector bounds follow directly from the access-map ceilings:
\begin{align}\label{eq:zw_access_proof}
  &\|z\|^2 =S_{bI}D_ID_I^\dagger S_{bI}^\dagger\leq\eta_Ix, &&\|w\|^2\leq\eta_Dy.
\end{align}

Reciprocity is imposed on the full physical scattering matrix, including the designated inaccessible target-bath port. The condition $S=S^{\mathsf T}$ is written in a reciprocal port basis, which pairs each incoming channel with its time-reversed outgoing channel. A unitary basis change preserving this pairing acts by congruence, $S\mapsto U^{\mathsf T}SU$, and preserves symmetry; independent changes of the incoming and outgoing modal coordinates need not preserve the symmetric matrix representation. Symmetry of the accessible source-to-detector block alone does not imply the needed target-bath constraint. Unitarity gives $x\leq1$ and $y\leq1$; reciprocity identifies $\|S_{Db}\|^2=\|S_{bD}\|^2$. Since $I$ and $D$ are disjoint, excitation and collection occupy separate entries of the target-bath row. Including bath reflection, row normalization gives
\begin{align}\label{eq:row_budget_proof}
  x+y+|S_{bb}|^2+\sum_{k\notin I\cup D\cup\{b\}}|S_{bk}|^2&=1,
  &&x+y\leq1.
\end{align}
This reciprocity budget is port-geometric and applies to arbitrary network graphs and multimode realizations; its symmetry premise is the standard reciprocal scattering relation in a reciprocal port basis \cite{potton2004}.

\paragraph{Collinear inaccessible baths.}
If several inaccessible vacuum ports couple to the same target through real columns $W_{b_j}=\sqrt{g_j}\ket t$ in the reciprocal port basis, a real orthogonal rotation on those ports combines the columns into a single nonzero column $\sqrt{g_{\mathrm{col}}}\ket t$, with $g_{\mathrm{col}}=\sum_j g_j$. The rotation leaves $WW^\dagger$ and the accessible transfer block unchanged. Its orthogonal congruence preserves symmetry of the full scattering matrix. The bounds therefore apply with $g_{\mathrm{col}}$ in place of $g$. This is the aggregate rate of the collinear, inaccessible ports. Other losses can contribute to the measured linewidth.

\section[Channel-extension bound]{Channel-extension bound for $p<1$}
\label{sec:proof}

\subsection{Horizontal purification}

The purification gauge used here is a standard route to quantum-channel bounds: a parameter-dependent unitary on unobserved outputs selects a channel extension whose QFI bounds that of the retained channel \cite{fujiwaraImai2008,escher2011,kolodynski2013}.

Let $n_I=\dim I$. From \cref{eq:TT_access_proof} and equality of operator norms, $T^\dagger T\preceq p\Id_I$. At the operating point, choose the positive loss factor $L_0=(\Id_I-T_0^\dagger T_0)^{1/2}$. In a neighborhood, write the isometry with a parameter-dependent environment unitary and the square loss factor
\begin{align}\label{eq:loss_factor}
  &L_\theta=U_\theta(\Id_I-T_\theta^\dagger T_\theta)^{1/2},
  &&V_\theta=\begin{pmatrix}T_\theta\\L_\theta\end{pmatrix},
  &&U_{\theta_0}=\Id_I.
\end{align}
The loss factor is invertible and $V_\theta^\dagger V_\theta=\Id_I$. This auxiliary purification represents the reduced channel independently of the physical number of bath modes. Choose the derivative of the environment unitary $U_\theta$ to enforce $V^\dagger\dot V=0$ at the operating point. Differentiating $V^\dagger V=\Id_I$ makes the ungauged $V^\dagger\dot V$ anti-Hermitian, and the invertible $L$ allows it to be cancelled by $L^\dagger\dot U L$. The horizontal tangent then satisfies
\begin{align}\label{eq:horizontal_gram}
  &\dot L=-(L^\dagger)^{-1}T^\dagger\dot T,
  &\dot V^\dagger\dot V =\dot T^\dagger(\Id_D-TT^\dagger)^{-1}\dot T,
\end{align}
where the second identity follows from the matrix inversion relation
\begin{equation}
  \Id_D+T L^{-2}T^\dagger=(\Id_D-TT^\dagger)^{-1}.
\end{equation}

On the $n$-photon symmetric sector, the tangent of the second-quantized isometry is the sum of single-particle tangents over the $n$ photons. Horizontality eliminates all cross terms, bounding the squared tangent norm expectation by $n\|\dot T^\dagger(\Id_D-TT^\dagger)^{-1}\dot T\|$. Because the pure-state QFI equals four times the tangent variance, it cannot exceed $4n$ times this single-particle operator norm; purifying a mixed input with an inert reference yields the identical bound. Averaging over photon-number sectors gives, for any probe of finite photon-number support,
\begin{equation}\label{eq:CE}
  \overline F_{\mathrm B}(\theta)
  \leq4E\, \left\|\dot T^\dagger(\Id_D-TT^\dagger)^{-1}\dot T\right\|.
\end{equation}
Since discarding the purifying outputs cannot increase the Bures angle, this inequality holds even at dark or rank-changing operating points; at regular points, $\overline F_{\mathrm B}(\theta)$ reduces to the standard SLD-QFI.

\subsection{Reduction to the scalar access objective}
\label{sec:scalar}

Using $\dot T=iwz/g$, the operator in \cref{eq:CE} has rank one and
\begin{equation}\label{eq:rank_one_gram}
  \left\|\dot T^\dagger(\Id_D-TT^\dagger)^{-1}\dot T\right\|  =\frac{\|z\|^2}{g^2} w^\dagger(\Id_D-TT^\dagger)^{-1}w.
\end{equation}
By \cref{eq:TT_access_proof},
\begin{equation}
  \Id_D-TT^\dagger\succeq(1-p)\Id_D+\eta_Iww^\dagger.
\end{equation}
The inverse order and the rank-one inverse formula give
\begin{equation}\label{eq:rank_one_inverse}
  w^\dagger(\Id_D-TT^\dagger)^{-1}w \leq\frac{\|w\|^2}{1-p+\eta_I\|w\|^2}.
\end{equation}
The right-hand side increases monotonically in $\|w\|^2$. Combining \cref{eq:zw_access_proof} with \cref{eq:rank_one_gram,eq:rank_one_inverse} gives
\begin{equation}\label{eq:scalar_objective}
  \frac{\overline F_{\mathrm B}(\theta)}{E}
  \leq\frac{4p}{g^2}\frac{xy}{1-p+py}.
\end{equation}

For $0<p<1$, the objective increases with both variables, subject to their class constraints. In the reciprocal class the maximum is on $x+y=1$; setting $x=1-y$ gives
\begin{equation}
  f_{\mathrm{rec}}(y)=\frac{p(1-y)y}{1-p+py}.
\end{equation}
The stationary point solves
\begin{equation}
  (1-p)-2(1-p)y-py^2=0,
\end{equation}
and the maximizing coordinates are
\begin{align}\label{eq:xy_star_supp}
  &x_*=(1+\sqrt{1-p})^{-1},
  &&y_*={\sqrt{1-p}}(1+\sqrt{1-p})^{-1}.
\end{align}
Substitution into \cref{eq:scalar_objective} gives
\begin{equation}\label{eq:rec_max_scalar} \sup_{x+y\leq1}\frac{4p}{g^2}\frac{xy}{1-p+py}
  =\frac{4p}{g^2(1+\sqrt{1-p})^2}.
\end{equation}
For the general passive class the maximum is at $x=y=1$ and equals $4p/g^2$.

The coherent-state QFI follows directly from the displacement of the output mean. For a coherent input amplitude vector $\alpha$ with $\|\alpha\|^2=E$,
\begin{equation}\label{eq:coherent_bound_supp}
  {\FQ}_{\mathrm{coh}}=4\|\dot T\alpha\|^2 \leq\frac{4Ep}{g^2}xy.
\end{equation}
Its reciprocal maximum is $Ep/g^2$, whereas the general passive maximum is
$4Ep/g^2$.

\subsection{Extension to arbitrary finite mean energy}
\label{sec:finite-mean}

If $E=0$, the source is vacuum and the result is trivial; take $E>0$ in the following derivation. The derivation above is immediate for probes with finite photon-number support. For a general source-reference state of finite mean energy $E$, project the source onto total photon numbers $n\leq N$ and normalize whenever the probability is nonzero. Since all excluded photon numbers exceed every retained one, the conditional mean energy of this lower-number truncation is at most $E$. The truncated source-reference states converge in trace norm to the original state as $N\to\infty$.

For each normalized cutoff state, integrate the Bures-angle speed bound implied by \cref{eq:CE} along a compact parameter interval. Continuity of the scattering blocks makes the speed bound uniform on that interval. The output states converge in trace norm at both endpoints; continuity of fidelity therefore passes the integrated distance inequality to the limit. Taking the local upper Bures-information derivative gives the same linear-in-$E$ bound without assuming finite photon-number variance. At regular points this also bounds the SLD QFI. This order of limits is important when the output rank changes.

\section{Sharpness of the reciprocal frontier}
\label{sec:sharpness}

\subsection{An explicit reciprocal square}

Order the internal modes and ports as $(s_1,s_2,d,t)$, with source ports $I=\{s_1,s_2\}$, retained detector port $D=\{d\}$, and target-bath port $b=t$. For any $x,y\geq0$ with $x+y=1$, define the real symmetric matrix
\begin{align}\label{eq:square_O}
  &O=\begin{pmatrix}
       0&-\sqrt y&0&\sqrt x\\
       -\sqrt y&0&\sqrt x&0\\
       0&\sqrt x&0&\sqrt y\\
       \sqrt x&0&\sqrt y&0
     \end{pmatrix},
  &&O^2=\Id_4.
\end{align}
Set the carrier to $\omega_c=0$ and choose
\begin{align}\label{eq:square_H_W}
  &H_0=\frac{g}{2}O,
  &&W=\sqrt g\,\Id_4,
  &&\Gamma=WW^\dagger=g\Id_4.
\end{align}
Then $W_b=\sqrt g\ket t$, $R_0=(-i\Id_4-O)/g$, and the full scattering matrix is $S_0=iO$, which is symmetric and unitary. Choose access maps $D_I=\sqrt{\eta_I}\Id_2$ and $D_D=\sqrt{\eta_D}$. Direct evaluation gives
\begin{align}\label{eq:square_transfer}
  &T_0=(0,\ i\sqrt{px}),
  &&\partial_\theta T_0=(-i\sqrt{pxy}/g,\ 0),
  &&\partial_hT_0=(-i\sqrt{pxy},\ 0),
  &&h=\theta/g.
\end{align}
Thus the source-to-bath and bath-to-detector weights are exactly $x$ and $y$, and the local tangent has squared singular value $\sigma^2=pxy/g^2$. The first source mode $s_1$ is informative; the second mode $s_2$ has zero target amplitude but reaches the detector. It is the target-dark spectator used below.

\subsection{General geometry of a target-dark spectator}
\label{sec:target-dark}

At a regular operating point, write the nonzero rank-one tangent as
\begin{align}
  &\dot T_0=\sigma uv^\dagger,
  &&\|u\|=\|v\|=1,
  &&P_{v^\perp}=\Id-vv^\dagger.
\end{align}
Here $v$ is the informative source mode and $u$ is a selected detector mode. Define
\begin{align}\label{eq:beta_supp}
  &\beta=\|P_{v^\perp}T_0^\dagger u\|^2,
  &&s=\frac{P_{v^\perp}T_0^\dagger u}{\sqrt\beta}\quad(\beta>0).
\end{align}
For any normalized $s'\perp v$, the selected-output power satisfies
\begin{align}
  &|u^\dagger T_0s'|^2
  =|s'^\dagger P_{v^\perp}T_0^\dagger u|^2
  \leq\beta.
\end{align}
Equality is attained by $s'=s$ up to phase. Therefore a target-dark source mode reaches the selected output if and only if $\beta>0$; $\beta$ is its maximum transmissivity into that output. Since $v\propto z^\dagger$ and $\dot T_0=(i/g)wz$, the condition $s\perp v$ gives $zs=0$. Thus the source field has zero nominal amplitude in the target-bath port.

The rank-one resolvent update also shows that this mode carries no local parameter dependence. Writing $a=\langle t|R_0|t\rangle$ and measuring $\delta$ from the operating point, the Sherman--Morrison identity gives
\begin{align}
  &T_{\theta_0+\delta}
  =T_0+\frac{\delta}{1-\delta a}\dot T_0,
  &&T_{\theta_0+\delta}s=T_0s.
\end{align}
The quantity $\beta$ is invariant under parameter-independent passive changes of source and detector bases: if $T_0\mapsto U_DT_0U_I$, then $u\mapsto U_Du$ and $v\mapsto U_I^\dagger v$ leave its value unchanged. This construction is not specific to reciprocal saturation; different reciprocal networks can yield different values of $\beta$.

\subsection{Restricted displacement optimum}
\label{sec:restricted-displacement}

Restrict the input to $|\alpha\rangle_v\otimes\rho_{v^\perp R}$, with $|\alpha|^2=E-N_2$, where $\rho_{v^\perp R}$ is an arbitrary joint state of the spectator source modes and an inert reference with mean spectator energy at most $N_2$. Retain only output mode $u$ and the reference. Let $\sigma_u=|u^\dagger w|\|z\|/g$ be the displacement slope in that mode, where $z$ and $w$ are defined in the main text. The reduced channel from $s$ to $u$ is pure loss of transmissivity $\beta$, followed by the local displacement generated by the coherent amplitude in $v$.

\begin{proposition}[Optimal spectator state at fixed coherent amplitude]
For $0\leq\beta\leq1$, the supremum of the local QFI over this restricted input class is
\begin{align}\label{eq:restricted-displacement-opt}
  &\mathcal F_{u}^{\mathrm{restr}}
  =\frac{4\sigma_u^2(E-N_2)}
  {1-\beta+\beta(\sqrt{N_2+1}-\sqrt{N_2})^2}.
\end{align}
For $\beta>0$, the value is attained by a squeezed vacuum in $s$ and ideal homodyne detection of the displaced quadrature. At $\beta=0$, the spectator is decoupled from $u$ and vacuum suffices. An inert reference or non-Gaussian spectator state cannot increase this restricted optimum.
\end{proposition}

\begin{proof}
For $\beta>0$, after tracing the other detector modes, the selected output can be written, up to phases, as $b_u=\sqrt\beta\,a_s+\sqrt{1-\beta}\,e+\alpha_{\mathrm{loc}}(\theta)$, where $e$ is an independent vacuum mode and $\partial_\theta\langle X_u\rangle=2\sigma_u\sqrt{E-N_2}$ for $X_u=b_u+b_u^\dagger$. For a unit shift of $X_u$, a purification gauge can distribute the displacement between $s$ and $e$ with real coefficients $\lambda,\mu$ obeying $\sqrt\beta\lambda+\sqrt{1-\beta}\mu=1$. The pure-state QFI of this purification is $\lambda^2\operatorname{Var}(P_s)+\mu^2$, where $P_s=(a_s-a_s^\dagger)/i$ has vacuum variance one. The environment is independent of the signal and reference, so there is no covariance cross term. Minimizing over $\lambda,\mu$ gives the bound $[1-\beta+\beta/\operatorname{Var}(P_s)]^{-1}$ for unit displacement. For $\beta=0$, the selected output is independent of spectator modes, and the formula follows directly from the coherent displacement.

For any state with mean photon number $N_s\leq N_2$, Cauchy--Schwarz gives $|\langle a_s^2\rangle|\leq\sqrt{N_s(N_s+1)}$ and hence
\begin{align}
  &\operatorname{Var}(P_s)
  \leq 2N_s+1+2\sqrt{N_s(N_s+1)}
  \leq(\sqrt{N_2+1}+\sqrt{N_2})^2.
\end{align}
The bound is saturated by a squeezed vacuum with its $X$ quadrature squeezed. Its output after pure loss is a Gaussian state with $X$ variance $1-\beta+\beta e^{-2r}$, where $e^{-2r}=(\sqrt{N_2+1}-\sqrt{N_2})^2$; this covariance description and its displacement-QFI expression follow the standard Gaussian-state formalism \cite{weedbrook2012,pinel2013,safranek2015}. Homodyne detection of $X_u$ attains the displacement QFI in \cref{eq:restricted-displacement-opt}. Since tracing the environment cannot increase QFI, the purification bound applies also when an inert reference is retained. This proves optimality within this restricted class.
\end{proof}

\subsection{Finite-energy network envelope}
\label{sec:finite-energy-spectator}

For the reciprocal class, the access inequality gives, with $\chi=|u^\dagger w|^2$,
\begin{align}
  &\beta=u^\dagger T_0T_0^\dagger u-|u^\dagger T_0v|^2
  \leq p-\eta_I\chi-|u^\dagger T_0v|^2,
  &&\sigma_u^2=\frac{\chi\|z\|^2}{g^2}
  \leq\frac{\eta_I x\chi}{g^2}.
\end{align}
Set $k(N_2)=1-(\sqrt{N_2+1}-\sqrt{N_2})^2$. Substituting these bounds into \cref{eq:restricted-displacement-opt}, dropping the nonnegative term $|u^\dagger T_0v|^2$, and using $\chi\leq\eta_Dy$ yields
\begin{align}
  &\mathcal F_u^{\mathrm{restr}}
  \leq\frac{4(E-N_2)\eta_Ix\chi}
  {g^2(1-kp+k\eta_I\chi)}
  \leq\frac{4p(E-N_2)xy}
  {g^2(1-kp+kpy)}.
\end{align}
For $0<p\leq1$ and finite $N_2$, the right-hand side increases with both geometric weights. Maximizing over the reciprocal triangle gives
\begin{align}\label{eq:finite-energy-envelope-supp}
  &\mathcal F_{\mathrm{rec}}^{\mathrm{spec}}(E,N_2,p)
  =\frac{4p(E-N_2)}{g^2[1+\sqrt{1-pk(N_2)}]^2},
  &&x_{N_2}=\frac{1}{1+\sqrt{1-pk(N_2)}},
  &&y_{N_2}=1-x_{N_2}.
\end{align}
The four-port square attains equality with $\beta=px_{N_2}$, $\sigma_u^2=px_{N_2}y_{N_2}/g^2$, and $u^\dagger T_0v=0$. Optimizing \cref{eq:finite-energy-envelope-supp} over $0\leq N_2\leq E$ determines the optimal finite-energy probe in this restricted family. In the general passive class, setting $x=y=1$ yields $4p(E-N_2)/g^2$, which peaks at $N_2=0$ and is realized by the coherent cyclic triangle. The unrestricted reciprocal mean-only supremum can exceed this restricted finite-energy envelope at fixed $E$ because the rare-branch protocol below concentrates energy onto an informative branch of arbitrarily high photon number.

\subsubsection{Asymptotic approach of the spectator envelope}
\label{sec:spectator-asymptotics}

The convergence laws follow by expanding the exact envelope in \cref{eq:finite-energy-envelope-supp}. Let $\Delta_N=\sqrt{N_2+1}-\sqrt{N_2}$, so that $1-k(N_2)=\Delta_N^2=1/(4N_2)+O(N_2^{-2})$. For fixed $0<p<1$, put $\alpha=\sqrt{1-p}$. The normalized envelope is
\begin{align}\label{eq:spectator-ratio}
  &R(E,N_2,p):=\frac{\mathcal F_{\mathrm{rec}}^{\mathrm{spec}}(E,N_2,p)}{\mathcal F_{\mathrm{rec}}^{\sup}(E,p)}
  =\left(1-\frac{N_2}{E}\right)
  \frac{(1+\alpha)^2}{[1+\sqrt{\alpha^2+p\Delta_N^2}]^2}.
\end{align}
In the joint limit $N_2\to\infty$ and $N_2/E\to0$, expansion of the square root gives
\begin{align}
  &R(E,N_2,p)=1-\frac{N_2}{E}-\frac{a(p)}{N_2}
  +o\!\left(\frac{N_2}{E}+\frac{1}{N_2}\right),
  &&a(p)=\frac{p}{4\sqrt{1-p}(1+\sqrt{1-p})}.
\end{align}
Balancing the two leading deficits yields $N_2^\star\sim\sqrt{a(p)E}$ and $1-R(E,N_2^\star,p)\sim2\sqrt{a(p)/E}$. This expansion is for fixed $p<1$; it is not uniform as $p\to1$.

At $p=1$, the denominator in \cref{eq:finite-energy-envelope-supp} instead reduces to $(1+\Delta_N)^2$. Since $\Delta_N=1/(2\sqrt{N_2})+O(N_2^{-3/2})$,
\begin{align}
  &R(E,N_2,1)=1-\frac{N_2}{E}-\frac{1}{\sqrt{N_2}}
  +o\!\left(\frac{N_2}{E}+\frac{1}{\sqrt{N_2}}\right).
\end{align}
The balance gives $N_2^\star\sim(E/2)^{2/3}$ and $1-R(E,N_2^\star,1)\sim3(4E)^{-1/3}$. The crossover between these expansions occurs when $1-p$ is comparable to $1/N_2^\star$, hence when $1-p=O(E^{-2/3})$ near ideal access.

The $\num{90}\%$ energy scales quoted in the main text follow by maximizing \cref{eq:spectator-ratio} over $N_2\in[0,E]$ and solving for $R=\num{0.9}$. They characterize the finite-energy spectator family.

Along the large-energy sequence in the reciprocal square ($N_2\to\infty$ with $N_2/E\to 0$, so $k(N_2)\to 1$), \cref{eq:finite-energy-envelope-supp} converges to the global reciprocal coefficient. This sequence demonstrates asymptotic sharpness and isolates how the scattering geometry determines $\beta$ and the reciprocal finite-energy envelope \cite{pinel2013,safranek2015,banchi2015,fadel2025}. Related studies of noisy-force, noisy-spreading, and stochastic-waveform estimation address complementary encodings and noise models \cite{latune2013,gorecki2022,gardner2025}.

\subsection{Target-dark spectator in the reciprocal square}
\label{sec:square-spectator}

For the explicit square, $v=s_1$, $u=d$, and the target-dark mode is $s=s_2$. Direct substitution gives
\begin{align}\label{eq:square_parameters}
  &\beta=px,
  &&\sigma^2=\frac{pxy}{g^2},
  &x+y=1.
\end{align}
Equation~\eqref{eq:restricted-displacement-opt} then reduces to the single-mode witness used in the main text. For $0<p<1$, at the reciprocal geometric optimizer in \cref{eq:xy_star_supp}, the limit $N_2\to\infty$ with $N_2/E\to0$ gives
\begin{equation}\label{eq:square_sharpness}
  \frac{{\FQ}_{\theta,u}}{E}   \longrightarrow\frac{4p}{g^2(1+\sqrt{1-p})^2}.
\end{equation}
The condition $\beta>0$ is geometric, not automatic. For example, when $\dim I=1$ the orthogonal source subspace is empty and $\beta=0$.

\subsection{Joint detection across the retained detector block}
\label{sec:multimode-proof}

Distributed continuous-variable sensing has used collective squeezing and weighted measurements \cite{zhuang2018distributed,geJacobs2025}. We derive the matched mode and bound for this channel using the multimode Gaussian covariance formalism \cite{matsubara2019,safranek2015}.

Let the rank-one tangent be $\dot T_0=\sigma u_0v^\dagger$, with unit vectors $u_0$ and $v$, and let $P_\perp=\Id-vv^\dagger$. Define the spectator transfer and the bright-mode displacement derivative by
\begin{align}\label{eq:multimode-definitions}
  &A=T_0P_\perp,
  &&j=\alpha\dot T_0v,
  &&|\alpha|^2=E-N_2.
\end{align}
The rank-one resolvent update implies $T_\theta P_\perp=A$ throughout a neighborhood of the operating point. Thus a coherent state in $v$ factors from an arbitrary state $\rho_{\perp\mathcal R}$ of the spectator modes and inert reference $\mathcal R$; on the retained detector block its output is
\begin{align}\label{eq:multimode-state}
  &\rho_{D\mathcal R}(\theta)
  =\mathcal D(\alpha T_\theta v)
  (\mathcal L_A\otimes\mathcal I_{\mathcal R})(\rho_{\perp\mathcal R})
  \mathcal D^\dagger(\alpha T_\theta v).
\end{align}
Here $\mathcal L_A$ is the passive vacuum channel with transfer $A$, and $\mathcal D$ denotes a multimode displacement. The unknown parameter therefore changes only the displacement; the spectator channel is fixed.

For a spectator mean-photon cap $N_2$, set
\begin{align}\label{eq:multimode-G}
  &\nu_2=(\sqrt{N_2+1}-\sqrt{N_2})^2,
  &&k=1-\nu_2,
  &&G=\Id-kAA^\dagger.
\end{align}
Since $AA^\dagger\preceq\Id$, finite $N_2$ gives $G\succeq\nu_2\Id>0$, including when $A$ has a unit singular value. The exact optimum over spectator states, inert references, and joint measurements on all retained detector modes is
\begin{align}\label{eq:multimode-qfi}
  &\mathcal F_{\mathrm{all}}^\star=4j^\dagger G^{-1}j.
\end{align}

To prove the upper bound, complete $A$ by vacuum-loss modes $L$ such that $LL^\dagger=\Id-AA^\dagger$. In grouped $(X,P)$ quadratures, let $A_{\mathbb R}$ and $L_{\mathbb R}$ denote the real field maps and put $d=2(\operatorname{Re}j,\operatorname{Im}j)$. A purification of the displacement can assign derivatives $d_s$ to the spectator input and $d_e$ to the vacuum environment, subject to
\begin{align}
  &A_{\mathbb R}d_s+L_{\mathbb R}d_e=d.
\end{align}
For any $d_s$, the generator acts on one passively defined normalized spectator mode. The energy cap bounds the variance of its relevant quadrature by $1/\nu_2$, irrespective of correlations with $\mathcal R$; the independent vacuum contribution has unit variance. The generator-variance bound and minimization over all such splits therefore give
\begin{align}
  &\mathcal F_{D\mathcal R}
  \leq\min_{A_{\mathbb R}d_s+L_{\mathbb R}d_e=d}
  \left(\nu_2^{-1}\|d_s\|^2+\|d_e\|^2\right)
  =d^{\mathsf T}
  \left(\nu_2 A_{\mathbb R}A_{\mathbb R}^{\mathsf T}
  +L_{\mathbb R}L_{\mathbb R}^{\mathsf T}\right)^{-1}d
  =4j^\dagger G^{-1}j.
\end{align}
This argument also covers mixed spectator inputs because the purification variance bound is state independent and tracing the environment cannot increase QFI.

The bound is attainable. Choose
\begin{align}
  &u_\star=\frac{G^{-1}j}{\|G^{-1}j\|},
  &&s_\star=\frac{A^\dagger u_\star}{\|A^\dagger u_\star\|},
\end{align}
when the denominators are nonzero. Prepare squeezed vacuum in $s_\star$ with its relevant quadrature squeezed to variance $\nu_2$, combine all retained outputs into $u_\star$, and homodyne the quadrature whose mean derivative is real and positive. Its output variance is $u_\star^\dagger G u_\star$, and its classical Fisher information is
\begin{align}
  &\frac{4|u_\star^\dagger j|^2}{u_\star^\dagger G u_\star}
  =4j^\dagger G^{-1}j.
\end{align}
If $A^\dagger u_\star=0$, spectator squeezing is unnecessary; if $j=0$, the local displacement information vanishes. The response-aligned mode $u_0$ is already optimal precisely when $j$ is an eigenvector of $AA^\dagger$ for $k>0$.

For the scattering model, $j=(i\alpha\|z\|/g)w$ and the detector access inequality gives
\begin{align}
  &G\succeq(1-kp)\Id+k\eta_Iww^\dagger,
  &&\|z\|^2\leq\eta_Ix,
  &&\|w\|^2\leq\eta_Dy.
\end{align}
Applying inverse order and the rank-one inverse formula to \cref{eq:multimode-qfi} yields
\begin{align}
  &\mathcal F_{\mathrm{all}}^\star
  \leq\frac{4p(E-N_2)xy}{g^2(1-kp+kpy)}.
\end{align}
Maximizing over the reciprocal triangle $x+y\leq1$ gives \cref{eq:finite-energy-envelope-supp}; the reciprocal square attains equality. In the general passive class, the right-hand side is maximized at $x=y=1$ and $N_2=0$. Thus the full detector block changes the matched receiver but not the reciprocal or passive class frontier.

As a finite-dimensional illustration, use the reciprocal four-mode square with $x=y=1/2$, add a two-mode target-dark bypass, and rotate the real symmetric internal Hamiltonian by $\pi/4$ in the two-output detector block before applying detector efficiencies $(\num{0.95},\num{0.20})$. With unit source access, one coherent bright photon, one spectator photon ($N_2=1$), and an ideal phase reference, the matched homodyne gives $F_h=\num{1.190828}$, compared with $F_h=\num{1.028213}$ for the response-aligned homodyne. Both use the same energy and optimize their spectator input.

\begin{figure}[tbp]
\centering
\begin{minipage}[t]{0.49\linewidth}
\centering
\begin{tikzpicture}
\begin{loglogaxis}[
  width=0.94\linewidth,height=5.4cm,
  xlabel={$E_{\mathrm{tot}}$},ylabel={optimal photon allocation},
  xmin=1e4,xmax=1e12,ymin=1,ymax=1e10,
  xtick={1e4,1e8,1e12},grid=major,tick align=outside,
  legend style={at={(0.03,0.97)},anchor=north west,legend columns=1,draw=none,fill=none,font=\tiny}
]
\addplot[blue!70!cyan,very thick,mark=*] coordinates {(1e4,7.981924) (1e6,41.85801) (1e8,199.3336) (1e10,930.3233) (1e12,4323.291)};
\addlegendentry{$N_2^\star$, $p=0.81$}
\addplot[blue!70!cyan,dashed,very thick,mark=square*] coordinates {(1e4,294.7934) (1e6,7217.669) (1e8,159932.3) (1e10,3466662) (1e12,74785046)};
\addlegendentry{$N_{\mathrm{LO}}^\star$, $p=0.81$}
\addplot[red!80!yellow,very thick,mark=triangle*] coordinates {(1e4,12.83064) (1e6,90.43693) (1e8,589.5619) (1e10,3762.577) (1e12,23842.61)};
\addlegendentry{$N_2^\star$, $p=1$}
\addplot[red!80!yellow,dashed,very thick,mark=diamond*] coordinates {(1e4,722.6802) (1e6,33167.55) (1e8,1393281) (1e10,56646678) (1e12,2273999798)};
\addlegendentry{$N_{\mathrm{LO}}^\star$, $p=1$}
\end{loglogaxis}
\end{tikzpicture}
\end{minipage}\hfill
\begin{minipage}[t]{0.49\linewidth}
\centering
\begin{tikzpicture}
\begin{loglogaxis}[
  width=0.94\linewidth,height=5.4cm,
  xlabel={$E_{\mathrm{tot}}$},ylabel={charged-LO relative deficit},
  xtick={1e4,1e8,1e12},grid=major,tick align=outside,
  legend style={at={(0.03,0.04)},anchor=south west,draw=none,fill=none,font=\scriptsize}
]
\addplot+[blue!70!cyan,very thick,mark=*] coordinates {(1e+4,0.09411267) (1e+6,0.02194544) (1e+8,0.004811869) (1e+10,0.001040648) (1e+12,0.0002243853)};
\addlegendentry{$p=0.81$}
\addplot+[red!80!yellow,very thick,dashed,mark=square*] coordinates {(1e+4,0.3469691) (1e+6,0.1618865) (1e+8,0.06891688) (1e+10,0.02819685) (1e+12,0.01134943)};
\addlegendentry{$p=1$}
\node[font=\scriptsize,blue!70!cyan,anchor=west] at (axis cs:3e6,2.2e-3) {$-1/3$};
\node[font=\scriptsize,red!80!yellow,anchor=west] at (axis cs:1e8,1.8e-1) {$-1/5$};
\end{loglogaxis}
\end{tikzpicture}
\end{minipage}
\caption{Charged-local-oscillator allocation (left) and relative deficit of its moment sensitivity below the reciprocal supremum (right), for $p=0.81$ and $p=1$ (ideal access). The allocation curves show the numerically optimized $N_2^\star(E_{\mathrm{tot}})$ and $N_{\mathrm{LO}}^\star(E_{\mathrm{tot}})$; their asymptotic exponents are $1/3$ and $2/3$ for $0<p<1$, and $2/5$ and $4/5$ at $p=1$. The deficit curves have limiting log--log slopes $-1/3$ and $-1/5$, respectively.}
\label{fig:spectator-scaling}
\end{figure}
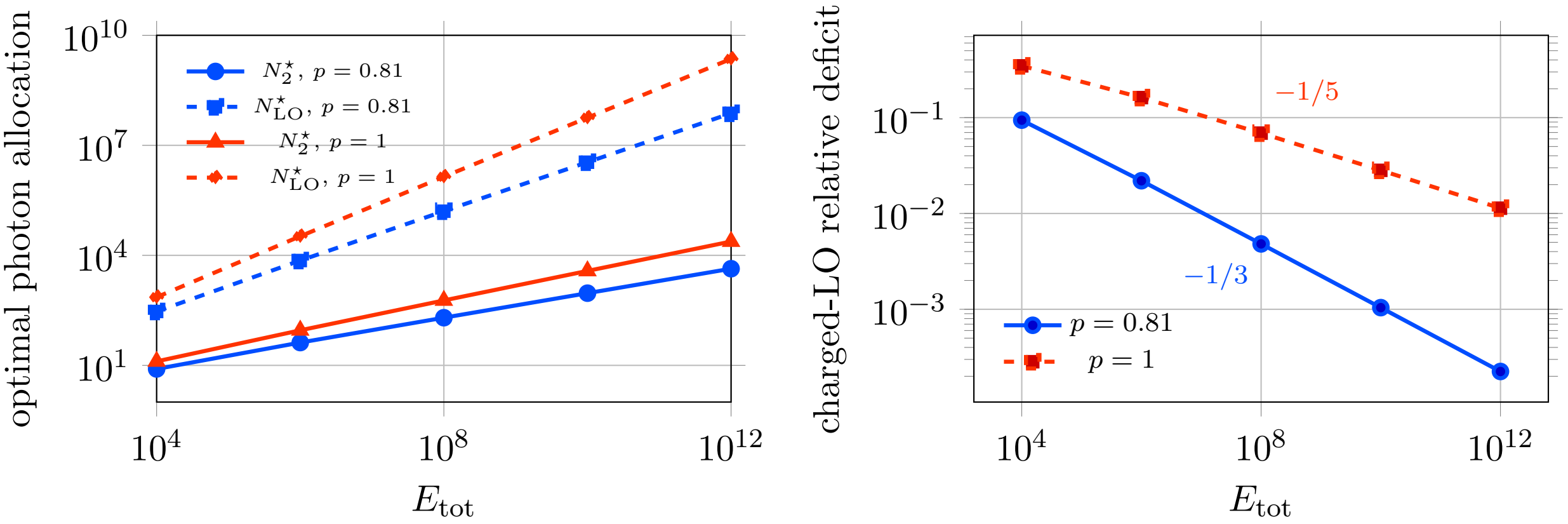

\subsection{Exact supremum under a mean-energy constraint}
\label{sec:rare-branch}

Let $F_M$ be the QFI of an informative branch using mean incident energy $M$, where $F_M/M\to c$ as $M\to\infty$. An accessible orthogonal preparation label separates this branch from vacuum, so the output QFI is $qF_M$. If the label is an uncharged inert classical record, set $q=E/M$ for $M>E$. Then the total mean source energy is $E$ and
\begin{equation}
  \frac{qF_M}{E}=\frac{F_M}{M}\longrightarrow c.
\end{equation}
If the label requires one optical photon and is charged to the source, set $q=E/(M+1)$, giving $q(M+1)=E$ and
\begin{equation}
  \frac{qF_M}{E}=\frac{F_M}{M+1}\longrightarrow c.
\end{equation}
Thus the channel-QFI ceilings are exact class suprema for every positive mean budget, even when no single finite-energy state attains them. As a numerical instance at $p=\num{0.81}$ and $E=\num{1}$, the best fixed-energy squeezed-spectator value of \cref{eq:finite-energy-envelope-supp} is $g^2\FQ=\num{0.9115}$ (at $N_2=\num{0.079}$); a charged-flag branch with $M=\num{100}$ uses the branch value $g^2F_M=\num{141.24}$ (at $N_2=\num{4.74}$) and gives $q\,g^2F_M=\num{141.24}/\num{101}=\num{1.3984}$, below the mean-only supremum $4p/(1+\sqrt{1-p})^2=\num{1.5715}$. This construction relies on an unconstrained photon-number tail; the strict photon-number cutoff is treated in \cref{sec:endpoints}, while a variance constraint would define a separate optimization problem. Moreover, for that exact $M=\num{100}$, $q=\num{1}/\num{101}$ charged-flag branch, the probability of observing no informative branch in $K$ independent uses is $(100/101)^K$; the equal-prior binary error therefore obeys $P_{\mathrm e}^{(K)}\ge\frac12(100/101)^K$, giving lower bounds of $\num{0.426}$ at $K=\num{16}$ and $\num{0.264}$ at $K=\num{64}$ despite the larger local information ($\num{1.3984}$ versus $\num{1.0571}$ for three-port counting).

\section{Endpoint cases}
\label{sec:endpoints}

\subsection{Zero access}

When $p=0$, one of the external access maps vanishes on its admitted ports. Then $z=0$ or $w=0$ in \cref{eq:factorization}, so the retained tangent is zero and the output carries no local information about $\theta$.

\subsection{Ideal access by Bures continuity}
\label{sec:ideal-access}

At $p=1$, the access ceilings satisfy $\eta_I=\eta_D=1$. Append the same pure-loss channel, with transmissivity $0<\tau<1$, to every retained detector mode. The regularized transfer is $\widetilde T=\sqrt{\tau}\,T$, so its detector ceiling is $\widetilde\eta_D=\tau$ and its access product is $\widetilde p=\tau<1$. The target-coupling weights $x,y$ are unchanged, while $w$ is replaced by $\sqrt{\tau}\,w$. Let $\widetilde\rho_\theta^{(\tau)}$ denote the retained output after this attenuation, including any inert reference. Define $\mathcal F_{\mathrm{rec},\tau}^{\sup}$ and $\mathcal F_{\mathrm{pass},\tau}^{\sup}$ as the corresponding upper bounds, optimized over source states of mean energy at most $E$ and over the reciprocal or general passive class. The $p<1$ theorem gives
\begin{align}\label{eq:ideal_regularized_bounds}
  &\mathcal F_{\mathrm{rec},\tau}^{\sup}
  \leq \frac{4E}{g^2}\frac{\tau}{(1+\sqrt{1-\tau})^2},
  &&\mathcal F_{\mathrm{pass},\tau}^{\sup}
  \leq \frac{4E\tau}{g^2}.
\end{align}
The regularized bounds hold uniformly on a compact interval of $\theta$. Since the Bures-angle speed is one half the square root of the QFI, integration gives the following finite-separation bound for any two parameter values in that interval:
\begin{align}\label{eq:ideal_distance_bound}
  &\mathcal A\!\left(\widetilde\rho_\theta^{(\tau)},
       \widetilde\rho_{\theta+\delta}^{(\tau)}\right)
  \leq \frac{|\delta|}{2}\sqrt{C_\tau}.
\end{align}
For each fixed finite-mean input, the attenuated outputs converge in trace norm as $\tau\uparrow1$. Continuity of the Bures angle first carries the finite-separation bound to the unattenuated states; taking the local upper-Bures limit afterward gives
\begin{equation}\label{eq:ideal_bound}
  \overline F_{\mathrm B}(\theta)\leq\frac{4E}{g^2}
\end{equation}
for both network classes, without assuming that the SLD metric is regular at a rank-changing point.

For a fixed informative reciprocal network and $E>0$, $y>0$. Keeping its geometric weights in the scalar bound for the regularized channel gives
\begin{equation}\label{eq:ideal_fixed_network_bound}
  \overline F_{\mathrm B}(\theta)
  \leq \lim_{\tau\uparrow1}\frac{4E}{g^2}
       \frac{\tau xy}{1-\tau+\tau y}
  =\frac{4Ex}{g^2}<\frac{4E}{g^2},
\end{equation}
because $x+y\leq1$ and $y>0$. If $y=0$, the retained tangent vanishes. Thus no fixed informative reciprocal network attains the endpoint class supremum for positive $E$. In the reciprocal square, first taking the large-energy squeezed-spectator limit gives the per-photon coefficient $4x/g^2$; then $x\uparrow1$ approaches the class value. The mean-only flagged-branch construction in \cref{sec:rare-branch} gives the same supremum for any $E>0$.

\subsection{A passive directional triangle}

For the general passive endpoint, order three ports as $(I,D,b)$ and use the cyclic scattering matrix
\begin{align}\label{eq:cyclic_triangle}
  &S_{\mathrm{cyc}}=
  \begin{pmatrix}
    0&1&0\\
    0&0&1\\
    1&0&0
  \end{pmatrix},
  &&S_{\mathrm{cyc}}^\dagger S_{\mathrm{cyc}}=\Id_3.
\end{align}
It is a passive, nonreciprocal three-port circulation: $x=|S_{bI}|^2=1$, $y=|S_{Db}|^2=1$, and $S_{DI}=0$. The local target-bath identity gives $\partial_\theta S_{DI}=i/g$. With ideal access, a coherent input of mean energy $E$ therefore produces a coherent output whose QFI is $4E/g^2$, attaining the general passive endpoint.

This cyclic scattering matrix has a finite two-mode Markovian realization. Its unit-eigenvalue port mode is $|q\rangle=(1,1,1)^{\mathsf T}/\sqrt3$; let $|\psi_\pm\rangle$ be orthonormal eigenvectors with eigenvalues $e^{\pm2\pi i/3}$. Choose a coisometry $U:\mathbb C^3\to\mathbb C^2$ such that
\begin{align}
  &U^\dagger U=\Id_3-|q\rangle\langle q|, &&U|\psi_\pm\rangle=|\pm\rangle.
\end{align}
With $\gamma=3g/2$, set $W=\sqrt\gamma\,U$ and
\begin{align}\label{eq:triangle_H}
  &H_0=\omega_c\Id_2+\frac{\gamma}{2\sqrt3}
      \bigl(|+\rangle\langle+|-|-\rangle\langle-|\bigr),
  &&\Gamma=WW^\dagger=\gamma\Id_2,
  &&|t\rangle=W_b/\sqrt g.
\end{align}
Then $\|W_b\|^2=g$, and substitution in the scattering formula gives $S_{\mathrm{cyc}}$ at $\omega_c$. This two-mode Markovian dilation realizes the directional cyclic witness with the prescribed target-bath rate.

\subsection{Exact passive frontier with a hard source cutoff}
\label{sec:passive-cutoff}

Related benchmarks arise in lossy interferometry and bosonic-channel estimation \cite{demkowicz2009,monrasParis2007,nair2018}. We derive the exact hard-cutoff frontier for this local-scattering channel.

Let $N=N_{\max}\ge1$ be an integer and impose that every incident source state is supported on total photon number at most $N$, together with the mean constraint $E\le N$. Use the cyclic realization in \cref{eq:cyclic_triangle}, with scalar access maps $D_I=\sqrt{\eta_I}$ and $D_D=\sqrt{\eta_D}$. At the nominal carrier, $T_{DI}=0$; hence
\begin{align}
  &T_{DI}(\theta_0+\delta) =i\sqrt p\,\frac{\delta}{g}+O(\delta^2),
  &&p=\eta_I\eta_D.
\end{align}

For an input Fock state $\ket N_I$, passive scattering with vacuum in every other input port sends each photon to the retained detector with probability
\begin{align}
  &q(\delta)=|T_{DI}(\theta_0+\delta)|^2
    =p\frac{\delta^2}{g^2}+o(\delta^2).
\end{align}
The retained output is binomial in photon number. Its no-click probability is $(1-q)^N$, and its root fidelity with the nominal vacuum output is
\begin{align}
  &F_N(\delta)=\sqrt{(1-q(\delta))^N}
    =1-\frac{Np}{2g^2}\delta^2+o(\delta^2).
\end{align}
The upper Bures information of this branch is $4Np/g^2$.

To realize any mean $E\in[0,N]$ without an inert reference, use the source mixture
\begin{align}
  &\rho_I=\left(1-\frac EN\right)\ket0\bra0
      +\frac EN\ket N\bra N.
\end{align}
Its source support is at most $N$ and its mean incident photon number is exactly $E$. At the nominal point the retained output is vacuum for both mixture components. Its root fidelity with the output at a nearby shift is
\begin{align}
  &F_E(\delta)=\sqrt{1-\frac EN+\frac EN[1-q(\delta)]^N}
    =1-\frac{Ep}{2g^2}\delta^2+o(\delta^2),
\end{align}
so the upper Bures information is $4Ep/g^2$. The same coefficient is approached by a direct on/off measurement. Its click probability is
\begin{align}
  &P_{\mathrm{click}}(\delta)=\frac EN\left[1-(1-q(\delta))^N\right]
    =\frac{Ep}{g^2}\delta^2+o(\delta^2),
\end{align}
and, for $Ep>0$, its binary classical Fisher information is
\begin{align}
  &F_{\mathrm{on/off}}(\delta)=\frac{[\partial_\delta P_{\mathrm{click}}(\delta)]^2}{P_{\mathrm{click}}(\delta)[1-P_{\mathrm{click}}(\delta)]}\longrightarrow \frac{4Ep}{g^2},
  &&\delta\to0,\quad \delta\ne0.
\end{align}
For $Ep=0$ the information vanishes. Because the nominal retained state is dark, its pointwise derivative vanishes and the regular SLD Fisher information is zero at $\delta=0$; the nonzero coefficient $4Ep/g^2$ represents the local upper-Bures limit. Moreover, since the click probability is even in $\delta$ to leading order, this dark-port readout cannot resolve the sign of $\delta$. Matching the upper bound from \cref{eq:scalar_objective} (for $p<1$) and \cref{eq:ideal_bound} (for $p=1$) establishes
\begin{align}\label{eq:passive_cutoff_exact}
  &\cF_{\mathrm{pass}}^{\sup}(E,N;\eta_I,\eta_D)=\frac{4Ep}{g^2},
  &&0\le E\le N, & N\ge1.
\end{align}
At $E=0$ the frontier vanishes. This exact finite-support saturation characterizes the general passive class; the corresponding reciprocal cutoff bounds and exact one-photon optimum are derived below.

If $N_{\max}=0$, the support constraint forces the source to vacuum, so $E=0$ and both network-class frontiers vanish.

\paragraph{Regular-point supremum.}
For $0<p\leq1$, the passive hard-cutoff coefficient is also the supremum of regular SLD-QFI values. Use the directed cycle with a known, calibrated nominal detuning $h_0\neq0$. Its single-photon click probability is $q(h)=ph^2/(1+h^2)$, so $q(h_0)\in(0,1)$ and $q'(h_0)\neq0$. The regular single-photon counting Fisher information for $\theta$ is
\begin{align}
  F_{1,\theta\theta}^{\mathrm{count}}(h_0)
  &=\frac{1}{g^2}\frac{[q'(h_0)]^2}{q(h_0)[1-q(h_0)]}
   =\frac{4p}{g^2(1+h_0^2)^2[1+(1-p)h_0^2]}.
\end{align}
For an $N$-photon Fock input, number-resolved output counting has the binomial Fisher information
\[
  F_{N,\theta\theta}^{\mathrm{count}}(h_0)=N F_{1,\theta\theta}^{\mathrm{count}}(h_0).
\]
The parameter-independent preparation flag for $(1-E/N)|0\rangle\langle0|+(E/N)|N\rangle\langle N|$ then yields
\[
  F_{\theta\theta}^{\mathrm{count,flag}}(h_0)
  =E F_{1,\theta\theta}^{\mathrm{count}}(h_0)
  \longrightarrow \frac{4Ep}{g^2}\quad\text{as }h_0\to0,\ h_0\neq0.
\]
At every fixed nonzero bias, the SLD-QFI of the flagged output is at least this classical Fisher information. The universal passive hard-cutoff bound supplies the matching upper bound $4Ep/g^2$ at regular points, so its supremum over regular operating points equals the same coefficient. At $h_0=0$ itself, the retained state is dark and its pointwise SLD-QFI is zero, whereas its upper-Bures information is $4Ep/g^2$. For each nonzero bias, counting resolves local signed changes around $h_0$; the linear-response range shrinks as $h_0\to0$. At $p=0$ the frontier is zero and the output carries no shift information.

\subsection{Removing the hard cutoff}
\label{sec:cutoff-limit}

For either network class $C\in\{\mathrm{rec},\mathrm{pass}\}$, let $\cF_C^{\sup}(E,N_{\max};\eta_I,\eta_D)$ denote the cutoff frontier and let $\cF_{C,\mathrm{mean}}^{\sup}(E,p)$ denote the mean-only frontier of the main text. The cutoff frontiers are nondecreasing in $N_{\max}$ and bounded above by the mean-only frontier, since the cutoff only restricts the probe set. For the passive class, \cref{eq:passive_cutoff_exact} already gives equality at every $N_{\max}\ge1$.

For the reciprocal class, fix $\varepsilon>0$. The rare-branch construction in \cref{sec:rare-branch}, combined with the square witness in \cref{sec:square-spectator}, gives a finite branch energy $M$ and a finite squeezing allocation whose flagged information per total mean energy is within $\varepsilon$ of the mean-only reciprocal supremum. The coherent and squeezed factors in that branch have unbounded photon-number tails. Project their joint source state onto total photon number at most $K$ and normalize the retained lower-number sector. Its mean cannot increase. For this finite-energy Gaussian branch, the total-number distribution has an exponential tail. The local scattering derivative is generated by the second quantization of a bounded one-photon operator; on the $n$-photon sector its norm grows at most linearly with $n$. The projected states therefore converge both in trace norm and in the graph norm of the local generator. Applying the smooth passive channel and tracing inaccessible modes then gives trace-norm convergence of the retained-output states and their first local derivatives. At $p=1$, choose each finite approximating square with $x<1$ and $y=1-x>0$; the selected output then has nonzero loss and remains regular before the limit $x\uparrow1$.

The branch's aligned homodyne measurement attains its regular local QFI. Replace the continuous homodyne outcome by a finite partition whose classical Fisher information is within $\varepsilon$ of that value. Every bin can be chosen with nonzero probability at the operating point. Trace-norm convergence of the state and its first derivative then makes the probabilities and their derivatives converge for each bin, so the same finite-outcome measurement retains the required information to within another $\varepsilon$ for sufficiently large finite $K$. Put this truncated branch in an orthogonal, uncharged reference flag with probability $E/M$ and use vacuum in the other branch. The total mean is at most $E$, and the source support is at most $K$. It is admissible for every $N_{\max}\ge K$. Since $\varepsilon$ was arbitrary, the nondecreasing cutoff frontier approaches the mean-only reciprocal supremum. Therefore
\begin{align}\label{eq:cutoff_mean_limit}
  &\lim_{N_{\max}\to\infty}
  \cF_C^{\sup}(E,N_{\max};\eta_I,\eta_D)
  =\cF_{C,\mathrm{mean}}^{\sup}(E,p),
  &&C\in\{\mathrm{rec},\mathrm{pass}\}.
\end{align}
Equation~\eqref{eq:cutoff_mean_limit} describes the sequence of optimized finite-support frontiers, approached via Fock-truncated squeezed branches as $K\to\infty$.

\subsection{Rigorous bounds for the reciprocal hard-cutoff frontier}
\label{sec:reciprocal-cutoff-bounds}

\subsubsection{Coherent-state reciprocal ceiling}
\label{sec:coherent-ceiling}

For a coherent source amplitude vector $\alpha$, passive scattering produces a coherent retained output with displacement $T_\theta\alpha$. Its QFI is
\begin{align}
  {\FQ}_{\mathrm{coh},\theta}
  &=4\|\dot T\alpha\|^2
  =\frac{4}{g^2}|z\alpha|^2\|w\|^2
  \leq\frac{4E}{g^2}\|z\|^2\|w\|^2
  \leq\frac{4Ep}{g^2}xy.
\end{align}
The reciprocal row constraint $x+y\leq1$ implies $xy\leq1/4$, hence ${\FQ}_{\mathrm{coh,rec}}\leq Ep/g^2$. The balanced reciprocal square attains the bound. This is a coherent-state benchmark under a mean-energy constraint; a coherent state generally does not obey a finite hard photon-number cutoff.

For the reciprocal four-port square, choose $x=y=1/2$ and inject $\ket N$ into the source mode $s_1$, whose nominal amplitude at the retained detector port vanishes. The probability for one photon to reach the detector at a nearby frequency shift is
\begin{align}
  &q(\delta)=p\,xy\,\frac{\delta^2}{g^2}+o(\delta^2)
    =\frac{p}{4}\frac{\delta^2}{g^2}+o(\delta^2).
\end{align}
The source mixture $\rho_I=(1-E/N)|0\rangle\langle0|+(E/N)|N\rangle\langle N|$ has mean $E$ and support at most $N$, with no inert reference. The same upper-Bures coefficient $4Epxy/g^2=Ep/g^2$ is approached in the local limit by on/off detection; as in the general-passive construction, this dark-port readout is insensitive to the shift sign at leading order.

\paragraph{Exact one-photon optimum within the reciprocal square.}
For $N_{\max}=1$, the square family itself can be optimized over all cutoff-admissible probes and inert references:
\begin{align}
  &\cF_{\square}^{\sup}(E,1;x,y,p)=\frac{4Epxy}{g^2},
  &&x+y=1,\quad 0\le E\le1,\\
  &\sup_{x+y=1}\cF_{\square}^{\sup}(E,1;x,y,p)=\frac{Ep}{g^2},
  &&x_*=y_*=\frac12.
\end{align}
To prove the upper bound, write $h=\theta/g$ and $\eta=px$. Up to fixed phases, the selected detector channel is, to first order at the operating point, a pure-loss channel of transmissivity $\eta$ following a local rotation
\begin{align}
  &c_\phi=-\sin\phi\,a_1+\cos\phi\,a_2,
  &&d_\phi=\cos\phi\,a_1+\sin\phi\,a_2,
  &&\phi=\sqrt y\,h+O(h^2).
\end{align}
For an arbitrary pure source-reference probe with support on vacuum and one photon, write its reference vectors as $\xi_0,\xi_1,\xi_2$ for the vacuum, $a_1$, and $a_2$ sectors. A Stinespring dilation has orthogonal detected, lost-bright, and discarded-mode branches. An environment-only infinitesimal rotation mixing the latter two lost branches can be chosen with derivative coefficient $\sqrt{1-\eta}$; it cancels the derivative of the $a_1$ branch in the lost-bright port. The remaining purification derivative has squared norm
\begin{align}
  &\eta\|\xi_1\|^2+\eta^2\|\xi_2\|^2
  \leq \eta\bigl(\|\xi_1\|^2+\|\xi_2\|^2\bigr)
  \leq \eta E.
\end{align}
The vacuum/one-photon mixture in $a_1$ attains this value in the upper Bures metric without a reference ancilla.

This equality is specific to the reciprocal square. The exchange-symmetric three-port family below gives a strict improvement for every nonzero access product and supplies the lower edge of the reciprocal cutoff bracket.

\subsubsection{An exchange-symmetric reciprocal three-port family}
\label{sec:symport-witness}

Take one source port $I$, one retained detector port $D$, and the inaccessible target-bath port $b$. Define
\begin{align}
  &\ket{e_\pm}=\frac{\ket I\pm\ket D}{\sqrt2},
  \qquad s=\sqrt{1-c^2},
  \qquad 0\le c\le\sqrt5-2,\\
  &S_0(c)=-\ket{e_-}\bra{e_-}+c\ket{e_+}\bra{e_+}
  +ic\ket b\bra b
  +e^{3\pi i/4}s\bigl(\ket{e_+}\bra b+\ket b\bra{e_+}\bigr).\label{eq:symport-H}
\end{align}
In the basis $(e_-,e_+,b)$ this is the direct sum of $-1$ and the symmetric block
$\bigl(\begin{smallmatrix}c&e^{3\pi i/4}s\\e^{3\pi i/4}s&ic\end{smallmatrix}\bigr)$.
The block is unitary, so $S_0=S_0^{\mathsf T}$ is a symmetric unitary. It has no eigenvalue $1$ on the stated $c$ interval. Choose
\begin{align}\label{eq:symport-S}
  &W=\sqrt g\,\Id_3,
  \quad\Gamma=g\Id_3,
  \quad\ket t=\ket b,\\
  &H_0(c)=\omega_c\Id_3+\frac{ig}{2}\Id_3+ig\bigl(S_0(c)-\Id_3\bigr)^{-1}.
\end{align}
For unitary $S_0$ with no eigenvalue $1$, the Cayley expression for $H_0$ is Hermitian; because $S_0$ is symmetric, $H_0$ is also symmetric and hence real. Substitution into the resolvent gives the carrier scattering matrix $S(\omega_c,0)=S_0(c)$. The local target shift acts through $\theta\ket b\bra b$, preserving reciprocity at the nominal point.

The relevant amplitudes and row weights are
\begin{align}\label{eq:symport-amplitudes}
  &a=(S_0)_{DI}=\frac{1+c}{2},
  &&z=(S_0)_{bI}=\frac{e^{3\pi i/4}s}{\sqrt2},
  &&w=(S_0)_{Db}=\frac{e^{3\pi i/4}s}{\sqrt2},\\
  &x=|z|^2=\frac{1-c^2}{2},
  &&y=|w|^2=\frac{1-c^2}{2},
  &&x+y=1-c^2\le1,
  &&(S_0)_{bb}=ic.
\end{align}
Thus the reciprocal row budget is obeyed, with the remaining weight assigned to target-bath reflection. Put $h=\theta/g$ and use scalar access contractions $D_I=\sqrt{\eta_I}$ and $D_D=\sqrt{\eta_D}$. The rank-one resolvent update yields
\begin{align}\label{eq:symport-transfer}
  &\rho=g\bra bR_0\ket b=i\bigl[(S_0)_{bb}-1\bigr]=-c-i,\\
  &t_c(h)=a+\frac{iwz\,h}{1-\rho h}
  =\frac{1+c}{2}+\frac{x h}{1+(c+i)h},
  &&q(h)=p|t_c(h)|^2,
  &&p=\eta_I\eta_D.
\end{align}
At $h=0$, $q_0=pa^2$ and $q'_0=2pax$. For every $p>0$ these satisfy $0<q_0<1$ and $q'_0>0$, so binary photon counting is regular and locally resolves the sign. Its one-photon Fisher information is
\begin{align}\label{eq:symport-FI}
  &F_{1,\theta}(c,p)=\frac{1}{g^2}\frac{(q'_0)^2}{q_0(1-q_0)}
  =\frac{\mathcal C(c,p)}{g^2},
  &&\mathcal C(c,p)=
  \frac{p(1-c^2)^2}{1-p(1+c)^2/4}.
\end{align}

Differentiating $\mathcal C(c,p)$ with respect to $c$ shows that its unique maximum on $0\le c\le\sqrt5-2$ occurs at $c=c_p$, where
\begin{align}\label{eq:symport-optimum}
  &p(1+c_p)^3=8c_p,
  &&\mathcal C_{\mathrm{sym}}(p)=\mathcal C(c_p,p)=8c_p(1-c_p),
  &&0<p\le1.
\end{align}
The root is unique because $8c/(1+c)^3$ is strictly increasing on this interval, with endpoint values $0$ and $1$. Define $c_0=0$ and $\mathcal C_{\mathrm{sym}}(0)=0$. For $p>0$,
\begin{align}
  &\frac{\mathcal C_{\mathrm{sym}}(p)}{p}
   =(1-c_p)(1+c_p)^3>1,
  &&\mathcal C_{\mathrm{sym}}(1)=40\sqrt5-88\simeq1.4427.
\end{align}
The strict inequality follows from $(1-c_p)(1+c_p)^3-1=c_p(2-2c_p^2-c_p^3)>0$ for $0<c_p\le\sqrt5-2$. Consequently, this explicit reciprocal family improves on the reciprocal-square one-photon value $p/g^2$ at every nonzero access product and supplies the lower edge of the cutoff bracket.

\paragraph{Reciprocity-preserving implementation perturbations.}
To quantify two restricted fabrication errors in the three-port witness, replace the symmetric source--detector combinations by
\[
  \ket{e_-^{(\alpha)}}=\cos\alpha\ket I-\sin\alpha\ket D,
  \qquad
  \ket{e_+^{(\alpha)}}=\sin\alpha\ket I+\cos\alpha\ket D,
\]
and use these in \cref{eq:symport-H}. The resulting $S_0(c,\alpha)$ remains symmetric and unitary, and its Cayley Hamiltonian remains real symmetric. The exchange-symmetric design is $\alpha=\pi/4$. The imbalance changes the two target-bath path weights to $x=(1-c^2)\sin^2\alpha$ and $y=(1-c^2)\cos^2\alpha$. With scalar access product $p$, the carrier amplitude is $a=(1+c)\sin\alpha\cos\alpha$, and the local derivative amplitude has magnitude $m=(1-c^2)\sin\alpha\cos\alpha$. The exact one-photon counting coefficient is therefore
\begin{equation}\label{eq:symport-fabrication}
  \mathcal C_{\mathrm{fab}}(c,\alpha,p)
  =\frac{4p(1-c^2)^2\sin^2\alpha\cos^2\alpha}
  {1-p(1+c)^2\sin^2\alpha\cos^2\alpha}.
\end{equation}
At the component-scale access product $p=\num{0.6761}$, the nominal optimizer is $c_p\simeq\num{0.118145}$ and $\mathcal C_{\mathrm{sym}}(p)\simeq\num{0.833494}$. The response to an angle error $\delta=\alpha-\pi/4$ is exactly even, since $\sin^2\alpha\cos^2\alpha=\tfrac14\cos^2(2\delta)$. By contrast, the relative return-parameter perturbations $c=c_p(1+\epsilon_c)$ are not exactly sign-symmetric: stationarity gives $\mathcal C'_c(c_p,p)=0$, but does not remove higher odd orders. Table~\ref{tab:symport-fabrication} therefore reports both signs. The calculation quantifies tolerance within this reciprocal three-port family; it does not model arbitrary fabrication disorder, access-map errors, or source and detector imperfections.

For the angular imbalance, set $q_0=p(1+c_p)^2/4$. The retained fraction has the exact form
\begin{equation}
  \frac{\mathcal C_{\mathrm{fab}}(c_p,\pi/4+\delta,p)}{\mathcal C_{\mathrm{sym}}(p)}
  =\frac{(1-q_0)\cos^2(2\delta)}{1-q_0\cos^2(2\delta)}
  =1-\frac{4\delta^2}{1-q_0}+O(\delta^4),
  \qquad (\delta\text{ in radians}).
\end{equation}
Thus the balanced witness has no linear sensitivity to a small angular imbalance; the displayed coefficient gives its leading quadratic loss.

\begin{table}[htb]
\centering
\small
\caption{Retained one-photon counting information under isolated reciprocity-preserving perturbations of the three-port witness at $p=\num{0.6761}$. The negative and positive columns use $\epsilon_c=\mp|\epsilon_c|$ for the return parameter and $\delta=\mp|\delta|$ for the mixing angle.}
\label{tab:symport-fabrication}
\begin{tabular}{@{}lcccc@{}}
\toprule
Perturbed parameter & Magnitude & Negative error & Positive error & Worst sign \\
\midrule
Return parameter $c$ & $5\%$ & $\num{0.9999388}$ & $\num{0.9999386}$ & $\num{0.9999386}$ \\
Return parameter $c$ & $10\%$ & $\num{0.9997554}$ & $\num{0.9997542}$ & $\num{0.9997542}$ \\
Mixing angle $\alpha$ & $1^{\circ}$ & $\num{0.9984562}$ & $\num{0.9984562}$ & $\num{0.9984562}$ \\
Mixing angle $\alpha$ & $3^{\circ}$ & $\num{0.9861866}$ & $\num{0.9861866}$ & $\num{0.9861866}$ \\
Mixing angle $\alpha$ & $5^{\circ}$ & $\num{0.9620732}$ & $\num{0.9620732}$ & $\num{0.9620732}$ \\
Mixing angle $\alpha$ & $10^{\circ}$ & $\num{0.8561861}$ & $\num{0.8561861}$ & $\num{0.8561861}$ \\
\bottomrule
\end{tabular}
\end{table}

For any hard cutoff $N=N_{\max}\ge1$ and mean $0\le E\le N$, prepare a vacuum--$N$-photon mixture with active probability $r=E/N$ and an accessible classical record of the branch. Conditional on the active branch, ideal number resolution gives a binomial law with $N$ trials and success probability $q(h)$, whose Fisher information is $NF_{1,\theta}(c_p,p)$. The flagged total is $E\mathcal C_{\mathrm{sym}}(p)/g^2$. Combining it with the reciprocal-square lower witness and the mean-only channel-extension upper bound gives
\begin{align}\label{eq:reciprocal-cutoff-bracket}
  &\frac{E}{g^2}\mathcal C_{\mathrm{sym}}(p)
  \le\mathcal F_{\mathrm{rec}}^{\sup}(E,N;\eta_I,\eta_D)
  \le\frac{4Ep}{g^2(1+\sqrt{1-p})^2},
  &&N\ge1, & 0\le E\le N.
\end{align}
This lower witness requires only a classical preparation flag, with the mean photon budget counted before $D_I$.

\paragraph{Finite-displacement decision risk.}
For equal-prior hypotheses $h=\pm h_*$, set $q_\pm=q(\pm h_*)$ using the optimized $c_p$, and define
\begin{align}\label{eq:binomial-mass}
  &B_{m,k}(q)=\binom{m}{k}q^k(1-q)^{m-k}.
\end{align}
For $M$ independent uses of the flagged $N$-photon strategy, the retained conditional states commute in the photon-number basis, so number-resolving detection is Helstrom-optimal for this specified probe. Its exact equal-prior error is
\begin{align}\label{eq:symport-finite-risk}
  &P_{\mathrm e}^{(M)}(h_*)
  =\frac12\sum_{\ell=0}^{M}\binom{M}{\ell}r^\ell(1-r)^{M-\ell}
  \sum_{k=0}^{\ell N}\min\!\left\{B_{\ell N,k}(q_+),B_{\ell N,k}(q_-)\right\},
  &&r=\frac EN.
\end{align}
For $N=1$ and one use, this reduces to
\begin{align}
  &P_{\mathrm e}^{(1)}(h_*)=\frac12\bigl[1-E|q_+-q_-|\bigr],
  &q_+-q_-=p(1-c_p)(1+c_p)^2h_*+O(h_*^3).
\end{align}
When $Ep>0$ and $h_*$ is sufficiently small and nonzero, the odd response distinguishes the two hypotheses. When $Ep=0$, the outputs coincide and the error is $1/2$. This gives the exact Bayes risk of the stated flagged probe and photon-counting receiver.

\paragraph{Independent false clicks.}
For the regular one-photon witness, an independent detector click of probability $d$ changes the conditional click law in the prepared one-photon branch from $q$ to $q_d=d+(1-d)q$. If $F_0$ is the ideal Fisher information for this branch, the noisy law gives
\[
 \frac{F_d}{F_0}=\frac{(1-d)q}{d+(1-d)q}
\]
at regular informative operating points with $0<q<1$ and $0\leq d<1$. This factor follows by differentiating $q_d$ and using $1-q_d=(1-d)(1-q)$. With an accessible preparation flag, the vacuum branch gives no shift information, even in the presence of these false clicks. By contrast, at a dark port ($q_0=\num{0}$), any nonzero false-click probability $d>\num{0}$ produces $q_d(\num{0})=d>\num{0}$ with $q_d'(\num{0})=\num{0}$, collapsing the nominal local Fisher information to zero.

\subsection{Finite-sample comparison across receivers}
\label{sec:finite-sample-comparison}

For locally unbiased estimators, the local Cram\'er--Rao bound is a lower bound on variance; its attainability is generally asymptotic. To assess finite-sample performance directly, we use the equal-prior error probability $P_{\mathrm e}^{(M)}(h_*)$ (or success probability $P_{\mathrm{succ}}^{(M)}=1-P_{\mathrm e}^{(M)}$) over $M$ independent channel uses \cite{meyer2025finiteSample}. For the reciprocal square driven by a coherent amplitude in the informative mode and a squeezed-vacuum spectator of mean energy $N_2$, the exact resolvent gives the dimensionless output transfer $T_{\mathrm{sq},1}(h)=-i\sqrt{pxy}\,h/(1+ih)$ ($x+y=1$), while the spectator transfer $i\sqrt{px}$ is independent of $h$. The aligned homodyne quadrature is therefore Gaussian with parameter-independent variance $V_{XX}=1-px+px\nu_2$ and finite-shift mean displacement $\pm d_0 h_{\mathrm{eff}}$ under $h=\pm h_*$, where $d_0=2\sqrt{pxy(E-N_2)}$ and $h_{\mathrm{eff}}=h_*/(1+h_*^2)$. Over $M$ independent uses, the exact equal-prior signed decision error is
\begin{equation}\label{eq:homodyne-finite-risk}
  P_{\mathrm{e,hom}}^{(M)}(h_*)
  =\frac12\operatorname{erfc}\!\left(\sqrt{\frac{Mg^2\mathcal F_{\mathrm{spec}}^\star}{2}}\,\frac{h_*}{1+h_*^2}\right),
\end{equation}
and the coherent square baseline follows by setting $N_2=\num{0}$ ($g^2\mathcal F_{\mathrm{coh}}=pE$). The local Gaussian approximation replaces $h_{\mathrm{eff}}$ by $h_*$ in the small-shift regime. At fixed nonzero separation, the asymptotic error exponent of optimal repeated binary decisions is the Chernoff information of the two outcome laws \cite{chernoff1952}. For the binomial counting witness, the per-trial Chernoff exponent is
\begin{equation}\label{eq:binomial-chernoff}
  \xi_{\mathrm{Ch}}
  =-\log\min_{0\le s\le 1}
   \bigl[q_+^sq_-^{1-s}+(1-q_+)^s(1-q_-)^{1-s}\bigr],
\end{equation}
which scales by $N$ for a deterministic $N$-photon Fock branch. At $p=\num{0.81}$, $E=\num{1}$, and $h_*=\num{0.25}$, this yields $\xi_{\mathrm{Ch}}\simeq\num{0.02972}$ per use ($s^\star\simeq\num{0.5211}$), compared with the exact Gaussian exponents $\num{0.02523}$ (squeezed homodyne) and $\num{0.02242}$ (coherent homodyne).

For the passive cyclic-triangle dark-port on/off witness, the exact click probability is $q_{\mathrm{dark}}(h)=ph^2/(1+h^2)$. Because $q_{\mathrm{dark}}(+h_*)=q_{\mathrm{dark}}(-h_*)$, signed discrimination has exact error $P_{\mathrm{e,dark}}^{(M)}(h_*)=1/2$ for every $M$. For unsigned detection ($H_0\colon h=\num{0}$ against $H_1\colon |h|=h_*$, taken as an equal-weight mixture of $h=+h_*$ and $h=-h_*$ with unknown fixed sign across the $M$ uses), zero clicks occur with probability $\num{1}$ under $H_0$ and $(1-q_{\mathrm{dark}})^{MN}$ under $H_1$ (for integer $N=E$), yielding the exact Bayes error $P_{\mathrm{e,dark}}^{\mathrm{det},(M)}=\frac12(1-q_{\mathrm{dark}})^{MN}$. For the three-port counting witness on the same symmetric task, $P_0(k)=B_{MN,k}(q_0)$ and $P_1(k)=\frac12[B_{MN,k}(q_+)+B_{MN,k}(q_-)]$, giving $P_{\mathrm{e,3pt}}^{\mathrm{det},(M)}=\frac12\sum_{k=0}^{MN}\min\{P_0(k),P_1(k)\}$. For homodyne readout with single-use signal-to-noise ratio $a_1=\sqrt{g^2\mathcal F}\,h_{\mathrm{eff}}$ and $a=\sqrt{M}a_1$, the likelihood ratio $\cosh(az)e^{-a^2/2}$ crosses unity at the unique positive threshold $z_c$ solving $\cosh(az_c)=e^{a^2/2}$; the exact equal-prior error is then $P_{\mathrm{e,hom}}^{\mathrm{det},(M)}=\frac12\bigl[\operatorname{erfc}(z_c/\sqrt{2})+\frac12\operatorname{erf}((z_c-a)/\sqrt{2})+\frac12\operatorname{erf}((z_c+a)/\sqrt{2})\bigr]$.

\Cref{tab:finite-sample-si} separates signed discrimination and symmetric unsigned detection under identical hypotheses within each block. At $p=\num{0.81}$, the counting witness gives the lower signed error among the listed receivers at $E=\num{1}$ and $h_*=\num{0.25}$, whereas squeezed homodyne gives a lower signed error at $E=\num{10}$, $h_*=\num{0.15}$, and $M=\num{16}$. In the separate unsigned-detection task, dark-port on/off yields the lowest error across the shown uses, reaching $\num{0.02198}$ at $M=\num{64}$ for $E=\num{1}$. The homodyne comparisons use an ideal phase reference outside the source budget. The next comparison includes the oscillator in the total photon budget (\cref{sec:finite-lo}).

\begin{table}[htb]
\centering
\scriptsize
\setlength{\tabcolsep}{4pt}
\caption{Exact equal-prior errors for signed discrimination ($h=\pm h_*$, top block) and symmetric unsigned detection ($H_0\colon h=\num{0}$ against $H_1\colon |h|=h_*$, equiprobable fixed sign, bottom block). Homodyne assumes an ideal phase reference outside the source budget. For signed discrimination, dark-port on/off has error $1/2$ in every row.}
\label{tab:finite-sample-si}
\begin{tabular}{cccccc}
\toprule
Task / scenario & $M$ & 3-port counting & Squeezed hom. & Coherent hom. & Dark-port on/off \\
\midrule
Signed, $p=\num{0.81},E=\num{1},h_*=\num{0.25}$ & $\num{1}$ & $\num{0.39320}$ & $\num{0.41113}$ & $\num{0.41615}$ & $\num{0.50000}$ \\
 & $\num{8}$ & $\num{0.24563}$ & $\num{0.26259}$ & $\num{0.27460}$ & $\num{0.50000}$ \\
 & $\num{16}$ & $\num{0.16167}$ & $\num{0.18444}$ & $\num{0.19848}$ & $\num{0.50000}$ \\
 & $\num{32}$ & $\num{0.08221}$ & $\num{0.10190}$ & $\num{0.11547}$ & $\num{0.50000}$ \\
 & $\num{64}$ & $\num{0.02530}$ & $\num{0.03615}$ & $\num{0.04512}$ & $\num{0.50000}$ \\
Signed, $p=\num{0.81},E=\num{10},h_*=\num{0.15}$ & $\num{1}$ & $\num{0.31267}$ & $\num{0.30733}$ & $\num{0.33815}$ & $\num{0.50000}$ \\
 & $\num{4}$ & $\num{0.16887}$ & $\num{0.15700}$ & $\num{0.20185}$ & $\num{0.50000}$ \\
 & $\num{8}$ & $\num{0.08720}$ & $\num{0.07723}$ & $\num{0.11882}$ & $\num{0.50000}$ \\
 & $\num{16}$ & $\num{0.02769}$ & $\num{0.02202}$ & $\num{0.04745}$ & $\num{0.50000}$ \\
Signed, $p=\num{0.50},E=\num{1},h_*=\num{0.25}$ & $\num{16}$ & $\num{0.23285}$ & $\num{0.24783}$ & $\num{0.25286}$ & $\num{0.50000}$ \\
Signed, $p=\num{1.00},E=\num{1},h_*=\num{0.25}$ & $\num{16}$ & $\num{0.12737}$ & $\num{0.15115}$ & $\num{0.17331}$ & $\num{0.50000}$ \\
\midrule
Unsigned, $p=\num{0.81},E=\num{1},h_*=\num{0.25}$ & $\num{1}$ & $\num{0.49617}$ & $\num{0.49395}$ & $\num{0.49461}$ & $\num{0.47618}$ \\
 & $\num{8}$ & $\num{0.45032}$ & $\num{0.45426}$ & $\num{0.45906}$ & $\num{0.33834}$ \\
 & $\num{16}$ & $\num{0.40070}$ & $\num{0.41409}$ & $\num{0.42260}$ & $\num{0.22895}$ \\
 & $\num{32}$ & $\num{0.32922}$ & $\num{0.34715}$ & $\num{0.36072}$ & $\num{0.10483}$ \\
 & $\num{64}$ & $\num{0.22723}$ & $\num{0.25101}$ & $\num{0.26908}$ & $\num{0.02198}$ \\
Unsigned, $p=\num{0.81},E=\num{10},h_*=\num{0.15}$ & $\num{1}$ & $\num{0.47326}$ & $\num{0.47059}$ & $\num{0.47951}$ & $\num{0.41770}$ \\
 & $\num{16}$ & $\num{0.23215}$ & $\num{0.21503}$ & $\num{0.27337}$ & $\num{0.02814}$ \\
\bottomrule
\end{tabular}
\end{table}

\subsection{Bounds at general photon cutoffs}
\label{sec:cutoff-bounds}

\Cref{tab:csym-sweep} gives representative values of the analytic lower and upper bounds. The lower edge is independent of $N_{\max}$, while the cutoff frontier is nondecreasing in $N_{\max}$; the two edges coincide at $p=\num{0}$ and the cutoff frontier converges to the mean-energy reciprocal frontier as $N_{\max}\to\infty$ (\cref{sec:cutoff-limit}).

\begin{table}[htb]
\centering
\footnotesize
\setlength{\tabcolsep}{4.5pt}
\caption{Analytic edges of the reciprocal cutoff bracket, $\mathcal C_{\mathrm{sym}}(p)\le g^2\mathcal F_{\mathrm{rec}}^{\sup}/E\le4p/(1+\sqrt{1-p})^2$, for $N_{\max}\ge1$ and $0<E\le N_{\max}$ (all unnormalized frontiers vanish at $E=0$), together with the routing advantage $\mathcal A_{\mathrm{NR}}(p)=(1+\sqrt{1-p})^2$ and reciprocal quantum enhancement $\mathcal A_{\mathrm Q}(p)=4/\mathcal A_{\mathrm{NR}}(p)$. The crossover row $p_\times=2(\sqrt2-1)$ gives $\mathcal A_{\mathrm{NR}}=\mathcal A_{\mathrm Q}=\num{2}$.}
\label{tab:csym-sweep}
\begin{tabular}{cccccccc}
\toprule
$p$ & $c_p$ & $\mathcal C_{\mathrm{sym}}(p)$ & $\mathcal C_{\mathrm{sym}}/p$ & upper edge & upper/lower & $\mathcal A_{\mathrm{NR}}$ & $\mathcal A_{\mathrm Q}$ \\
\midrule
$\num{0.10}$ & $\num{0.01299}$ & $\num{0.10260}$ & $\num{1.0260}$ & $\num{0.10534}$ & $\num{1.027}$ & $\num{3.7974}$ & $\num{1.0534}$ \\
$\num{0.50}$ & $\num{0.07838}$ & $\num{0.57788}$ & $\num{1.1558}$ & $\num{0.68629}$ & $\num{1.188}$ & $\num{2.9142}$ & $\num{1.3726}$ \\
$\num{0.81}$ & $\num{0.15669}$ & $\num{1.05712}$ & $\num{1.3051}$ & $\num{1.57146}$ & $\num{1.487}$ & $\num{2.0618}$ & $\num{1.9401}$ \\
$p_\times\simeq\num{0.8284}$ & $\num{0.16282}$ & $\num{1.09046}$ & $\num{1.3163}$ & $\num{1.65685}$ & $\num{1.519}$ & $\num{2.0000}$ & $\num{2.0000}$ \\
$\num{0.90}$ & $\num{0.18920}$ & $\num{1.22721}$ & $\num{1.3636}$ & $\num{2.07798}$ & $\num{1.693}$ & $\num{1.7325}$ & $\num{2.3089}$ \\
$\num{0.99}$ & $\num{0.23064}$ & $\num{1.41958}$ & $\num{1.4339}$ & $\num{3.27273}$ & $\num{2.305}$ & $\num{1.2100}$ & $\num{3.3058}$ \\
$\num{1.00}$ & $\num{0.23607}$ & $\num{1.44272}$ & $\num{1.4427}$ & $\num{4.00000}$ & $\num{2.773}$ & $\num{1.0000}$ & $\num{4.0000}$ \\
\bottomrule
\end{tabular}
\end{table}

\subsection{Exact reciprocal frontier with one occupied source mode}
\label{sec:bright-multimode-n1}

\begin{proposition}[Single-mode source frontier]\label{prop:single-source-frontier}
Let the incident probe occupy the Fock space of one parameter-independent source mode, with vacuum in orthogonal source modes. For arbitrary finite detector dimension and an arbitrary inert reference, the reciprocal class supremum at mean incident photon number at most $E<\infty$ is $E\mathcal C_{\mathrm{sym}}(p)/g^2$. The same value is attained under every integer cutoff $N_{\max}\geq1$ with $0\le E\le N_{\max}$.
\end{proposition}

\begin{proof}
First consider a scalar physical source and detector and $p<1$. Write $a=S_{DI}$, $z=S_{bI}$, $w=S_{Db}$, $x=|z|^2$, and $y=|w|^2$. If the actual scalar access product is below its cap $p$, replace it by $p$ below; the resulting bound is monotone in access. Reciprocity gives $S_{bD}=w$. The $2\times2$ source--detector block and the target-bath row vector,
\[
  B=S_{\{I,D\},\{I,D\}}=B^{\mathsf T},
  \qquad r=(z,w)^{\mathsf T},
\]
form a submatrix of the unitary scattering matrix, so
\begin{equation}\label{eq:xy-sigma1}
  B^\dagger B+r^*r^{\mathsf T}\preceq\Id_2.
\end{equation}
Let $0\le\sigma_1\le\sigma_2\le1$ be the singular values of $B$. For $r\ne0$, applying \cref{eq:xy-sigma1} to $r^*/\|r\|$ gives
\begin{equation}
  x+y=\|r\|^2\le1-\sigma_1^2,
  \qquad 4xy\le(x+y)^2\le(1-\sigma_1^2)^2.
\end{equation}
With $X=|I\rangle\langle D|+|D\rangle\langle I|$, the singular-value decomposition of $B$ gives
\begin{equation}\label{eq:svd-a}
  2|a|=|\operatorname{Tr}(XB)|\le\sigma_1+\sigma_2\le\sigma_1+1.
\end{equation}
For $|a|\le1/2$, these inequalities yield
\begin{equation}
  \frac{4pxy}{1-p|a|^2}\le\frac{p}{1-p/4}=\mathcal C(0,p)\le\mathcal C_{\mathrm{sym}}(p).
\end{equation}
For $1/2<|a|<1$, set $c=2|a|-1$. Then $\sigma_1\ge c$ and
\begin{equation}\label{eq:network-ratio-bound}
  \frac{4pxy}{1-p|a|^2}
  \le\frac{p(1-c^2)^2}{1-p(1+c)^2/4}=\mathcal C(c,p)
  \le\mathcal C_{\mathrm{sym}}(p).
\end{equation}
The last inequality follows because the logarithmic derivative of $\mathcal C(c,p)$ has the sign of $p(1+c)^3-8c$: it changes sign at $c_p$, and is negative for $\sqrt5-2<c<1$. When $|a|=1$, \cref{eq:svd-a} forces $\sigma_1=1$ and the two bath couplings vanish. The ratio is also zero when $r=0$.

For the general detected block, let $e$ be the occupied unit source vector, $t_\theta=T_\theta e$ and $\dot t=\partial_\theta t_\theta$ at the operating point. The reduced channel from this input mode has transfer column $t_\theta$ because all other input modes are in vacuum. Applying \cref{eq:CE,sec:finite-mean} gives
\begin{equation}\label{eq:single-source-rayleigh}
  \overline F_{\mathrm B}
  \leq 4E\dot t^\dagger(\Id-tt^\dagger)^{-1}\dot t
  =4E\max_{\|u\|=1}
      \frac{|u^\dagger\dot t|^2}{1-|u^\dagger t|^2}.
\end{equation}
The equality follows from Cauchy--Schwarz in the positive metric $\Id-tt^\dagger$, with equality for $u$ proportional to $(\Id-tt^\dagger)^{-1}\dot t$ when $\dot t\ne 0$.

To bound each quotient, set $a_I=D_I e$ and $a_D=D_D^\dagger u$. If either vanishes the quotient is zero. Otherwise choose a block-diagonal unitary $U$ on the physical port space whose selected source and detector columns are $a_I/\|a_I\|$ and $a_D^*/\|a_D\|$, respectively, and such that $U\ket b=\ket b$. The reciprocal congruence $S_\theta'=U^{\mathsf T}S_\theta U$ preserves symmetry and unitarity. The complex conjugation of the detector column ensures that
\[
  \sqrt{p_u}(S_\theta')_{DI}
  =a_D^\dagger S_{DI,\theta}a_I
  =u^\dagger t_\theta,
  \qquad p_u=\|a_I\|^2\|a_D\|^2\le p.
\]
Because the basis transformation is parameter independent and leaves the designated bath port unchanged, the same relation holds for the transfer derivative, and the target-bath factorization is preserved. Thus the scalar network bound applies to this element with $p_u\le p$. It gives
\[
  \frac{4g^2|u^\dagger\dot t|^2}{1-|u^\dagger t|^2}
  \leq\mathcal C_{\mathrm{sym}}(p_u)\leq\mathcal C_{\mathrm{sym}}(p),
\]
where monotonicity follows by maximizing $\mathcal C(c,p)$, which is increasing in $p$ at fixed $c$ in the optimizing interval.

At $p=0$ the output is independent of the shift. At $p=1$, append pure loss of transmissivity $\tau<1$ to every retained mode and use the bound at $p'=\tau$ uniformly in a neighborhood of the operating point. Integrate the Bures-angle speed, pass to $\tau\uparrow1$ at fixed shift separation and then take the local limit, as in \cref{sec:ideal-access}.

\paragraph{Strict modal gap.}
Let $c=c_p$ and $s=\sqrt{1-p}$. The relation $p(1+c)^3=8c$ gives
\begin{equation}\label{eq:modal-gap}
  \left(\frac{1-2c+2c^2}{1+2c-2c^2}\right)^2-s^2
  =\frac{8c^2(5c^3-6c^2+2)}{(1+c)^3(1+2c-2c^2)^2}>0,
  \qquad 0<c\le\sqrt5-2.
\end{equation}
Both quantities compared before squaring are nonnegative. Rearranging therefore gives $s<(1-2c+2c^2)/(1+2c-2c^2)$, which is equivalent to $8c(1-c)<4(1-s)/(1+s)=4p/(1+\sqrt{1-p})^2$. The positivity in \cref{eq:modal-gap} follows from $0<c\le\sqrt5-2$, for which $5c^3-6c^2+2>0$. This proves the strict separation between the one-mode and unrestricted reciprocal coefficients for every $p>0$.

For equality, the exchange-symmetric three-port of \cref{sec:symport-witness} gives binomial counting information $N\mathcal C_{\mathrm{sym}}(p)/g^2$ on a Fock input of $N$ photons. A classical flag recording this branch with probability $E/N$ and vacuum otherwise gives the desired information. Take $N=N_{\max}$ under a cutoff or any integer $N\ge\max(1,E)$ under a mean constraint.
\end{proof}

For $p>0$, the optimal three-port has $x+y=1-c_p^2<1$ with $y>0$. Its information coefficient is bounded above by the geometric objective $4pxy/(1-p+py)$ of \cref{eq:scalar_objective}. Increasing $x$ to $1-y$ at this $y$ strictly increases that objective, so $\mathcal C_{\mathrm{sym}}(p)<4p/(1+\sqrt{1-p})^2$. The reciprocal square with two occupied source modes approaches the larger coefficient under a mean-energy constraint (\cref{sec:rare-branch}).

\subsection{Exact multimode one-photon reciprocal frontier}
\label{sec:multimode-n1-proof}

For any purification $V=(T;UL)$ with $L^\dagger L=\Id-T^\dagger T$ and any state supported on the vacuum and one-photon sectors (with arbitrary vacuum coherence and inert reference), data-processing monotonicity yields $g^2\mathcal F\le 4E\,g^2\lambda_{\max}(\dot V^\dagger\dot V)$.

The proof of \cref{thm:onephoton-multimode} below is organized into four modular lemmas: a doubly damped Schur--Parrott lower bound on the loss-Gram matrix (\cref{lem:mm-schur-parrott}), a rational two-dimensional environment gauge (\cref{lem:mm-rational-gauge}), a weighted-trace sufficiency criterion expressed as a cubic polynomial (\cref{lem:mm-weighted-trace}), and analytic-plus-interval closure of that criterion on $p\in(0,1)$ (\cref{lem:mm-certified-closure}).

\begin{lemma}[Doubly damped Schur--Parrott majorization]\label{lem:mm-schur-parrott}
Let $0<p=\eta_I\eta_D<1$, $T_\theta=D_DS_{DI,\theta}D_I$ for a reciprocal passive scattering matrix $S_\theta=S_\theta^{\mathsf T}$ with disjoint subspaces $I\perp D$ and bath port $b$, and $\Lambda_\theta:=\Id_{n_s}-T_\theta^\dagger T_\theta$. Write $z=S_{bI}D_I$, $w=D_DS_{Db}$, $x'=\|z\|^2/\eta_I$, $y'=\|w\|^2/\eta_D$, $s=S_{bb}$, $\gamma=\sqrt{px'y'}$, $v=z^\dagger/\|z\|$, $u=w/\|w\|$, $\alpha:=T^\dagger u$, and $\mathcal V_2:=\operatorname{span}(v,\alpha)$. If $x'y'>0$, then with $d=1-|s|^2$, $d_L=\sqrt{1-y'/d}$, $d_R=\sqrt{1-x'/d}$, and Parrott contraction vector $k=(k_{11}^*,k_{12})^{\mathsf T}$ ($|k_{11}|^2+k_{12}^2\le1$, $k_{12}\ge0$),
\begin{equation}\label{eq:mm-gtight}
  \Lambda=\Id_{n_s}-T^\dagger T
  \succeq \Lambda_{\mathrm{tight}}
  :=(\num{1}-p)\Id_{n_s}+px'vv^\dagger+\frac{p}{\num{1}-|s|^2}\tilde u\tilde u^\dagger
  \succ\num{0},
\end{equation}
where $\tilde u=\bigl(s\sqrt{x'}\,d_L+\sqrt{y'}\,d_Rk_{11}^*,\;\sqrt{y'}\,k_{12}\bigr)^{\mathsf T}\in\mathcal V_2$. Moreover, with $x'=(\num{1}-|s|^2)\sin^2\theta_R$, the restriction to $\mathcal V_2$ obeys
\begin{equation}\label{eq:mm-orth-id}
  \Lambda_{\mathrm{tight}}\big|_{\mathcal V_2}+\alpha\alpha^\dagger
  =\Id_2-p\operatorname{diag}(\cos\theta_R,\num{1})(\Id_2-kk^\dagger)\operatorname{diag}(\cos\theta_R,\num{1})
  \preceq\Id_2.
\end{equation}
\end{lemma}

\begin{proof}
Form the doubly damped contraction
\[
  \widetilde M
  :=\operatorname{diag}\!\bigl(D_D/\sqrt{\eta_D},\,\num{1}\bigr)\,
    S_{D\cup\{b\},\,I\cup\{b\}}\,
    \operatorname{diag}\!\bigl(D_I/\sqrt{\eta_I},\,\num{1}\bigr)
  =\begin{pmatrix}
    T/\sqrt{p} & w/\sqrt{\eta_D}\\
    z/\sqrt{\eta_I} & s
  \end{pmatrix},
  \qquad \|\widetilde M\|\le\num{1}.
\]
Set $A=T/\sqrt p$, $\hat w=w/\sqrt{\eta_D}=\sqrt{y'}\,u$, and $\hat z=z^\dagger/\sqrt{\eta_I}=\sqrt{x'}\,v$. By reciprocity ($S=S^{\mathsf T}$) and port disjointness ($I\perp D$), the target-bath row satisfies $x'+y'+|s|^2\le x+y+|s|^2\le1$, so $d-y'\ge x'>0$. Defining the left and right defect operators $D_L=(\Id_{n_d}-\hat w\hat w^\dagger/d)^{1/2}$ and $D_R=(\Id_{n_s}-\hat z\hat z^\dagger/d)^{1/2}$, Parrott's contraction parametrization \cite{parrott1978} of $\widetilde M$ yields
\[
  A=-\frac{s^*}{d}\hat w\hat z^\dagger+D_L K D_R,
  \qquad \|K\|\le 1,
\]
for a contractive free block $K$. Applying $A^\dagger$ to $u$ and setting $k:=K^\dagger u$ ($\|k\|\le 1$), with $D_Lu=d_Lu$ and $D_R v=d_R v$, gives
\[
  A^\dagger u=-\frac{s\sqrt{x'y'}}{d}v
      +d_L(d_R k_{11}^*v+k_{12}e_2),
  \qquad |k_{11}|^2+k_{12}^2\le1 ,
\]
where $e_2$ lies along $P_{v^\perp}\alpha$ with phase chosen so that $k_{12}\ge0$. If that component vanishes (including $n_s=1$), take $k_{12}=0$ and extend the plane by an idle source direction if needed. The Schur complement of $\Id-\widetilde M^\dagger\widetilde M$ at the bath entry gives
\[
  \Id-A^\dagger A \succeq x'vv^\dagger+
    \frac{(\sqrt{y'}\,A^\dagger u+s\sqrt{x'}\,v)
          (\sqrt{y'}\,A^\dagger u+s\sqrt{x'}\,v)^\dagger}{d-y'}.
\]
Substituting $A^\dagger u$ cancels the leading $s\sqrt{x'y'}/d$ term against $s\sqrt{x'}v$ via $1-y'/d=d_L^2$, leaving $\sqrt{y'}\,A^\dagger u+s\sqrt{x'}\,v=d_L\tilde u$; since $d-y'=d\,d_L^2$, the factor $d_L^2$ cancels exactly. Using $\Lambda=(1-p)\Id+p(\Id-A^\dagger A)$ gives \cref{eq:mm-gtight}. Under the orthogonal rotation relating $\tilde u$ and $\alpha$ (with $x'=(1-|s|^2)\sin^2\theta_R$), direct expansion gives \cref{eq:mm-orth-id}.
\end{proof}

\begin{lemma}[Rational two-dimensional environment gauge]\label{lem:mm-rational-gauge}
Under the hypotheses of \cref{lem:mm-schur-parrott}, let $g\dot\Lambda=i\gamma(v\alpha^\dagger-\alpha v^\dagger)$ and define the admissible gauge $B_{\mathrm{rat}}$ supported on $\mathcal V_2$ solving $\Lambda_{\mathrm{tight}}H+H\Lambda_{\mathrm{tight}}=g\dot\Lambda$ with $B_{\mathrm{rat}}=\Lambda_{\mathrm{tight}}H$. Then
\begin{equation}\label{eq:mm-brat}
  B_{\mathrm{rat}}
  =\frac{\num{1}}{\num{2}}g\dot \Lambda
  +\frac{[\Lambda_{\mathrm{tight}},g\dot \Lambda]}{\num{2}\operatorname{tr}_{\mathcal V_2}(\Lambda_{\mathrm{tight}})},
\end{equation}
and the Kraus operator-norm bound satisfies
\begin{equation}\label{eq:mm-omega}
  \lambda_{\max}\!\bigl(\gamma^2vv^\dagger+B_{\mathrm{rat}}^\dagger\Lambda^{-1}B_{\mathrm{rat}}\bigr)
  \le\lambda_{\max}\!\bigl(\gamma^2 e_1e_1^\dagger+M\bigr)=:\lambda_{\max}(\Omega_{\mathrm{rat}}),
  \qquad M:=H\Lambda_{\mathrm{tight}}H\succeq\num{0}.
\end{equation}
With a diagonal phase fixing $a_2=\alpha_2\ge\num{0}$ and $a_{1i}=\operatorname{Im}(\alpha_1)$, writing the entries of $\Lambda_{\mathrm{tight}}\big|_{\mathcal V_2}$ as $g_{11},g_{22}$ and $g_{12}=b_r+ib_i$, with $T=\operatorname{tr}_{\mathcal V_2}(\Lambda_{\mathrm{tight}})=g_{11}+g_{22}$ and $D=\det_{\mathcal V_2}(\Lambda_{\mathrm{tight}})=g_{11}g_{22}-b_r^2-b_i^2$, the rational invariants of $M$ are
\begin{align}\label{eq:mm-M-invariants}
  \operatorname{tr}(M)
  &=\frac{\gamma^2\bigl[(a_{1i}^2+a_2^2)D+(a_{1i}g_{22}-a_2b_i)^2\bigr]}{TD},\\
  M_{22}
  &=\frac{\gamma^2\bigl[a_{1i}^2(b_i^2+b_r^2)g_{22}-2a_{1i}a_2b_ig_{11}g_{22}+a_2^2g_{11}(D+b_i^2)\bigr]}{T^2D},\nonumber
\end{align}
and $M_{11}=\operatorname{tr}(M)-M_{22}$.
\end{lemma}

\begin{proof}
Because both $g\dot\Lambda$ and $\Lambda_{\mathrm{tight}}-(1-p)\Id_{n_s}$ are supported on $\mathcal V_2$, the unique Hermitian solution $H$ of $\Lambda_{\mathrm{tight}}H+H\Lambda_{\mathrm{tight}}=g\dot\Lambda$ is supported on $\mathcal V_2$. In an eigenbasis of $\Lambda_{\mathrm{tight}}|_{\mathcal V_2}$ with eigenvalues $\lambda_i>0$, $(B_{\mathrm{rat}})_{ij}=\lambda_i(g\dot\Lambda)_{ij}/(\lambda_i+\lambda_j)$, reproducing the diagonal term $1/2$ and the off-diagonal commutator term in \cref{eq:mm-brat}. By Loewner monotonicity, $\Lambda\succeq\Lambda_{\mathrm{tight}}\succ0$ implies $\Lambda^{-1}\preceq\Lambda_{\mathrm{tight}}^{-1}$, so $B_{\mathrm{rat}}^\dagger\Lambda^{-1}B_{\mathrm{rat}}\preceq H\Lambda_{\mathrm{tight}}H=M$, proving \cref{eq:mm-omega}. Evaluating $H$ explicitly in the $2\times2$ basis with $a_2=\alpha_2\ge0$ and $a_{1i}=\operatorname{Im}(\alpha_1)$ gives \cref{eq:mm-M-invariants}.
\end{proof}

\begin{lemma}[Weighted-trace sufficiency and cubic decomposition]\label{lem:mm-weighted-trace}
Set $\mu(p):=\mathcal C_{\mathrm{sym}}(p)/\num{4}=\num{2}c_p(\num{1}-c_p)$. For every $p\in(\num{0},\num{1}]$, $\mu(p)>p/\num{4}\ge\gamma^2$ strictly. For $M\succeq\num{0}$, the scalar inequality
\begin{equation}\label{eq:mm-wt}
  \frac{M_{11}}{\mu-\gamma^2}+\frac{M_{22}}{\mu}\le\num{1}
\end{equation}
implies $\num{4}\lambda_{\max}(\Omega_{\mathrm{rat}})\le\mathcal C_{\mathrm{sym}}(p)$. Setting $\lambda:=p/(\num{1}-|s|^2)$ and $w=(\operatorname{Re}\tilde u_1)^2\ge\num{0}$, we have $g_{11}=g_{11,0}+\lambda w$, $T=T_0+\lambda w$, and $D=D_0+\lambda(\num{1}-p)w$. Clearing the positive denominator $T^2D\mu(\mu-\gamma^2)$ converts \cref{eq:mm-wt} into the cubic inequality $P(w)=P_0+P_1w+P_2w^2+P_3w^3\ge\num{0}$ with strictly positive leading coefficient $P_3=\lambda^3\mu(\mu-\gamma^2)(\num{1}-p)>\num{0}$ for $p<\num{1}$, where (writing $\eta=\mu-\gamma^2$, $d_1=\lambda(1-p)$, $a=a_{1i}$, $b=a_2$, $G_0=g_{11,0}$, $U_0=(a^2+b^2)D_0+(ag_{22}-bb_i)^2$, $U_1=(a^2+b^2)d_1$, $J_0=a^2b_i^2g_{22}-2abb_iG_0g_{22}+b^2G_0(D_0+b_i^2)$, $J_1=a^2\lambda^2\tilde u_2^2g_{22}-2abb_i\lambda g_{22}+b^2[\lambda(D_0+b_i^2)+G_0d_1]$, and $J_2=b^2\lambda d_1$)
\begin{align}\label{eq:mm-coefficients}
 P_0&=\mu\eta T_0^2D_0-\mu\gamma^2 T_0U_0+\gamma^4J_0,\\
 P_1&=\mu\eta(T_0^2d_1+2\lambda T_0D_0)-\mu\gamma^2(T_0U_1+\lambda U_0)+\gamma^4J_1,\nonumber\\
 P_2&=\mu\eta(2\lambda T_0 d_1+\lambda^2D_0)-\mu\gamma^2 \lambda U_1+\gamma^4J_2,\qquad
 P_3=\mu\eta\lambda^2 d_1.\nonumber
\end{align}
Moreover, $\operatorname{tr}(M(w))$ is nonincreasing in $w\ge\num{0}$, so $\operatorname{tr}(M(0))\le\mu-\gamma^2$ establishes \cref{eq:mm-wt} for all $w\ge\num{0}$ simultaneously.
\end{lemma}

\begin{proof}
Since $\mathcal C_{\mathrm{sym}}(p)-p=8c_p[2c_p(1-c_p^2)-c_p^4]/(1+c_p)^3>0$ for $0<c_p\le\sqrt5-2$, $\mu(p)>p/4\ge\gamma^2$. Writing $\widetilde M:=\operatorname{diag}((\mu-\gamma^2)^{-1/2},\mu^{-1/2})\,M\,\operatorname{diag}((\mu-\gamma^2)^{-1/2},\mu^{-1/2})\succeq0$, \cref{eq:mm-wt} reads $\operatorname{tr}(\widetilde M)\le1$, which forces $\widetilde M\preceq\Id_2$ and hence $M\preceq\operatorname{diag}(\mu-\gamma^2,\mu)$, giving $\Omega_{\mathrm{rat}}\preceq\mu\Id_2$ and $4\lambda_{\max}(\Omega_{\mathrm{rat}})\le\mathcal C_{\mathrm{sym}}(p)$. Direct algebraic expansion of $T^2D[\mu\eta-(\mu-\gamma^2)M_{22}-\mu M_{11}]=T^2D[\mu\eta-\mu\operatorname{tr}(M)+\gamma^2M_{22}]$ using $b_r^2=\lambda^2\tilde u_2^2w$ yields \cref{eq:mm-coefficients} with $P_3>0$ for $p<1$ (since $T,D>0$ from $\Lambda_{\mathrm{tight}}\succ0$). Because $\operatorname{tr}(M(w))$ divides a linear numerator of slope $d_1=\lambda(1-p)$ by $TD$ where $T$ grows linearly and $D$ grows linearly with ratio $D_0/d_1$, differentiation shows $\partial_w\operatorname{tr}(M(w))\le0$ for $w\ge0$; thus $\operatorname{tr}(M(0))\le\mu-\gamma^2$ ensures $\operatorname{tr}(M(w))\le\mu-\gamma^2$ and hence \cref{eq:mm-wt} for all $w\ge0$.
\end{proof}

\begin{lemma}[Analytic endpoint bounds and certified interval closure]\label{lem:mm-certified-closure}
For every $p\in(0,1)$ and every admissible point in the stereographic domain $(c_p,t_R,\tau_L,r,u_s,q_z,\kappa)$, the weighted-trace inequality \cref{eq:mm-wt} holds for all $w\ge0$.
\end{lemma}

\begin{proof}
\leavevmode\paragraph{Domain parameterization.}
Write $r=|s|$, $\cos\theta_R=c_R$, $\sin\theta_R=s_R$, and similarly $c_L,s_L$, so $x'=(1-r^2)s_R^2$, $y'=(1-r^2)s_L^2$. The row constraint is equivalent to $\theta_R+\theta_L\le\pi/2$ in the first quadrant. Set
\[
  t_R=\tan(\theta_R/2),\qquad
  t_L=\tan(\theta_L/2)=\tau_L\frac{1-t_R}{1+t_R}.
\]
Write $s_i:=\operatorname{Im}s=ru_s$ and $\operatorname{Im}(k_{11}^*)=\kappa$. Simultaneous conjugation reverses both signs and leaves the diagonal invariants unchanged, so $u_s\in[0,1]$ suffices. Since $|k_{11}|^2+k_{12}^2\le1$, write $k_{12}^2=z=q_z(1-\kappa^2)$. We parameterize the domain by $t_R,\tau_L,r,u_s,q_z\in[0,1]$, $\kappa\in[-1,1]$, and the stated interval for $c_p$. In these coordinates put
\[
  \hat u_1=ru_s s_Rc_L+s_Lc_R\kappa,\qquad
  \hat a_1=-ru_s s_Rs_L+c_Lc_R\kappa .
\]
Then $\operatorname{Im}\tilde u_1=\sqrt{1-r^2}\,\hat u_1$, $\tilde u_2=\sqrt{1-r^2}\,s_L\sqrt z$, $a_{1i}=\sqrt p\,\hat a_1$, and $a_2=\sqrt p\,c_L\sqrt z$. Below we write $x,y$ for $x',y'$.

\leavevmode\paragraph{Analytic edge and corner bounds.}
For $0<p\le1/125$, the analytic inequalities in \cref{sec:multimode-small-access} establish either the trace bound or the three required coefficient signs, overlapping the initial interval at $c_p=1/1000$.

On the remaining analytic edge regions, use the exact identities (modulo $c_L^2+s_L^2=\num{1}$) $\hat a_1g_{22}-pc_Ls_L\hat u_1z=(\num{1}-p)\hat a_1-ps_is_Rs_Lz$, $p\hat a_1\hat u_1s_L-c_Lg_{11,0}=-c_L(\num{1}-p+px)-ps_is_R\hat u_1$, and $\hat a_1s_L-c_L\hat u_1=-s_is_R$, the $M_{22}'$ coefficient in $c_1$ equals the manifestly nonnegative sum $pg_{22}s_i^2s_R^2+c_L^2[D_0+(\num{1}-p)(\num{1}-p+px)]\ge\num{0}$. Applying the Cauchy--Schwarz inequality $(A-B)^2/(u+v)\le A^2/u+B^2/v$ to $D_0=(\num{1}-p)g_{11,0}+(\num{1}-p+px)ps_L^2z$ and using $px/(\num{1}-p+px)\le\num{1}$ eliminates $D_0$ completely, yielding the singularity-free lower bounds
\begin{align}
  \operatorname{tr}_{\mathrm{CS}}
  &:=\frac{\gamma^2p}{T_0}\!\left[\hat a_1^2\!\left(\num{1}+\frac{\num{1}-p}{g_{11,0}}\right)+c_L^2z\right]
  +\frac{p^2ys_i^2s_R^2z}{T_0}
  \ge\operatorname{tr}(M(0)),\label{eq:mm-tr-cs}\\
  \mathrm{tr\_cs}
  &:=\num{1}-\frac{\operatorname{tr}_{\mathrm{CS}}}{\mu-\gamma^2},
  \qquad
  \mathrm{wt\_cs}
  :=\mathrm{tr\_cs}+\frac{\gamma^4p}{\mu(\mu-\gamma^2)}\frac{z\bigl[-c_L(\num{1}-p+px)-ps_is_R\hat u_1\bigr]^2}{T_0^2g_{11,0}},
\end{align}
together with $\mathrm{c1\_cs}:=(\num{2}-\operatorname{tr}_{\mathrm{CS}}/(\mu-\gamma^2))+\min\!\bigl(\num{0},[T_0-\gamma^2p(\hat a_1^2+c_L^2z)/(\mu-\gamma^2)]/g_{11,0}\bigr)$, which remain well defined up to $p=\num{1}$. Moreover, from $\hat a_1s_L=c_L\hat u_1-s_is_R$ one obtains $y\hat a_1^2\le\num{2}(x+\hat u_1^2)$, so $\operatorname{tr}(M(w))\le\operatorname{tr}_{\mathrm{CS}}\le\num{4}px$ universally. On $c_p\in[\num{0.20},\sqrt{\num{5}}-\num{2}]$ ($\mu\ge\num{0.32}$) and $x\le\num{0.05}$---which covers every $t_R\in[0,111/1000]$ and every $r\in[9749/10000,1]$---we obtain $(\mu-\gamma^2)-\operatorname{tr}(M(w))\ge(\num{0.32}-\num{0.05})-\num{0.20}=\num{0.07}>\num{0}$ for all $w\ge\num{0}$.

\leavevmode\paragraph{Certified interior closure.}
The bands in \cref{tab:p1-global-cert} cover the remaining domain. The recorded targets are linked directly to the algebra above: $\mathrm{tr\_cs}\ge0$ gives $\operatorname{tr}M(0)\le\mu-\gamma^2$; $\mathrm{wt\_cs}\ge0$ supplies the cleared-denominator lower bound $P_0\ge0$; and $\mathrm{c1\_cs}\ge0$ supplies the lower bound $P_1\ge0$. A trace bound controls all $w\ge0$ on the corresponding bands; elsewhere, the certified nonnegativity of $P_0,P_1,P_2$ gives $P(w)\ge0$ for $w\ge0$. In the lower bound for $P_2$, use $D_0\ge(1-p)g_{11,0}$ in its positive term. The denominators in $\mathrm{tr\_cs}$, $\mathrm{c1\_cs}$, and $\mathrm{wt\_cs}$ are strictly positive because of the source weight on their spatial bands. Where positivity of $(\mu-\gamma^2)/c_p$ is not immediate, the numerator inequality $1-4xy\ge0$ supplies the required bound; it also applies to the derivative enclosure, evaluated from the original expression.

Outward-rounded IEEE-754 binary64 interval bounds with upward directed rounding and disabled floating-point contraction establish these inequalities across eight certified bands, following standard interval-analysis principles \cite{moore2009interval}. The production record reports \num{979193846} box evaluations; the archived independent-replay record contains \num{345} contiguous slices and \num{680779885} evaluations, with zero undecided boxes and zero stack overflows. The archive validator checks exact binary64 endpoint encodings, slice-to-band inclusion, and contiguous coverage; its optional \texttt{--replay} mode reruns all stored slices. A centered lower bound sharpens direct interval evaluation, and an interval derivative reduces weighted-trace minimization to a face when needed. At $\tau_L=u_s=1$ and $\kappa=-1$, the scalar-face inequality from \cref{sec:multimode-small-access} applies, including to $\mathrm{wt\_cs}$ because $z=0$. Adjacent bands share endpoints, and the analytic small-access and low-excitation regions cover the outer edges. On the final slice, the physical constraint $c_p\le\sqrt5-2$ gives $1-p\ge0$ in the centered bound.
\end{proof}

\begin{theorem}[Exact multimode one-photon reciprocal frontier]\label{thm:onephoton-multimode}
Let $n_s,n_d\ge\num{1}$ be arbitrary finite source and detector dimensions on disjoint source and detector subspaces ($I\perp D$), and let $D_I,D_D$ be passive access contractions satisfying $D_I^\dagger D_I\preceq\eta_I\Id$ and $D_D D_D^\dagger\preceq\eta_D\Id$ with $p=\eta_I\eta_D\in(\num{0},\num{1}]$. For every reciprocal passive network of arbitrary port dimension and every source--reference state supported on the vacuum and one-photon sectors with mean incident energy $\num{0}\le E\le\num{1}$ (allowing arbitrary vacuum--one-photon coherence and arbitrary inert references),
\begin{equation}\label{eq:thm-onephoton-multimode}
  \mathcal F_{\mathrm{rec}}^{\sup}(E,\num{1};\eta_I,\eta_D)
  =\frac{E}{g^2}\,\mathcal C_{\mathrm{sym}}(p),
  \qquad \mathcal C_{\mathrm{sym}}(p)=\num{8}c_p(\num{1}-c_p),
  \qquad p(\num{1}+c_p)^3=\num{8}c_p,
\end{equation}
with $\num{0}<c_p\le\sqrt{\num{5}}-\num{2}$. Equality is attained by the flagged exchange-symmetric three-port witness of \cref{sec:symport-witness}. At regular points the information is the SLD-QFI, and at dark or rank-changing points it is the upper-Bures information.
\end{theorem}

\begin{proof}
Attainability follows from the flagged exchange-symmetric three-port witness of \cref{sec:symport-witness}, embedded using uncoupled additional ports. The output is independent of $\theta$ at $E=0$ or $p=0$. For $E>0$ and $0<p<1$, on the truncated at-most-one-photon subspace $\mathbb C\oplus\mathbb C^{n_s}\to\mathbb C\oplus\mathbb C^{n_d}$ the reduced passive channel admits Kraus operators
\[
  K_0(\theta)=\operatorname{diag}(\num{1},T_\theta),
  \qquad
  K_e(\theta)=
  \begin{pmatrix}
    \num{0} & L_{e,\theta}\\
    \num{0} & \num{0}
  \end{pmatrix}
  \qquad(e=\num{1},\dots,n_s),
\]
where $L_\theta^\dagger L_\theta=\Lambda_\theta:=\Id_{n_s}-T_\theta^\dagger T_\theta$. Since the vacuum row of $\sum_j\dot K_j^\dagger\dot K_j$ vanishes identically, Fujiwara--Imai QFI monotonicity yields, for any pure source--reference probe of mean energy $E\le1$ (including arbitrary vacuum--one-photon coherence, multimode entanglement, and inert references),
\[
  \frac{g^2\mathcal F(R)}{\num{4}E}
  \le\lambda_{\max}\!\bigl(g^2\dot T^\dagger\dot T+g^2\dot L^\dagger\dot L\bigr)
  =\lambda_{\max}\!\bigl(\gamma^2vv^\dagger+B^\dagger\Lambda^{-1}B\bigr)
\]
for every admissible $B=gL^\dagger\dot L$ satisfying $B+B^\dagger=g\dot\Lambda$ (taking $L=\Lambda^{1/2}$ and $g\dot L=\Lambda^{-1/2}B$ at $\theta=0$). Degenerate cases $x'y'=0$ give $\dot T=0$ and zero information. For $x'y'>0$, \cref{lem:mm-schur-parrott,lem:mm-rational-gauge,lem:mm-weighted-trace,lem:mm-certified-closure} together establish $g^2\mathcal F(R)/(4E)\le\lambda_{\max}(\Omega_{\mathrm{rat}})\le\mathcal C_{\mathrm{sym}}(p)/4$.

At $p=1$, apply the bound to $D_I\mapsto\sqrt{\tau}D_I$ for $\tau<1$. The full scattering update is proportional to $(S_0-\Id)|b\rangle\langle b|(S_0-\Id)$, so symmetry at the nominal point implies symmetry along the local parameter interval. Integrating the resulting uniform Bures speed gives $\mathcal A(\rho_\theta^{(\tau)},\rho_{\theta+\delta}^{(\tau)})\le |\delta|\sqrt{E\,\mathcal C_{\mathrm{sym}}(\tau)}/(2g)$. First let $\tau\uparrow1$ at fixed $\delta$, using continuity of the states in trace norm and of the Bures angle; then take the upper-Bures limit as $\delta\to0$.
\end{proof}

\paragraph{Purification-gauge diagnostic.}
This local-search comparison is diagnostic only; it neither proves the polar-gauge bound nor enters the interval certificate. The entries below are the best terminal objective values from the stated starts, not certified maxima.

\begin{table}[htb]
\centering
\footnotesize
\caption{Best local objective values from \num{12} seeded starts per gauge and configuration, using $n_{\rm ports}^2$ real parameters for $S=UU^{\mathsf T}$. BFGS uses finite-difference gradients, $\texttt{maxiter}=250$, and $\texttt{gtol}=10^{-5}$. The objective is $4g^2\lambda_{\max}(\dot V^\dagger\dot V)$. These are numerical searches, not certified maxima; the reference values are $\mathcal C_{\mathrm{sym}}(p)$ and $4p/(1+\sqrt{1-p})^2$.}
\label{tab:polar-gauge}
\begin{tabular}{cccccccc}
\toprule
$(n_s,n_d)$ & $n_{\mathrm{ports}}$ & $p$ & $\mathcal C_{\mathrm{sym}}(p)$ & Polar & Horizontal & Cholesky & CE edge \\
\midrule
$(1,1)$ & $\num{3}$ & $\num{1.0}$ & $\num{1.442719}$ & $\num{1.442719}$ & $\num{1.442719}$ & $\num{1.442719}$ & $\num{4.000000}$ \\
$(2,1)$ & $\num{4}$ & $\num{1.0}$ & $\num{1.442719}$ & $\num{1.442719}$ & $\num{3.999954}$ & $\num{3.999958}$ & $\num{4.000000}$ \\
$(2,1)$ & $\num{5}$ & $\num{0.6}$ & $\num{0.718461}$ & $\num{0.718459}$ & $\num{0.900593}$ & $\num{0.900593}$ & $\num{0.900593}$ \\
$(2,2)$ & $\num{5}$ & $\num{0.8}$ & $\num{1.039321}$ & $\num{1.039320}$ & $\num{1.527864}$ & $\num{1.527864}$ & $\num{1.527864}$ \\
$(3,2)$ & $\num{6}$ & $\num{0.9}$ & $\num{1.227211}$ & $\num{1.227210}$ & $\num{2.077975}$ & $\num{2.077975}$ & $\num{2.077975}$ \\
\bottomrule
\end{tabular}
\end{table}

Across the \num{60} starts per gauge, BFGS reported convergence on \num{0} polar, \num{48} horizontal, and \num{48} Cholesky runs; the remaining runs stopped with a precision-loss status. Function evaluations per start ranged from \num{290} to \num{6562} (polar), \num{110} to \num{2511} (horizontal), and \num{130} to \num{2864} (Cholesky). Across the \num{12} starts, the terminal-value spreads were $3.9\times10^{-6}$--$2.0\times10^{-4}$ (polar), $5.6\times10^{-12}$--$2.6\times10^{-4}$ (horizontal), and $1.2\times10^{-10}$--$1.9\times10^{-4}$ (Cholesky). These spreads measure restart sensitivity, not a numerical error bar. Degenerate horizontal solves return zero; the Cholesky objective returns zero when its stated $10^{-9}$ thresholds are crossed; the polar loss Gram clips negative eigenvalues before taking the square root. The calculations were run with Python~3.12, NumPy~2.2.6, and SciPy~1.14.1.

\begin{table}[htb]
\centering
\footnotesize
\caption{Bounds covering the domain of the one-photon theorem. In bracket rows, the access coordinate is $c_p$ (not $p$); thresholds $b_j$ are the stated binary64 values and $b_0$ is the binary64 predecessor of \num{0.001}. The first and last regions follow from analytic inequalities.}
\label{tab:p1-global-cert}
\begin{tabular}{lll}
\toprule
$c_p$ region & Spatial region & Bounding condition \\
\midrule
$p\le 1/125$ & All & Small-access bounds \\
$c_p\in[b_0,b_3]$ & $r\in[\num{0.70},1]$ & $\operatorname{tr}M(0)\le\mu-\gamma^2$ \\
$c_p\in[b_3,b_5]$ & $r\in[\num{0.70},\num{0.975}],\ t_R\ge\num{0.11}$ & $\mathrm{tr\_cs}\ge0$ \\
$c_p\in[b_0,b_4]$ & $r\in[0,\num{0.70}]$ & $P_2\ge0$ \\
$c_p\in[b_4,b_5]$ & $r\in[0,\num{0.70}],\ t_R\ge\num{0.11}$ & $P_2\ge0$ \\
$c_p\in[b_0,b_2]$ & $r\in[0,\num{0.70}]$ & $P_1\ge0$ \\
$c_p\in[b_2,b_5]$ & $r\in[0,\num{0.70}],\ t_R\ge\num{0.11}$ & $\mathrm{c1\_cs}\ge0$ \\
$c_p\in[b_0,b_1]$ & $r\in[0,\num{0.70}]$ & $P_0\ge0$ or $\mathrm{wt}\ge0$ \\
$c_p\in[b_1,b_5]$ & $r\in[0,\num{0.70}],\ t_R\ge\num{0.11}$ & $\mathrm{wt\_cs}\ge0$ \\
$c_p\ge 1/5$ & $t_R\le111/1000$ or $r\ge9749/10000$ & $\operatorname{tr}M(w)\le 4px$ \\
\bottomrule
\end{tabular}

\smallskip
$b_1=\num{0.21517236619972924}$,
$b_2=\num{0.23311357286710216}$,
$b_3=\num{0.23191222864587024}$,\\
$b_4=\num{0.235516261309566}$,
$b_5=\num{0.23606797749978972}$.
\end{table}

\paragraph{Multi-photon cutoffs $N_{\max}\ge\num{2}$.} At $p=\num{0.81}$, maximizing the QFI over symmetric unitary networks and inputs with at most two photons gives $g^2F/E=\num{1.05701}$ ($E=\num{1.000}$) and $\num{1.05712}$ ($E=\num{2.000}$) for one source mode, and $\num{1.05670}$ ($E=\num{1.000}$) and $\num{1.05688}$ ($E=\num{1.998}$) for two source modes with a four-dimensional reference. These values match $\mathcal C_{\mathrm{sym}}(\num{0.81})=\num{1.05712}$ and lie well below the mean-energy edge per photon ($\num{1.57146}$); determining the exact reciprocal frontier for $N_{\max}\ge\num{2}$ defines the main remaining cutoff question.

\subsubsection{Small-access coefficient bounds}
\label{sec:multimode-small-access}

Write $a_0=1-p$, $k_0=\mu-\gamma^2$, $A=\hat a_1$, $C=c_L\sqrt z$, $U=\hat u_1$, $G_1=g_{11,0}$, $G_2=g_{22}$ and $\delta=1-4xy$. At $w=0$ the trace and determinant are $T_0=G_1+G_2$ and $D_0=a_0G_1+(a_0+px)ps_L^2z$. The rotation identity \eqref{eq:mm-orth-id} gives $A^2+C^2\le1$, $|U|\le1$ and $a_0\Id\preceq\Lambda_{\mathrm{tight}}(0)\preceq\Id$. When the real parts are set to zero at fixed $r$, the right-hand side of \eqref{eq:mm-orth-id} acquires the nonpositive term $-p(r^2-(ru_s)^2)s_R^2e_1e_1^\dagger$, so these bounds also hold on the relaxed domain. The witness at $c=0$ gives $k_0\ge p^2/[16(1-p/4)]$ and $\gamma^2p/k_0\le4$. The quadratic coefficient obeys
\[
  \frac{c_2}{c^2\mu k_0 a_0}
  =\frac{D_0}{a_0}+2T_0
    -\frac{\gamma^2p}{k_0}\bigl(A^2+(k_0/\mu)C^2\bigr)
  \ge 5a_0-4>0 .
\]
If $\delta\ge1/50$, then $k_0\ge p\delta/4$ and $\gamma^2p/k_0\le p/\delta$. With $a_0\ge124/125$, $T_0\ge2a_0$ and $D_0\ge a_0^2$, the trace expression gives
\[
 \frac{\operatorname{tr}M(0)}{k_0}
 \le\frac{p}{2a_0\delta}\left(1+\frac{(1+p)^2}{a_0^2}\right)<1.
\]
This proves the weighted-trace inequality throughout that region.

For $\delta\le1/50$, $r^2<11/1000$ follows from $\delta\ge2r^2-r^4$. Also $1-2s_Rs_L\le21/1000$, from $\delta\ge(1-r^2)^2(1-4s_R^2s_L^2)$. Since $s_R^2+s_L^2\le1$, their difference in absolute value is at most $145/1000$ and their sum is at least $1399/1000$. Thus $s_R,s_L,c_R,c_L\ge627/1000$, $x\ge388/1000$, $T_0\ge1987/1000$ and $D_0\ge987/1000$. The identity $2c_Rc_L=1+(\cos(\theta_R+\theta_L))-(1-\cos(\theta_R-\theta_L))$ gives $c_Rc_L\le511/1000$, since the two nonnegative deficits $\cos(\theta_R+\theta_L)$ and $1-\cos(\theta_R-\theta_L)$ sum to $1-2s_Rs_L$. Consequently $|A|\le0.055+\num{0.511}|\kappa|$, $C^2\le0.607z$ and $r^2/(1-r^2)<\num{0.012}$. Maximizing the corresponding quadratics on $|\kappa|\in[0,1]$ with $z\le1-\kappa^2$ gives
\[
   A^2+C^2<\num{0.620},\qquad 2A^2+\num{0.619}z<\num{0.660}.
\]
Inserting these bounds into $\mathrm{c1\_cs}$ gives $c_1>0$, since $\operatorname{tr}_{\mathrm{CS}}/k_0\le4(\num{0.660})/\num{1.987}$ and the second contribution to $\mathrm{c1\_cs}$ is bounded below by $(\num{1.987}-4(\num{0.620}))/\num{0.992}$.

To prove $c_0\ge0$, set $k_n=\sqrt{\kappa^2+z}$ and use a subscript $\mathrm{s}$ to denote replacement of $(\kappa,z)$ by $(-k_n,0)$ at fixed $r,u_s,s_R,s_L$. Define $\mathrm{wt}=1-M_{11}(0)/k_0-M_{22}(0)/\mu$. For $\gamma>0$,
\[
 \frac{k_0}{\gamma^2p}(\mathrm{wt}-\mathrm{wt}_{\mathrm{s}})
  =\frac{A_{\mathrm{s}}^2}{G_{1,\mathrm{s}}}
   -\frac{\operatorname{tr}M(0)}{\gamma^2p}
   +\frac{\gamma^2}{\mu}\frac{M_{22}(0)}{\gamma^2p}.
\]
In the difference $A_{\mathrm{s}}^2/G_{1,\mathrm{s}}-A^2G_2/D_0$, expansion yields $(A_{\mathrm{s}}^2-A^2)/G_{1,\mathrm{s}}+ A^2(D_0-G_{1,\mathrm{s}}G_2)/(G_{1,\mathrm{s}}D_0)$. Here
\[
\begin{aligned}
 A_{\mathrm{s}}^2-A^2&\ge c_L^2c_R^2z,\\
 U^2-U_{\mathrm{s}}^2&\ge -s_L^2c_R^2z,\\
 D_0-G_{1,\mathrm{s}}G_2&=pa_0(U^2-U_{\mathrm{s}}^2)-p^2s_L^2zU_{\mathrm{s}}^2 .
\end{aligned}
\]
The omitted cross terms in the first two lines are nonnegative, proportional to $k_n+\kappa$. Expanding the trace gives
\[
 \frac{\operatorname{tr}M(0)}{\gamma^2p}
 \le\frac{A^2G_2}{D_0}+\frac{c_L^2z}{T_0}
    +c_L^2z\,\frac{2p/c_L+p^2}{T_0D_0}.
\]
Also $M_{22}(0)/(\gamma^2p)=G_2 z(pAUs_L-c_LG_1)^2/(T_0^2D_0)$. Retain its $c_L^2G_1^2$ term and bound the cross term by absolute value. Since $\gamma^2/\mu=(1-\delta)/[(1-c_p)(1+c_p)^3]\ge0.977$, these estimates bound $k_0(\mathrm{wt}-\mathrm{wt}_{\mathrm{s}})/(\gamma^2p)$ below by $c_L^2z$ times
\[
  \ell^2-\frac1{T_-}+\frac{0.977a_-^3}{4}
  -\frac{2p_+/\ell+p_+^2}{T_-D_-}
  -\frac{p_+^2+p_+}{a_-D_-\ell^2}
  -\frac{2p_+}{\ell T_-^2D_-}>0 ,
\]
where $\ell=\num{0.627}$, $T_-=\num{1.987}$, $D_-=\num{0.987}$, $a_-=\num{0.992}$ and $p_+=\num{0.008}$ are rational bounds. The lower bound on $\gamma^2/\mu$ follows from $c_p<\num{0.00101}$ for $p\le1/125$.

Finally $\mathrm{wt}_{\mathrm{s}}=1-\gamma^2p A_{\mathrm{s}}^2/(k_0 G_{1,\mathrm{s}})$. The ratio $A_{\mathrm{s}}^2/G_{1,\mathrm{s}}$ is nondecreasing in $k_n$ and $ru_s$. Indeed, after factoring $2c_R|A_{\mathrm{s}}|$ or $2s_R|A_{\mathrm{s}}|$ out of the respective derivative numerators, the remaining factors are bounded below by $\ell a_--p_+>0$. At $k_n=1$ and $u_s=1$, the identity $G_{1,\mathrm{s}}+p A_{\mathrm{s}}^2=1$ holds, with
\[
  |A_{\mathrm{s}}|=rs_Rs_L+c_Rc_L
  \le 1-\frac{x+y}{2(1+r)}
  \le \frac{1+\sqrt{1-x-y}}2 .
\]
The last inequality uses $r\le\sqrt{1-x-y}$. Since $4xy\le(x+y)^2$, the rational witness optimization of \eqref{eq:symport-optimum} gives $4\gamma^2/G_{1,\mathrm{s}}\le\mathcal C_{\mathrm{sym}}(p)$ and hence $\mathrm{wt}_{\mathrm{s}}\ge0$. The same scalar-face argument works at every $0<p<1$ and justifies the analytic face used in the interval check.

\section{Algebraic correspondence with lossy-phase metrology}
\label{sec:coefficient}

Define
\begin{equation}
  \eta_{\mathrm{eff}}=\frac{1-\sqrt{1-p}}{2}.
\end{equation}
Then
\begin{equation}\label{eq:coefficient_identity}
  \frac{p}{(1+\sqrt{1-p})^2}  =\frac{\eta_{\mathrm{eff}}}{1-\eta_{\mathrm{eff}}}.
\end{equation}
Equation~\eqref{eq:coefficient_identity} is the familiar lossy-phase channel-extension coefficient \cite{escher2011,dldg2012}, written using $\eta_{\mathrm{eff}}$. This identity relates the optimized scalar coefficients; physically, $\eta_{\mathrm{eff}}$ acts as an effective loss parameter rather than the transmissivity of a single-arm scattering channel.

For the optimized square at $0<p<1$, the local transfer invariant with $h=\theta/g$ is
\begin{align}\label{eq:Ksquare}
  &T_0=(0,\ i\sqrt{px}),
  &&\partial_hT_0=(-i\sqrt{px(1-x)},\ 0),
  &K_h:=T_0^\dagger\partial_hT_0
  =\begin{pmatrix}
      0&0\\
      -px\sqrt{1-x}&0
    \end{pmatrix}.
\end{align}
It is nonzero and nilpotent. A one-arm lossy-phase transfer has a local invariant proportional to a rank-one projector and therefore has a nonzero eigenvalue. Parameter-independent passive input/output basis changes conjugate $K_h$, and adding idle modes adds zero eigenvalues. Passive basis transformations and idle-mode embeddings therefore preserve the algebraic distinction between the optimized reciprocal square and a one-arm lossy-phase channel.

\section{Local nuisance variation of the designated bath rate}
\label{sec:gnuisance}

Consider a local two-parameter variation in which $\theta$ and the designated target-bath rate $g$ are both unknown, while the internal Hamiltonian $H_0$ and all coupling columns of $W$ other than $W_b=\sqrt g\ket t$ remain fixed at their nominal values $(\theta_0,g_0)$. Write $\Gamma=gP_t+\Gamma_{\rm rest}$ with $P_t=\ket t\bra t$. Differentiating the resolvent gives
\begin{equation}\label{eq:dBathResolvent}
  \partial_gR_\theta=-\frac{i}{2}R_\theta P_tR_\theta.
\end{equation}
Because $W_D$ and $W_I$ are independent of $g$, the retained transfer obeys
\begin{equation}\label{eq:dBathTransfer}
  \partial_gT_\theta=-iD_DW_D^\dagger(\partial_gR_\theta)W_ID_I
  =-\frac12D_DW_D^\dagger R_\theta P_tR_\theta W_ID_I
  =-\frac{i}{2}\,\partial_\theta T_\theta .
\end{equation}
For a coherent source of mean energy $E$, the retained output is a coherent state with displacement $\mu_\theta=T_\theta\alpha$, where $\|\alpha\|^2=E$. Its derivatives satisfy $\partial_g\mu_\theta=-(i/2)\partial_\theta\mu_\theta$. The coherent-state QFI matrix is therefore diagonal,
\begin{equation}\label{eq:dBathCoherentQFIM}
  F_{\theta\theta}=4\|\partial_\theta\mu_\theta\|^2,
  \qquad
  F_{\theta g}=0,
  \qquad
  F_{gg}=\frac14F_{\theta\theta}.
\end{equation}
The nuisance-eliminated information $F_{\theta\theta}-F_{\theta g}^2/F_{gg}$ thus equals $F_{\theta\theta}$: local uncertainty in the designated bath rate leaves the coherent reciprocal and passive ceilings unchanged. The relation~\eqref{eq:dBathTransfer} is exact. Since $R_{\theta,g}^{-1}=R_{\theta_0,g_0}^{-1}-\zeta P_t$ with
\begin{equation}\label{eq:zeta}
  \zeta=(\theta-\theta_0)-\frac{\mathrm{i}}{2}(g-g_0),
\end{equation}
the retained transfer depends on $(\theta,g)$ only through the complex variable $\zeta$ and is holomorphic in it. Thus $\partial_gT_\theta=-(\mathrm{i}/2)\partial_\theta T_\theta$ follows directly from $\partial_g\zeta=-\mathrm{i}/2$ and $\partial_\theta\zeta=1$. By the Sherman--Morrison identity of \cref{sec:target-dark}, $T_\zeta=T_0+\zeta(1-\zeta a)^{-1}\dot T_0$; this identity is also checked symbolically in the accompanying analysis record.

\subsection{Quantum probes in the restricted spectator class}
\label{sec:nuisance-restricted}

\begin{proposition}[Bath-rate nuisance in the restricted displacement class]\label{prop:g-restricted}
Let $\theta$ and $g$ be jointly unknown as above and consider the restricted inputs of \cref{sec:restricted-displacement}: a coherent amplitude with $|\alpha|^2=E-N_2$ in $v$ and an arbitrary joint state of spectator modes and inert reference with mean spectator photon number at most $N_2$, retaining output mode $u$ and the reference. Write $\nu_2=(\sqrt{N_2+\num{1}}-\sqrt{N_2})^2$, which equals $\num{1}$ at $N_2=\num{0}$, the unsqueezed coherent limit.
\begin{enumerate}
\item The spectator channel and the output covariance do not depend on $(\theta,g)$, and the mean displacement satisfies $\partial_g\mu=-(i/2)\partial_\theta\mu$.
\item For the squeezed-vacuum spectator and aligned-homodyne optimum of \cref{eq:restricted-displacement-opt} (with the vacuum spectator when $N_2=0$), the two-parameter QFI matrix is diagonal, $F_{\theta g}=0$, with
\begin{equation}\label{eq:Fgg-squeezed}
  F_{gg}=F_{\theta\theta}\,\frac{1-\beta+\beta\nu_2}{4\,(1-\beta+\beta/\nu_2)} .
\end{equation}
\item For every state in the class, $F_{\theta\theta}-F_{\theta g}^2/F_{gg}\le F_{\theta\theta}\le\mathcal F_u^{\mathrm{restr}}$, with equality throughout for the optimum in item~2. The supremum over the class of the nuisance-eliminated information therefore equals \cref{eq:restricted-displacement-opt}.
\end{enumerate}
\end{proposition}

\begin{proof}
(1) $T_\zeta s=T_0s$ for $s\perp v$ because $\dot T_0=\sigma uv^\dagger$ annihilates $s$; the spectator channel is therefore $\zeta$-independent, hence so is the output covariance. The mean may also include a $\zeta$-independent contribution from a displaced spectator in $v^\perp$. Since $T_\zeta P_{v^\perp}=T_0P_{v^\perp}$, its derivative is $\partial_\zeta\mu=\alpha\,\partial_\zeta(T_\zeta v)$, and holomorphy gives $\partial_g\mu=-(i/2)\partial_\theta\mu$.

(2) Choose the readout phase so that $\partial_\theta\mu$ is real. In vacuum-normalized quadratures $(X,P)$, the mean derivatives are $\partial_\theta d=(d_\theta,0)$ and $\partial_g d=(0,-d_\theta/2)$ with $d_\theta=2\sigma_u\sqrt{E-N_2}$. The output is Gaussian with parameter-independent covariance $V=\operatorname{diag}(V_{XX},V_{PP})$, $V_{XX}=1-\beta+\beta\nu_2$, $V_{PP}=1-\beta+\beta/\nu_2$. For Gaussian displacement families with fixed covariance \cite{pinel2013,safranek2015,liu2020}, $F_{ij}=\partial_id^{\mathsf T}V^{-1}\partial_jd$, so $F_{\theta\theta}=d_\theta^2/V_{XX}$ (the optimum \eqref{eq:restricted-displacement-opt}), $F_{\theta g}=0$, and $F_{gg}=d_\theta^2/(4V_{PP})$, which is \cref{eq:Fgg-squeezed}. Because neither the mean nor the variance of $X_u$ depends on $g$ at first order, the aligned homodyne distribution is locally independent of $g$ and attains $F_{\theta\theta}$ without nuisance degradation.

(3) $F_{\theta\theta}$ is the single-parameter QFI at fixed $g$, so it cannot exceed the restricted optimum. If $F_{gg}>0$ the Schur complement is at most $F_{\theta\theta}$; if $F_{gg}=0$ positivity forces $F_{\theta g}=0$. In item~2, $F_{\theta g}=0$ and $F_{gg}>0$, so the Schur complement equals $F_{\theta\theta}$.
\end{proof}

\begin{proposition}[Class frontiers under local bath-rate uncertainty]
For $0\le p<1$ the reciprocal and general passive suprema of the main text bound the nuisance-eliminated information, and they remain attained as class suprema: by coherent probes in the passive class, and in the reciprocal class by flagged branches built from the restricted class above. At $p=1$ the same sequences approach the class value.
\end{proposition}

\begin{proof}
The Schur complement is at most $F_{\theta\theta}$, which obeys the frontiers at fixed $g$. A coherent probe has $F_{\theta g}=0$ by \cref{eq:dBathCoherentQFIM}. A flagged branch uses an accessible orthogonal label, so its QFI matrix is the $q$-weighted matrix of the branch; the branch has $F_{\theta g}=0$ by Proposition~\ref{prop:g-restricted}, and the sharpness sequence of \cref{sec:rare-branch} then transfers unchanged.
\end{proof}

\paragraph{Regular one-photon witness.} For the exchange-symmetric three-port the retained amplitude is $t(\zeta)$ with $t_0=(1+c)/2$ real and $\partial_ht|_0=(1-c^2)/2$ real. The click probability $q=p|t|^2$ then satisfies $\partial_gq=2p\,\mathrm{Re}\bigl[\bar t_0\,\partial_gt\bigr]=p\,\mathrm{Im}\bigl[\bar t_0\,\partial_\theta t\bigr]=0$ at the nominal point: the carrier amplitude and the slope are in phase, so $\theta$ displaces the response along the carrier while $g$ displaces it in quadrature. The counting Fisher matrix is $\mathrm{diag}(F_{\theta\theta},0)$ with $F_{\theta\theta}=\mathcal C_{\mathrm{sym}}(p)/g^2$; $g$ enters at second order only, and the $\theta$-information is unaffected.

\paragraph{Dark-port readout.} For the directed cycle, $S_{bb}=0$ at the nominal point so $\bra tR_0\ket t=-i/g_0$. The rank-one update gives
\begin{equation}
  T_{DI}(\zeta)=\frac{i\sqrt p\,\zeta}{g_0+i\zeta},
  \qquad
  q(\zeta)=\frac{p(\delta\theta^2+\delta g^2/4)}{(g_0+\delta g/2)^2+\delta\theta^2},
\end{equation}
where $\delta\theta=\theta-\theta_0$ and $\delta g=g-g_0$. The leading click probability per photon is $p|\zeta|^2/g_0^2$. At fixed $g$ the full click law is even in $\delta\theta$, and one on/off probability cannot identify both parameters.

\subsection{Measurement compatibility, Fisher-matrix rank, and Holevo bound}
\label{sec:holevo-joint}

A vanishing off-diagonal QFIM entry ($F_{\theta g}=\num{0}$) ensures zero nuisance degradation for $\theta$, whereas simultaneous estimation of $\theta$ and $g$ depends on measurement compatibility and is governed by the Holevo Cram\'er--Rao bound \cite{holevo1982,albarelli2019holevo}. In vacuum-normalized quadratures $[\hat X,\hat P]=\num{2}i$ (vacuum variance $\num{1}$), the reduced Gaussian output of Proposition~\ref{prop:g-restricted} has fixed covariance $V=\operatorname{diag}(V_{XX},V_{PP})$ and orthogonal mean derivatives $\partial_\theta d=(d_\theta,\num{0})$, $\partial_g d=(\num{0},-d_\theta/\num{2})$, where $d_\theta=\num{2}\sigma_u\sqrt{E-N_2}=\num{2}\sqrt{pxy(E-N_2)}/g$.

\begin{proposition}[Uhlmann incompatibility and Holevo bound for $(\theta,g)$]\label{prop:holevo-tg}
At an informative point $d_\theta\ne0$, consider the single-mode Gaussian displacement model of \cref{prop:g-restricted} and a diagonal positive-semidefinite weight matrix $\mathcal W=\operatorname{diag}(w_\theta,w_g)$:
\begin{enumerate}
\item The symmetric logarithmic derivatives are $L_\theta=(d_\theta/V_{XX})\delta\hat X$ and $L_g=-(d_\theta/2V_{PP})\delta\hat P$. The Uhlmann curvature matrix $D_{jk}=\frac{1}{2i}\Tr(\rho[L_j,L_k])$ satisfies $D_{\theta g}=-d_\theta^2/(2V_{XX}V_{PP})$, and the incompatibility ratio is
\begin{equation}\label{eq:uhlmann-R}
  \mathcal R:=\frac{|D_{\theta g}|}{\sqrt{F_{\theta\theta}F_{gg}}}
  =\frac{1}{\sqrt{V_{XX}V_{PP}}}
  =\frac{1}{\sqrt{1+4\beta(1-\beta)N_2}}\in(0,1].
\end{equation}
\item The exact Holevo Cram\'er--Rao bound is
\begin{equation}\label{eq:holevo-closed}
  C_{\mathrm H}(\mathcal W)
  =\Tr(\mathcal W F^{-1})+2\mathcal R\sqrt{\frac{w_\theta w_g}{F_{\theta\theta}F_{gg}}}
  =\frac{w_\theta}{F_{\theta\theta}}+\frac{w_g}{F_{gg}}+\frac{4\sqrt{w_\theta w_g}}{d_\theta^2}.
\end{equation}
\item For $w_\theta>\num{0}$ and $w_g>\num{0}$, $C_{\mathrm H}(\mathcal W)$ is attained on a single copy by unbalanced dual-homodyne detection (splitting the output on a beam splitter of transmissivity $\eta_*=\sqrt{w_\theta}/(\sqrt{w_\theta}+2\sqrt{w_g})$ with vacuum entering the auxiliary port, measuring $\hat X$ on the transmitted mode and $\hat P$ on the reflected mode), which yields a rank-$\num{2}$ diagonal classical Fisher matrix.
\end{enumerate}
\end{proposition}

\begin{proof}
(1) From $[\hat X,\hat P]=\num{2}i$, $[L_\theta,L_g]=-id_\theta^2/(V_{XX}V_{PP})$, giving $D_{\theta g}=-d_\theta^2/(2V_{XX}V_{PP})$. Dividing $|D_{\theta g}|$ by $\sqrt{F_{\theta\theta}F_{gg}}=d_\theta^2/(2\sqrt{V_{XX}V_{PP}})$ yields $\mathcal R=(V_{XX}V_{PP})^{-1/2}$. Using $\nu_2+\nu_2^{-1}=2+4N_2$, we obtain $V_{XX}V_{PP}=(1-\beta)^2+\beta^2+\beta(1-\beta)(2+4N_2)=1+4\beta(1-\beta)N_2$.

(2) For a two-parameter Gaussian shift family with fixed covariance and diagonal $\mathcal W$, the Holevo bound equals $\Tr(\mathcal W F^{-1})+\|\sqrt{\mathcal W} F^{-1}DF^{-1}\sqrt{\mathcal W}\|_1$ \cite{albarelli2019holevo}. Writing $M=\sqrt{\mathcal W} F^{-1}DF^{-1}\sqrt{\mathcal W}$, its skew-symmetric off-diagonal entries are $\pm\sqrt{w_\theta w_g}D_{\theta g}/(F_{\theta\theta}F_{gg})$, so $\|M\|_1=2\sqrt{w_\theta w_g}|D_{\theta g}|/(F_{\theta\theta}F_{gg})=4\sqrt{w_\theta w_g}/d_\theta^2$.

(3) Passing the output through a beam splitter of transmissivity $\eta\in(0,1)$ with vacuum gives independent Gaussian readouts with classical Fisher entries $I_{\theta\theta}(\eta)=d_\theta^2/[V_{XX}+(1-\eta)/\eta]$, $I_{gg}(\eta)=(d_\theta^2/4)/[V_{PP}+\eta/(1-\eta)]$, and $I_{\theta g}(\eta)=0$. Thus
\[
  \Tr(\mathcal W I(\eta)^{-1})
  =\frac{w_\theta V_{XX}+4w_g V_{PP}}{d_\theta^2}
   +\frac{1}{d_\theta^2}\!\left(w_\theta\frac{1-\eta}{\eta}+4w_g\frac{\eta}{1-\eta}\right).
\]
By the arithmetic--geometric mean inequality, the second term is minimized uniquely at $\eta_*/(1-\eta_*)=\sqrt{w_\theta}/(2\sqrt{w_g})$, achieving $4\sqrt{w_\theta w_g}/d_\theta^2$ and matching \cref{eq:holevo-closed} identically.
\end{proof}

The top block of \cref{tab:holevo-joint} holds the coherent bright-mode energy fixed ($E_{\mathrm{bright}}=\num{1}$) and therefore varies the total source budget; the bottom block fixes the total source energy ($E=E_{\mathrm{bright}}+N_2=\num{1}$) directly. Both blocks compare the nuisance-only ($\mathcal W_{\mathrm{nuis}}=\operatorname{diag}(1,0)$, rank-$\num{1}$ classical FIM), normalized balanced ($\mathcal W_{\mathrm{bal}}=\operatorname{diag}(F_{\theta\theta},F_{gg})$, ratio $C_{\mathrm H}/C_{\mathrm{SLD}}=1+\mathcal R$), and natural-scale ($\mathcal W_{\mathrm{nat}}=\operatorname{diag}(1,1/4)$, symmetric heterodyne $\eta_*=\num{0.5}$) regimes at $p=\num{0.81}$ and fixed $x_*=\num{0.6964}$. At fixed bright energy, increasing $N_2$ raises $F_{\theta\theta}$ monotonically. At fixed total energy and fixed $x_*$, the continuous maximum is $g^2F_{\theta\theta}=\num{0.8353}$ at $N_2=\num{0.1133}$; the value $\num{0.8307}$ at $N_2=\num{0.08}$ is only the largest among the sampled allocations in the table. At fixed geometry, $C_{\mathrm H}(\mathcal W_{\mathrm{nat}})$ grows by a factor of $\num{2.56}$ from $N_2=\num{0}$ to $N_2=\num{0.50}$.

\begin{table}[htb]
\centering
\scriptsize
\setlength{\tabcolsep}{4.2pt}
\caption{Two-parameter QFIM, Uhlmann incompatibility $\mathcal R$, and exact Holevo Cram\'er--Rao bounds at $p=\num{0.81}$, $g=\num{1}$, for fixed asymptotic square weight $x_*=1/(1+\sqrt{1-p})\simeq\num{0.6964}$. Top block: fixed bright-mode energy $E_{\mathrm{bright}}=\num{1}$. Bottom block: fixed total source energy $E_{\mathrm{bright}}+N_2=\num{1}$. For $\mathcal W_{\mathrm{nat}}=\operatorname{diag}(1,1/4)$, symmetric heterodyne ($\eta_*=\num{0.5}$) attains $C_{\mathrm H}(\mathcal W_{\mathrm{nat}})$ on a single copy.}
\label{tab:holevo-joint}
\begin{tabular}{ccccccccc}
\toprule
Budget / $N_2$ & $E_{\mathrm{bright}}$ & $V_{XX}$ & $V_{PP}$ & $F_{\theta\theta}$ & $F_{gg}$ & $\mathcal R$ & $C_{\mathrm H}/C_{\mathrm{SLD}}$ ($\mathcal W_{\mathrm{bal}}$) & $C_{\mathrm H}(\mathcal W_{\mathrm{nat}})$ \\
\midrule
\multicolumn{9}{@{}l}{\emph{Fixed bright-mode energy} ($E_{\mathrm{bright}}=\num{1}$)} \\
$\num{0.00}$ & $\num{1.00}$ & $\num{1.0000}$ & $\num{1.0000}$ & $\num{0.684983}$ & $\num{0.171246}$ & $\num{1.0000}$ & $\num{2.0000}$ & $\num{5.8396}$ \\
$\num{0.08}$ & $\num{1.00}$ & $\num{0.7586}$ & $\num{1.4219}$ & $\num{0.902921}$ & $\num{0.120436}$ & $\num{0.9628}$ & $\num{1.9628}$ & $\num{6.1031}$ \\
$\num{0.50}$ & $\num{1.00}$ & $\num{0.5870}$ & $\num{2.5412}$ & $\num{1.166836}$ & $\num{0.067388}$ & $\num{0.8187}$ & $\num{1.8187}$ & $\num{7.4866}$ \\
$\num{2.00}$ & $\num{1.00}$ & $\num{0.4929}$ & $\num{6.0200}$ & $\num{1.389765}$ & $\num{0.028446}$ & $\num{0.5805}$ & $\num{1.5805}$ & $\num{12.4279}$ \\
\midrule
\multicolumn{9}{@{}l}{\emph{Fixed total source energy} ($E_{\mathrm{bright}}+N_2=\num{1}$)} \\
$\num{0.00}$ & $\num{1.00}$ & $\num{1.0000}$ & $\num{1.0000}$ & $\num{0.684983}$ & $\num{0.171246}$ & $\num{1.0000}$ & $\num{2.0000}$ & $\num{5.8396}$ \\
$\num{0.08}$ & $\num{0.92}$ & $\num{0.7586}$ & $\num{1.4219}$ & $\num{0.830687}$ & $\num{0.110801}$ & $\num{0.9628}$ & $\num{1.9628}$ & $\num{6.6338}$ \\
$\num{0.1133}$ & $\num{0.8867}$ & $\num{0.7271}$ & $\num{1.5285}$ & $\num{0.835302}$ & $\num{0.099340}$ & $\num{0.9485}$ & $\num{1.9485}$ & $\num{7.0066}$ \\
$\num{0.25}$ & $\num{0.75}$ & $\num{0.6425}$ & $\num{1.9383}$ & $\num{0.788713}$ & $\num{0.067146}$ & $\num{0.8959}$ & $\num{1.8959}$ & $\num{8.8841}$ \\
$\num{0.50}$ & $\num{0.50}$ & $\num{0.5870}$ & $\num{2.5412}$ & $\num{0.583418}$ & $\num{0.033694}$ & $\num{0.8187}$ & $\num{1.8187}$ & $\num{14.9733}$ \\
\bottomrule
\end{tabular}
\end{table}

The continuous optimum in the fixed-total-energy block is obtained without optimizing the scattering geometry. Set $t=(\sqrt{N_2+1}-\sqrt{N_2})^2$, so $N_2=(1-t)^2/(4t)$, and write $\beta=px_*$ and $a=1-\beta$. For $E=1$, stationarity of $F_{\theta\theta}$ gives $(a+6\beta)t^2-2\beta t-a=0$. Its physical root is
\[
  t_* = \frac{\beta+\sqrt{\beta^2+a(a+6\beta)}}{a+6\beta},
  \qquad
  N_{2,*}=\frac{(1-t_*)^2}{4t_*}.
\]
At $p=\num{0.81}$ and $x=x_*=\num{0.696432}$ this yields $N_{2,*}=\num{0.113299}$ and $g^2F_{\theta\theta}=\num{0.835302}$. If $x$ is optimized jointly with $N_2$, the different maximum is $g^2\mathcal F_{\mathrm{rec}}^{\mathrm{spec}}=\num{0.911533}$ at $N_2=\num{0.079182}$, as follows from \cref{eq:finite-energy-envelope-supp}.

The independent SLD cross-check diagonalizes the truncated density matrix and solves the Lyapunov equations in its eigenbasis using `mpmath` at $30$ decimal digits; eigenvalue sums below $10^{-24}$ are omitted. For the fixed-bright-energy sample $E_{\mathrm{bright}}=\num{1}$, $N_2=\num{0.08}$, the last-level population and the maximum absolute error across $(F_{\theta\theta},F_{gg},F_{\theta g},D_{\theta g})$ decrease from $1.27\times10^{-14}$ and $3.32\times10^{-13}$ at Fock dimension $18$ to $6.72\times10^{-27}$ and $1.04\times10^{-23}$ at dimension $34$; at dimension $26$ the error is $3.35\times10^{-19}$. The coherent check at dimension $18$ has zero error at the reported precision. The stated $10^{-18}$ agreement therefore refers to the dimension-$26$ calculation, while the increasing-cutoff sequence documents numerical convergence.

\section{Finite-energy coherent local oscillator and phase jitter}
\label{sec:finite-lo}

The ideal-reference homodyne bounds treat the local oscillator (LO) as an uncharged classical resource. To compare balanced detection under a common total-photon budget against the LO-free three-port counting witness, include a coherent LO of mean photon number $N_{\mathrm{LO}}$ in the per-use total budget $E_{\mathrm{tot}}=E_c+N_2+N_{\mathrm{LO}}$ and allow shot-to-shot Gaussian relative phase jitter $\phi\sim\mathcal N(0,\sigma_\phi^2)$ \cite{civesEsclop2000weakLO}.

In the reciprocal square, the signal output port carries zero nominal carrier amplitude, mean spectator photon number $\langle a_u^\dagger a_u\rangle=pxN_2$, and local shift sensitivity $\partial_h\langle a_u\rangle=-i\sqrt{pxyE_c}$. Mixing $a_u$ with the coherent LO $\ket{\sqrt{N_{\mathrm{LO}}}}$ on a balanced beam splitter with phase $\phi$ measured from the locally aligned LO yields the difference photocurrent $\Delta\hat n=e^{i\phi}a_u^\dagger b_{\mathrm{LO}}+e^{-i\phi}b_{\mathrm{LO}}^\dagger a_u$, (absorbing the alignment phase into $b_{\mathrm{LO}}$). The conditional mean near the operating point and the nominal variance are
\begin{align}
  \mathbb E[\Delta\hat n\mid\phi]&=2\sqrt{pxyE_c N_{\mathrm{LO}}}\cos\phi\,h+O(h^2),\\
  \left.\operatorname{Var}(\Delta\hat n\mid\phi)\right|_{h=0}&=N_{\mathrm{LO}}(V_{XX}\cos^2\phi+V_{PP}\sin^2\phi)+pxN_2.
\end{align}
Here $pxN_2$ is the finite-LO excess-noise term from beating the squeezed spectator against LO vacuum fluctuations. The raw variance contribution remains finite as $N_{\mathrm{LO}}$ grows, but its normalized contribution $pxN_2/N_{\mathrm{LO}}$ in \cref{eq:finite-lo-fisher} vanishes in the infinite-LO limit; it is zero for coherent probes ($N_2=\num{0}$). The conditional mean vanishes at the operating point, and its quadratic term in $h$ averages to zero by phase symmetry. The phase-averaged mean is therefore
\begin{equation}\label{eq:finite-lo-mean-averaged}
  \mathbb E_\phi[\mathbb E[\Delta\hat n\mid\phi]]=2\sqrt{pxyE_c N_{\mathrm{LO}}}e^{-\sigma_\phi^2/2}h+O(h^3).
\end{equation}
Averaging the slope and nominal variance over $\phi\sim\mathcal N(0,\sigma_\phi^2)$ gives the moment sensitivity $\mathcal I_{\Delta n}^{(2)}=(\partial_\theta\mathbb E[\Delta\hat n])^2/\operatorname{Var}(\Delta\hat n)$,
\begin{equation}\label{eq:finite-lo-fisher}
  g^2 \mathcal I_{\Delta n}^{(2)}(E_c,N_2,N_{\mathrm{LO}};p,x,\sigma_\phi)
  =\frac{4px(1-x)E_c\,e^{-\sigma_\phi^2}}{V_{XX}\frac{1+e^{-2\sigma_\phi^2}}{2}+V_{PP}\frac{1-e^{-2\sigma_\phi^2}}{2}+\frac{pxN_2}{N_{\mathrm{LO}}}},
\end{equation}
Cauchy--Schwarz applied to the score gives $\mathcal I_{\Delta n}^{(2)}\le F_{\mathrm{cl}}(\Delta n)\le F_{\mathrm{cl}}(n_+,n_-)$ for a regular photocount law, where $n_\pm$ are the two output counts. The coherent case $N_2=0$ has equality throughout. Conditional on the relative phase, the counts are independent Poisson variables with common nominal mean $N_{\mathrm{LO}}/2$ and opposite derivatives. The joint score at the operating point is therefore proportional to $n_+-n_-$. All phase components have the same nominal law, so phase averaging preserves that proportionality. The difference retains all local count information in this coherent case.

At fixed $(E_{\mathrm{tot}},N_2,x)$ and $N_2>0$, setting $A=E_{\mathrm{tot}}-N_2$ and $B=pxN_2/V_{\mathrm{eff}}$ (with $V_{\mathrm{eff}}$ the jitter-averaged variance) yields the unique optimal LO energy
\begin{equation}\label{eq:optimal-nlo}
  N_{\mathrm{LO}}^\star=\sqrt{B(A+B)}-B.
\end{equation}
For the optimized moment sensitivity in the zero-jitter limit ($\sigma_\phi=\num{0}$), charging the LO slows the asymptotic deficit toward the mean-only reciprocal supremum from $E^{-1/2}$ ($p<1$) and $E^{-1/3}$ ($p=1$) under an ideal reference to $E_{\mathrm{tot}}^{-1/3}$ ($p<1$) and $E_{\mathrm{tot}}^{-1/5}$ ($p=1$), with fitted log--log exponents $\num{-0.3331}$ ($p=\num{0.50}$), $\num{-0.3328}$ ($p=\num{0.81}$), $\num{-0.3302}$ ($p=\num{0.99}$), and $\num{-0.1958}$ ($p=\num{1.00}$) over $E_{\mathrm{tot}}\in[\num{e8},\num{e12}]$.

\paragraph{Scaling origin of the asymptotic exponents.} For $E_{\mathrm{tot}}\gg\num{1}$ at $\sigma_\phi=\num{0}$, the relative deficit $\delta$ below the mean-only reciprocal supremum combines three mechanisms: the photon overhead $(N_2+N_{\mathrm{LO}})/E_{\mathrm{tot}}$, the residual noise of the squeezed spectator from $V_{XX}\simeq(1-px)+px/(4N_2)$, and the LO shot-noise term $pxN_2/N_{\mathrm{LO}}$ in \cref{eq:finite-lo-fisher}. For $0<p<1$, expanding around $x_*=(1+\sqrt{1-p})^{-1}$ yields $\delta\asymp(N_2+N_{\mathrm{LO}})/E_{\mathrm{tot}}+c_1/N_2+c_2N_2/N_{\mathrm{LO}}$ with $c_1=px_*/[4(1-px_*)]>0$ and $c_2=px_*/(1-px_*)>0$. Choosing $N_2\propto E_{\mathrm{tot}}^{1/3}$ and $N_{\mathrm{LO}}\propto E_{\mathrm{tot}}^{2/3}$ balances the three leading terms $N_{\mathrm{LO}}/E_{\mathrm{tot}}$, $c_1/N_2$, and $c_2N_2/N_{\mathrm{LO}}$ at $O(E_{\mathrm{tot}}^{-1/3})$, while $N_2/E_{\mathrm{tot}}=O(E_{\mathrm{tot}}^{-2/3})$ is subleading. For $p=\num{1}$, writing $y=1-x\ll\num{1}$ and $\varepsilon=1/(4N_2)+N_2/N_{\mathrm{LO}}$ gives $\delta\asymp y+\varepsilon/y+(N_2+N_{\mathrm{LO}})/E_{\mathrm{tot}}$; minimizing over $y=\sqrt{\varepsilon}$ yields $2\sqrt{\varepsilon}+(N_2+N_{\mathrm{LO}})/E_{\mathrm{tot}}$, and setting $N_2\propto E_{\mathrm{tot}}^{2/5}$, $N_{\mathrm{LO}}\propto E_{\mathrm{tot}}^{4/5}$ balances the leading terms at $O(E_{\mathrm{tot}}^{-1/5})$ (with $N_2/E_{\mathrm{tot}}=O(E_{\mathrm{tot}}^{-3/5})$ subleading). Omitting the LO charge removes $N_{\mathrm{LO}}/E_{\mathrm{tot}}$ and $N_2/N_{\mathrm{LO}}$ and recovers the ideal-reference laws $E^{-1/2}$ and $E^{-1/3}$.

\begin{proposition}[Receiver-independent ceiling with a charged reference]\label{prop:receiver-ceiling}
Let the reference be any ancilla that does not interact with the network, such as a coherent local oscillator of any energy, possibly correlated with the probe. For every measurement on the detector output and the reference, with source energy $E_{\mathrm{src}}=E_{\mathrm{tot}}-N_{\mathrm{LO}}$, the Fisher information obeys the channel-extension bound at $E_{\mathrm{src}}$ and, under hard photon cutoffs, the corresponding cutoff bounds of the main text at $E_{\mathrm{src}}$. The same holds when a relative phase jitter acts between probe and reference.
\end{proposition}

\begin{proof}
By the quantum Cram\'er--Rao inequality, the classical Fisher information of any measurement cannot exceed the QFI of the joint output state. The reference acts as an inert ancilla outside the network, and the channel-extension bound holds uniformly over all source states and inert references (\cref{sec:proof}), so the QFI cannot exceed the frontier evaluated at $E_{\mathrm{src}}$. Relative phase jitter applies a random phase rotation to the reference prior to detection, producing a convex mixture of states transmitted through the same channel; convexity of the QFI therefore precludes surpassing the jitter-free value.
\end{proof}

The ideal-reference frontiers at $E_{\mathrm{src}}=E_{\mathrm{tot}}-N_{\mathrm{LO}}$ bound the information of any receiver. The three-port counting witness gives the benchmark $\mathcal C_{\mathrm{sym}}(p)$ per photon in units of $g^{-2}$ without a local oscillator.

In the $E_{\mathrm{tot}}\to\infty$ limit at fixed jitter $\sigma_\phi$, the finite-LO term vanishes and AM--GM minimization of $V_{\mathrm{eff}}$ over $N_2$ yields $V_{\mathrm{eff}}^{\min}=1-px+px\sqrt{1-e^{-4\sigma_\phi^2}}$, giving the asymptotic ceiling
\begin{equation}
  \lim_{E_{\mathrm{tot}}\to\infty}\frac{g^2 \mathcal I_{\Delta n,\star}^{(2)}}{E_{\mathrm{tot}}}
  =\frac{4pe^{-\sigma_\phi^2}}{\bigl(1+\sqrt{1-p(1-\sqrt{1-e^{-4\sigma_\phi^2}})}\bigr)^2}.
\end{equation}
The expression above also bounds the optimized moment sensitivity per photon at finite total energy: the finite-LO noise is nonnegative, $E_c\le E_{\mathrm{tot}}$, and minimizing over $N_2$ and maximizing over $x$ can only strengthen the upper estimate. Its crossing with $\mathcal C_{\mathrm{sym}}(p)$ therefore gives a critical jitter for the moment statistic. Below that jitter, \cref{tab:finite-lo-crossovers} gives the energy at which the optimized statistic reaches the counting benchmark. The photocount distribution can carry additional information beyond its mean response. A two-mode Fock calculation reproduces the nominal variance to $\num{1.2e-9}$.

\begin{table}[htb]
\centering
\footnotesize
\caption{Moment-based crossover total energies $E^{\mathrm{cross}}$ at which the optimized moment sensitivity per photon reaches the reference-free counting value $\mathcal C_{\mathrm{sym}}(p)$. These are sufficient thresholds for the moment estimator; the full photocount classical Fisher information may cross at lower energy. The critical RMS phase jitter $\sigma_\phi^{\mathrm{crit}}$ is defined by the limiting moment sensitivity. A dash indicates that the moment statistic remains below the counting benchmark at every energy.}
\label{tab:finite-lo-crossovers}
\begin{tabular}{ccccccc}
\toprule
$p$ & $\mathcal C_{\mathrm{sym}}(p)$ & $\sigma_\phi^{\mathrm{crit}}$ (rad) & $E^{\mathrm{cross}}$ ($\sigma_\phi=\num{0}$) & $E^{\mathrm{cross}}$ ($\num{0.10}$) & $E^{\mathrm{cross}}$ ($\num{0.15}$) & $E^{\mathrm{cross}}$ ($\num{0.20}$) \\
\midrule
$\num{0.50}$ & $\num{0.5779}$ & $\num{0.1905}$ & $\num{145.0}$ & $\num{270.6}$ & $\num{953.5}$ & --- \\
$\num{0.81}$ & $\num{1.0571}$ & $\num{0.2058}$ & $\num{83.1}$ & $\num{140.1}$ & $\num{363.9}$ & $\num{24870}$ \\
$\num{0.90}$ & $\num{1.2272}$ & $\num{0.2072}$ & $\num{73.0}$ & $\num{122.5}$ & $\num{312.8}$ & $\num{14843}$ \\
$\num{1.00}$ & $\num{1.4427}$ & $\num{0.2069}$ & $\num{63.9}$ & $\num{108.0}$ & $\num{278.6}$ & $\num{14306}$ \\
\bottomrule
\end{tabular}
\end{table}

\subsection{Numerically converged two-mode Fock-space photocount Fisher information}
\label{sec:finite-lo-exact-cfi}

To compare the moment sensitivity $\mathcal I_{\Delta n}^{(2)}$ with the full discrete photocount statistics at finite local-oscillator energy and phase jitter, we numerically evaluate the Kraus-evolved squeezed-vacuum output mixed with $\ket{\sqrt{N_{\mathrm{LO}}}e^{-i\phi}}$ on a balanced beam splitter in truncated Fock space ($n_{u,\max}=\num{28}$, $n_{\mathrm{LO},\max}=\num{28}$, with \num{31}-point Gauss--Hermite phase averaging). Raising the cutoffs to $(32,34)$ on the jittered squeezed case ($N_2=\num{0.50}$, $\sigma_\phi=\qty{0.15}{\radian}$) changes $F_{\mathrm{diff}}$ and $F_{\mathrm{joint}}$ by $\num{3.4e-8}$ and $\num{3.0e-8}$ relative, respectively, while the coherent test satisfies $\mathcal I_{\Delta n}^{(2)}=F_{\mathrm{diff}}=F_{\mathrm{joint}}$ identically. Across every benchmark at $E_{\mathrm{tot}}=\num{20}$ and $p=\num{0.81}$ (\cref{tab:finite-lo-exact-cfi}), the moment statistic captures more than \qty{99.1}{\percent} of the full joint two-port photocount Fisher information at the moment-optimal allocations, and more than \qty{98.2}{\percent} even for stronger squeezing ($N_2=\num{0.50}$) at $\sigma_\phi=\qty{0.30}{\radian}$.

Let $h=\theta/g$ and evaluate probabilities at the nominal point $h=0$. For joint output counts $(m,n)$, write $P_{mn}=P(m,n\mid h)$ and $\dot P_{mn}=\partial_hP(m,n\mid h)|_{h=0}$. The difference-count law is $P_k=\sum_{m-n=k}P_{mn}$, with $\dot P_k=\sum_{m-n=k}\dot P_{mn}$. The two classical Fisher informations are
\begin{align}
  F_{\mathrm{diff}}&=\sum_{k:P_k>0}\frac{\dot P_k^2}{P_k},
  &F_{\mathrm{joint}}&=\sum_{m,n:P_{mn}>0}\frac{\dot P_{mn}^2}{P_{mn}}.
\end{align}
Thus $F_{\mathrm{diff}}$ retains only the difference, whereas $F_{\mathrm{joint}}$ retains both detector counts; coarse-graining gives $\mathcal I_{\Delta n}^{(2)}\leq F_{\mathrm{diff}}\leq F_{\mathrm{joint}}$.

\begin{table}[htb]
\centering
\scriptsize
\setlength{\tabcolsep}{4pt}
\caption{Numerically evaluated two-mode Fock-space hierarchy $\mathcal I_{\Delta n}^{(2)}\le F_{\mathrm{diff}}\le F_{\mathrm{joint}}$ per total photon at $E_{\mathrm{tot}}=\num{20}$ and $p=\num{0.81}$ (reference-free counting benchmark $\mathcal C_{\mathrm{sym}}(\num{0.81})=\num{1.0571}$). The listed $x$ values specify $\beta=px$ and $\sigma^2=px(1-x)/g^2$.}
\label{tab:finite-lo-exact-cfi}
\begin{tabular}{lcccccccc}
\toprule
Configuration & $N_2$ & $N_{\mathrm{LO}}$ & $x$ & $g^2\mathcal I_{\Delta n}^{(2)}/E_{\mathrm{tot}}$ & $g^2F_{\mathrm{diff}}/E_{\mathrm{tot}}$ & $g^2F_{\mathrm{joint}}/E_{\mathrm{tot}}$ & $F_{\mathrm{diff}}/\mathcal I_{\Delta n}^{(2)}$ & $F_{\mathrm{joint}}/\mathcal I_{\Delta n}^{(2)}$ \\
\midrule
Coherent ($\sigma_\phi=\num{0.15}$) & $\num{0.000}$ & $\num{4.000}$ & $\num{0.50}$ & $\num{0.63358}$ & $\num{0.63358}$ & $\num{0.63358}$ & $\num{1.0000}$ & $\num{1.0000}$ \\
Moment-opt., $\sigma_\phi=\num{0.00}$ & $\num{0.214}$ & $\num{1.493}$ & $\num{0.56}$ & $\num{0.91647}$ & $\num{0.92004}$ & $\num{0.92455}$ & $\num{1.0039}$ & $\num{1.0088}$ \\
Moment-opt., $\sigma_\phi=\num{0.15}$ & $\num{0.163}$ & $\num{1.274}$ & $\num{0.55}$ & $\num{0.87534}$ & $\num{0.87755}$ & $\num{0.88041}$ & $\num{1.0025}$ & $\num{1.0058}$ \\
Moment-opt., $\sigma_\phi=\num{0.25}$ & $\num{0.112}$ & $\num{1.018}$ & $\num{0.53}$ & $\num{0.81661}$ & $\num{0.81801}$ & $\num{0.81945}$ & $\num{1.0017}$ & $\num{1.0035}$ \\
Moment-opt., $\sigma_\phi=\num{0.30}$ & $\num{0.061}$ & $\num{0.738}$ & $\num{0.52}$ & $\num{0.78216}$ & $\num{0.78315}$ & $\num{0.78400}$ & $\num{1.0013}$ & $\num{1.0024}$ \\
Squeezed, $\sigma_\phi=\num{0.00}$ & $\num{0.500}$ & $\num{4.000}$ & $\num{0.60}$ & $\num{0.85484}$ & $\num{0.85589}$ & $\num{0.86055}$ & $\num{1.0012}$ & $\num{1.0067}$ \\
Squeezed, $\sigma_\phi=\num{0.15}$ & $\num{0.500}$ & $\num{4.000}$ & $\num{0.60}$ & $\num{0.79410}$ & $\num{0.79532}$ & $\num{0.79781}$ & $\num{1.0015}$ & $\num{1.0047}$ \\
Squeezed, $\sigma_\phi=\num{0.30}$ & $\num{0.500}$ & $\num{4.000}$ & $\num{0.60}$ & $\num{0.65285}$ & $\num{0.66294}$ & $\num{0.66423}$ & $\num{1.0154}$ & $\num{1.0174}$ \\
\bottomrule
\end{tabular}
\end{table}

Near the zero-jitter moment crossover, we optimize $(x,N_2,N_{\mathrm{LO}})$ with the analytic moment statistic at each fixed $E_{\mathrm{tot}}$, then evaluate the full two-port count law at that allocation. Table~\ref{tab:finite-lo-near-crossover} gives the resulting comparison. At $E_{\mathrm{tot}}=\num{70}$, both $F_{\mathrm{diff}}/E_{\mathrm{tot}}$ and $F_{\mathrm{joint}}/E_{\mathrm{tot}}$ remain below $\mathcal C_{\mathrm{sym}}(\num{0.81})$; at $E_{\mathrm{tot}}=\num{83.1}$ they are above it, although the moment statistic is just below the benchmark because $\num{83.1}$ rounds the moment crossing. Thus the full-law crossing is bracketed between $\num{70}$ and $\num{83.1}$ total photons. At $E_{\mathrm{tot}}=\num{100}$, increasing $(n_{u,\max},n_{\mathrm{LO},\max})$ from $(48,32)$ to $(56,40)$ changes $F_{\mathrm{diff}}/E_{\mathrm{tot}}$ and $F_{\mathrm{joint}}/E_{\mathrm{tot}}$ by relative amounts $6.94\times10^{-9}$ and $3.06\times10^{-9}$, respectively.

\begin{table}[htb]
\centering
\scriptsize
\setlength{\tabcolsep}{3pt}
\caption{Moment-optimal and full-photocount Fisher information near the zero-jitter crossover at $p=\num{0.81}$. For each total energy, $(x,N_2,N_{\mathrm{LO}})$ maximizes the analytic moment sensitivity; the count distribution is evaluated with Fock cutoffs $(n_{u,\max},n_{\mathrm{LO},\max})=(48,32)$. The benchmark is $\mathcal C_{\mathrm{sym}}(\num{0.81})=\num{1.05712}$.}
\label{tab:finite-lo-near-crossover}
\begin{tabular}{ccccccc}
\toprule
$E_{\mathrm{tot}}$ & $x$ & $N_2$ & $N_{\mathrm{LO}}$ & $g^2\mathcal I_{\Delta n}^{(2)}/E_{\mathrm{tot}}$ & $g^2F_{\mathrm{diff}}/E_{\mathrm{tot}}$ & $g^2F_{\mathrm{joint}}/E_{\mathrm{tot}}$ \\
\midrule
$\num{70}$ & $\num{0.593690}$ & $\num{0.696587}$ & $\num{5.584637}$ & $\num{1.039522}$ & $\num{1.040184}$ & $\num{1.044904}$ \\
$\num{83.1}$ & $\num{0.598223}$ & $\num{0.785690}$ & $\num{6.553330}$ & $\num{1.057101}$ & $\num{1.057613}$ & $\num{1.062157}$ \\
$\num{100}$ & $\num{0.602964}$ & $\num{0.889621}$ & $\num{7.763681}$ & $\num{1.076020}$ & $\num{1.076407}$ & $\num{1.080738}$ \\
\bottomrule
\end{tabular}
\end{table}

\section{Finite-bandwidth wavepacket robustness}
\label{sec:finite-bandwidth}

To assess the narrowband limit, we interrogate the exact Markovian Hamiltonians of the directed cycle, reciprocal square, and exchange-symmetric three-port of \cref{eq:triangle_H,eq:square_H_W,eq:symport-S} with a normalized Gaussian temporal mode, $|\phi(\omega)|^2=(\sqrt{2\pi}\,\Delta\omega)^{-1}\exp[-(\omega-\omega_c)^2/(2\Delta\omega^2)]$, at $p=\num{0.81}$. For the squeezed square, the input is one squeezed spectator temporal supermode, not independent squeezed frequency bins. In a discretized orthonormal frequency basis, define $j_i=\sqrt{E_c}\,\phi_i\,\partial_h T_1(\omega_i)$ and $a_i=\phi_iT_2(\omega_i)$, where $h=\theta/g$, $T_1$ is the bright-mode transfer, and $T_2$ is the spectator transfer. Its spectral covariance is $G=I-k|a\rangle\langle a|$, with $k=1-(\sqrt{N_2+1}-\sqrt{N_2})^2$. Optimizing the collective homodyne quadrature gives
\begin{equation}\label{eq:pulse-squeezed-qfi}
  F_h^{\mathrm{pulse}}=4\left[\|j\|^2+\frac{k|\langle a,j\rangle|^2}{1-k\|a\|^2}\right].
\end{equation}
This expression retains the frequency correlations of a single squeezed temporal mode; the optimal homodyne mode is proportional to $G^{-1}j$. The square's spectator remains dark at the target across the modeled band because the resolvent lies in the span of $I$ and $O$ with $O^2=I$, while the spectator has zero target overlap with both operators.

For the three-port with spectrally resolved click outcomes, a no-click event has probability $1-\bar q$ and carries no frequency label. The corresponding classical Fisher information is
\begin{equation}\label{eq:pulse-resolved-counting}
  F_{h,\mathrm{res}}=\int\!\mathrm d\omega\,|\phi(\omega)|^2\frac{(\partial_hq_h(\omega))^2}{q_h(\omega)}+\frac{(\partial_h\bar q_h)^2}{1-\bar q_h},
  \qquad \bar q_h=\int\!\mathrm d\omega\,|\phi(\omega)|^2q_h(\omega).
\end{equation}
Unresolved total counting instead gives $F_{h,\mathrm{unres}}=(\partial_h\bar q_h)^2/[\bar q_h(1-\bar q_h)]$. The coherent cycle and square columns retain their resolved-frequency and single-mode homodyne definitions. Gauss--Hermite orders $41$, $81$, and $161$ agree to better than $1.1\times10^{-4}$ over the reported bandwidths; the residual maximum occurs at $\Delta\omega/g=\num{0.50}$.

\Cref{tab:finite-bandwidth} reports $F(\Delta\omega)/F(0)$. At $\Delta\omega/g=\num{0.10}$, the single-spectator-mode square with its optimized collective homodyne retains \qty{98.0}{\percent}; spectrally resolved and unresolved three-port counting retain \qty{94.4}{\percent} and \qty{93.7}{\percent}, respectively. These values describe the explicitly defined pulse and receivers, rather than an average of monochromatic squeezed probes.

\begin{table}[htb]
\centering
\scriptsize
\setlength{\tabcolsep}{4.5pt}
\caption{Information retention ratios $F(\Delta\omega)/F(\num{0})$ for a normalized Gaussian temporal mode at $p=\num{0.81}$. Cycle and coherent-square columns show resolved-frequency / single-mode homodyne results; the squeezed-square column uses one squeezed spectator temporal mode and the optimized collective homodyne of \cref{eq:pulse-squeezed-qfi}; the three-port column shows spectrally resolved / unresolved counting, with the no-click outcome included in the resolved Fisher information. The square uses $E=\num{10}$ and its monochromatic optimum $N_2^\star$.}
\label{tab:finite-bandwidth}
\begin{tabular}{ccccc}
\toprule
$\Delta\omega/g$ & Directed cycle & Coherent square & Squeezed square ($E=\num{10}$) & Symmetric 3-port \\
\midrule
$\num{0.01}$ & $\num{0.9998}$ / $\num{0.9991}$ & $\num{1.0000}$ / $\num{0.9984}$ & $\num{0.9998}$ & $\num{0.9994}$ / $\num{0.9993}$ \\
$\num{0.05}$ & $\num{0.9955}$ / $\num{0.9781}$ & $\num{0.9999}$ / $\num{0.9603}$ & $\num{0.9955}$ & $\num{0.9855}$ / $\num{0.9833}$ \\
$\num{0.10}$ & $\num{0.9822}$ / $\num{0.9156}$ & $\num{0.9976}$ / $\num{0.8459}$ & $\num{0.9797}$ & $\num{0.9441}$ / $\num{0.9373}$ \\
$\num{0.20}$ & $\num{0.9307}$ / $\num{0.7134}$ & $\num{0.9695}$ / $\num{0.4981}$ & $\num{0.8976}$ & $\num{0.8177}$ / $\num{0.8049}$ \\
$\num{0.50}$ & $\num{0.7010}$ / $\num{0.2186}$ & $\num{0.7232}$ / $\num{0.0385}$ & $\num{0.5368}$ & $\num{0.5376}$ / $\num{0.5201}$ \\
\bottomrule
\end{tabular}
\end{table}

\bibliographystyle{unsrt}
\bibliography{04_track_E_local_frequency_references}